\documentclass[11pt]{article}

\usepackage[T1]{fontenc}
\usepackage[utf8]{inputenc}
\usepackage{mlmodern}
\usepackage[letterpaper,margin=1in]{geometry}
\usepackage{amsmath}
\usepackage{amssymb}
\usepackage{array}
\usepackage{booktabs}
\usepackage{threeparttable}
\usepackage{graphicx}
\usepackage{caption}
\usepackage{etoolbox}
\usepackage{titlesec}
\usepackage{parskip}
\usepackage[numbers,super,sort&compress]{natbib}
\usepackage[hidelinks]{hyperref}

\titleformat{\section}{\Large\bfseries}{\thesection.}{0.5em}{}
\titleformat{\subsection}{\large\bfseries}{\thesubsection.}{0.5em}{}

\DeclareCaptionLabelSeparator{bar}{ | }
\apptocmd{\thebibliography}{\clubpenalty=10000 \widowpenalty=10000 }{}{}
\newcommand{\tn}[1]{\rlap{\textsuperscript{#1}}}
\DeclareUrlCommand{\smiles}{\urlstyle{same}}

\makeatletter
\expandafter\let\expandafter\PENNe@cite\csname cite \endcsname
\DeclareRobustCommand{\cite}[1]{\ifhmode\@tempcnta=\spacefactor\else\@tempcnta=\@m\fi
  \PENNe@cite{#1}\ifhmode\spacefactor=\@tempcnta\fi}
\makeatother

\hypersetup{pdftitle={PENNe: Enabling Quantum-Mechanical Accuracy at Biomolecular Scale}}

\begin{document}

\begin{center}
  {\LARGE\bfseries PENNe: Enabling Quantum-Mechanical Accuracy at Biomolecular Scale\par}
  \vspace{1em}
\end{center}

\begin{center}
  Sebastian Dick,\textsuperscript{1,*} Peter Skopp,\textsuperscript{1,*,\textdagger} Alexander
  G.~Donchev,\textsuperscript{1}
  Michael Bergdorf,\textsuperscript{1} Abhijit Raman,\textsuperscript{1} Simon Axelrod,\textsuperscript{1}
  Milena Mathew,\textsuperscript{1} Mihail Bogojeski,\textsuperscript{1} Mark A.~Moraes,\textsuperscript{1}
  and David~E.~Shaw\textsuperscript{1,2,\textdagger}

  \textsuperscript{1} D.~E.~Shaw Research, New York, NY 10036, USA.

  \textsuperscript{2} Department of Biochemistry and Molecular Biophysics, Columbia University,\\
  New York, NY 10032, USA.

  \textsuperscript{*} These authors contributed equally to the manuscript.

  \textsuperscript{\textdagger} To whom correspondence should be addressed.

  David~E.~Shaw\\
  E-mail: David.Shaw@DEShawResearch.com\\
  Telephone: (212) 478-0260

  Peter Skopp\\
  E-mail: Peter.Skopp@DEShawResearch.com\\
  Telephone: (212) 478-0621
\end{center}

\section*{Abstract}

Accurate prediction of the energies and forces governing biomolecular interactions, which could enable
accurate simulations of complex processes such as protein folding and drug-target binding, has long been a
goal of computational chemistry and biophysics. In principle, these energies and forces could be calculated with
high-accuracy quantum-mechanical (QM) methods, such as those based on coupled-cluster theory, but in practice
the computational demands of these calculations make them intractable for simulating such processes. Here, we
introduce PENNe (Physics-Enhanced Neural Network), a machine-learned interatomic potential (MLIP) that
accurately approximates energies and forces using orders of magnitude less computation than QM calculations,
allowing it to scale to approximately 100,000 atoms on a single GPU\@. PENNe, which was trained exclusively on
QM and QM-derived data, combines a short-range neural network architecture with explicit physically motivated
functions that capture long-range interactions. Its ability to reproduce highly accurate interaction energies
generalizes to systems larger than those in its coupled-cluster training data; for these larger systems, its
errors relative to local coupled-cluster calculations are several times smaller than those of other MLIPs we
tested. Notably, PENNe's accuracy on our interaction energy benchmarks exceeds that of density functional
theory (specifically, \mbox{$\omega$B97M-V}), the reference method most MLIPs have been trained against. In
addition, PENNe closely aligns with experimentally determined densities of liquids and hydration free energies
of neutral and charged molecules, despite not having been trained on experimental data. PENNe also
demonstrated its ability to model biomolecular systems by folding the miniprotein CLN025 to its experimentally
determined structure in an unbiased molecular dynamics simulation.

\section*{Introduction}

Accurate prediction of molecular interaction energies is required for reliable quantitative molecular modeling
across chemistry, biology, and materials science.\cite{rezac2016benchmark} These energies govern, for example,
the binding of a drug to its target, the solvation of small molecules, the organization of molecular liquids,
and the relative stabilities of molecular crystal polymorphs.\cite{beran2016polymorph} Even seemingly small
errors in predicted energies can have substantial practical consequences. In drug discovery, for example, an
error of 1.4~kcal\,mol$^{-1}$ in a binding free energy corresponds to a tenfold error in affinity, enough to
change which ligands are prioritized for further development.

A central obstacle to accurately computing these energies for systems of practical interest is the high
computational cost of quantum-mechanical (QM) methods with sufficient accuracy. Coupled-cluster theory at the
CCSD(T) level\cite{raghavachari1989ccsdt} is widely regarded as the gold standard for calculating the
noncovalent interaction energies that dominate molecular recognition,\cite{rezac2016benchmark} but its
computational cost scales with the seventh power of system size, such that doubling the number of atoms
increases the cost more than a hundredfold. Even with local correlation approximations that reduce this
scaling substantially,\cite{schwilk2017pnolccsd,ma2017pnof12,werner2018pno,nagy2019lno} coupled-cluster
theory remains computationally intractable for the very large numbers of energy evaluations required to
simulate dynamical processes. Density functional theory (DFT),\cite{kohn1965dft} which typically requires
orders of magnitude less computation than coupled-cluster theory, has become the default for
electronic-structure calculations on larger systems. In conventional implementations, however, its
computational cost still grows roughly as the third to fourth power of system size, and even
nanosecond-timescale molecular dynamics (MD) simulations of protein-ligand systems at the DFT level remain
computationally prohibitive. Independent of cost, even the most accurate density functionals for noncovalent
interactions\cite{goerigk2017gmtkn55,mardirossian2017thirty} can deviate from high-level reference values by
several kcal\,mol$^{-1}$ for complexes of 100 atoms or more.\cite{sure2015s30l,gray2024size}

Machine-learned interatomic potentials (MLIPs) can in principle resolve the trade-off between speed and
accuracy. MLIPs are trained to reproduce QM energies and forces, which they predict orders of magnitude faster
than direct QM calculations.\cite{deringer2019mlip,behler2007hdnnp,bartok2010gap,schutt2018schnet,
batzner2022nequip,batatia2022mace,behler2021fourgen,unke2021review} General-purpose MLIPs trained on large,
chemically diverse datasets now cover broad regions of chemical space.\cite{smith2017ani,kovacs2025maceoff,
anstine2025aimnet2,levine2025omol25,uma2025} Their accuracy depends jointly on three factors: the training
data, the architecture, and the training protocol, each of which poses its own challenges.

With respect to the training data, nearly all general-purpose MLIPs are trained exclusively on DFT data, so
their predictions of interaction energies largely inherit the errors of the underlying functionals. Efforts to
address this limitation by training against more accurate reference data have been limited to small parts of
chemical space or proof-of-concept work.\cite{smith2019ani1ccx,benali2025qmc,babin2013mbpol,daru2022ccmd,
liu2026dpcc,zheng2021aiqm1,yu2022qaqua,chen2023water,oneill2025water} Turning to architectures, most MLIPs use
local networks, limiting their ability to fully capture electrostatics, polarization, and dispersion beyond an
effective distance cutoff. A number of architectures have made progress toward addressing these limitations by
incorporating explicit treatment of long-range electrostatics and
dispersion,\cite{anstine2025aimnet2,unke2019physnet,ko2021fourth,unke2021spookynet,kabylda2025so3lr,
weber2025mpnice} and a smaller number also treat polarization explicitly.\cite{batatia2026macepolar,
thurlemann2023ana2b} As for training protocols, most MLIPs are trained on total energies and forces, even for
dimers and larger clusters. Interaction energies are thus learned only implicitly. This approach can work
well, but it risks subtle interaction-energy differences at long ranges being overshadowed by much larger
short-range interactions during fitting. Several approaches, including
\mbox{MB-pol},\cite{babin2013mbpol,babin2014mbpol, medders2014mbpol} \mbox{MB-nrg},\cite{riera2020mbnrg}
FENNIX,\cite{ple2023fennix} and
ANA2B,\cite{thurlemann2023ana2b} have combined explicit physical
interaction terms with machine learning and have used interaction-energy reference data beyond the DFT level.\cite{donchev2021des370k,mcgibbon2017snsmp2}
Although these approaches have demonstrated considerable success for water and neutral organic systems,
achieving high accuracy in predicting intermolecular interaction energies across a broader range of molecular
systems has proved challenging.

\begin{figure}[t]
  \centering
  \includegraphics[width=\textwidth]{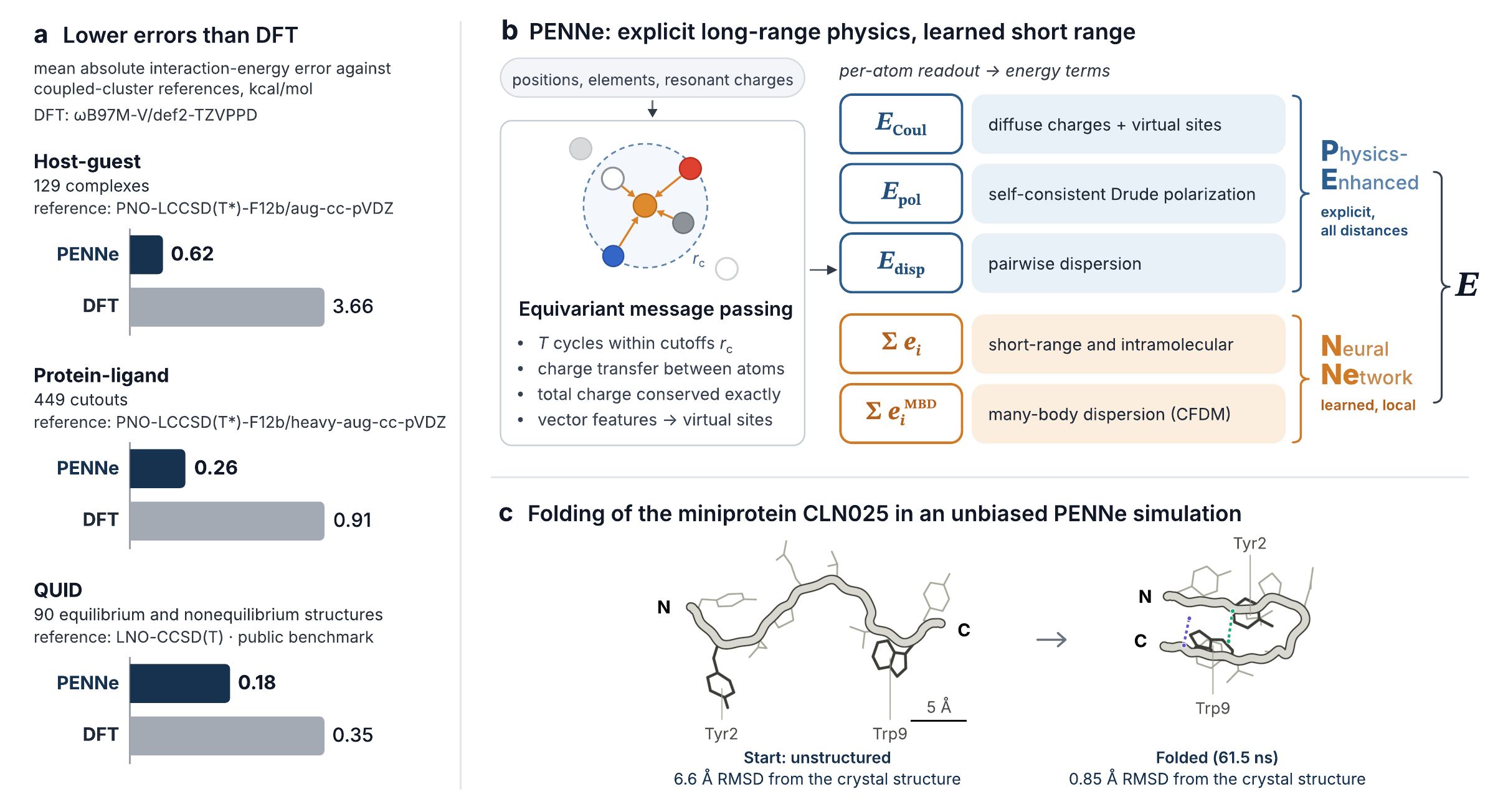}
  \caption{
  Overview of PENNe. (a)~Mean absolute errors (MAEs) of interaction energies relative to
  \mbox{PNO-LCCSD(T*)-F12b} for host-guest complexes and protein-ligand cutouts, and relative to
  \mbox{LNO-CCSD(T)} for the QUID benchmark.\cite{puleva2025quid} Expanded external-model comparisons appear
  in Figures~\ref{fig:host-guest} and~\ref{fig:protein-ligand} and Table~\ref{tab:qm-benchmarks}. (b)~Model:
  equivariant message passing yields learned, local energy terms (orange) and the parameters of explicit
  electrostatic, polarization, and dispersion terms evaluated at all distances (blue; see
  Section~\ref{sec:si-nonbonded}). (c)~Folding of the miniprotein CLN025 in an unbiased PENNe simulation. The
  unstructured starting conformation and a representative folded conformation at 61.5~ns are shown; dotted
  lines mark the Asp3 N--Thr8 O and Tyr10 N--Tyr1 O hydrogen bonds (see Figure~\ref{fig:folding}).
  }
  \label{fig:overview}
\end{figure}

Here, we present \emph{PENNe} (Physics-Enhanced Neural Network), an MLIP for drug-like and biomolecular
chemistry, including charged species (Figure~\ref{fig:overview}). It incorporates explicit treatments of
electrostatics, dispersion, and self-consistent polarization at intermediate and long range, using atomic
properties predicted by the network, and relies primarily on machine learning to describe short-range
interactions. By training directly on terms of the many-body expansion, we can pair each contribution with an
appropriate level of quantum-chemical theory: coupled-cluster accuracy for two-body interaction energies,
second-order Møller--Plesset perturbation theory (MP2)\cite{moller1934mp2} with a many-body dispersion (MBD)
correction for higher-order (nonadditive) interaction energies, and DFT solely for monomer deformation
energies. Our training data additionally includes forces for liquid droplets generated by
\mbox{DES-XFF},\cite{donchev2026desxff} a highly accurate force field that was itself trained only on QM data.
Training used neither protein structures nor experimental measurements.

PENNe reproduces local coupled-cluster interaction energies more accurately than the DFT, MP2, and external
MLIP methods we evaluated across both host-guest complexes and protein-ligand cutouts, most of which are
larger than any system in its coupled-cluster training set. It also predicts the experimental density and
enthalpy of vaporization of water, the densities of organic liquids, and hydration free energies of small
molecules to within small errors. In one of two unbiased simulations using PENNe, the miniprotein
CLN025\cite{honda2008cln025} folded from an unstructured conformation to its experimentally determined
structure. These results suggest that PENNe models interactions with high accuracy across diverse molecular
systems at a small fraction of the computational cost of direct QM calculations.

\section{Model architecture and training}
\label{sec:model}

\subsection{Overview of the PENNe model}
\label{sec:overview}

PENNe is an E(3)-equivariant message-passing neural network. Its energy combines learned short-range
contributions with explicit electrostatic, polarization, and pairwise dispersion terms, which are evaluated
using atomic properties predicted by the network, and with a learned approximation to MBD
(Eq.~\ref{eq:total-energy}). The explicit terms are evaluated independently of the message-passing cutoff and
can thus describe interactions between atoms that never exchange messages (Figure~\ref{fig:overview}b).

Each atom carries rotationally invariant scalar features, a set of equivariant vector features representing
the displacement of virtual sites from the nucleus, and a partial charge. Over $T$ message-passing cycles with
cutoffs $r_c^{(t)}$, the network refines these features using pairwise distances among the nuclei of
neighboring atoms and the virtual sites (see Sections~\ref{sec:si-geometry} and~\ref{sec:si-message-passing}).
We highlight three aspects of PENNe's message passing: (i)~The atomic charges are initialized from resonant
charges, symmetrized formal charges derived from the bond topology (see Section~\ref{sec:si-initial-values}),
and messages then transfer charge between atoms antisymmetrically, so that the total charge of the system is
conserved exactly. (ii)~After message passing, the vector features are projected onto a smaller set of $K$
vectors that define the displacements of charged virtual sites from the nucleus (see
Section~\ref{sec:si-readout}). (iii)~Similar to the coordinate update in the EGNN
model,\cite{satorras2021egnn} PENNe's vector update uses scalar-weighted sums of displacement vectors. In
PENNe, however, the updated vectors represent a set of virtual-site displacements rather than a single atomic
coordinate. This update ensures that they transform as vector features under rotations and reflections,
thereby preserving the network's E(3)-equivariance. After the final cycle, a readout network maps the features
of each atom to its learned energy contribution and the physical quantities that enter the explicit terms: the
core and virtual charges that constitute the permanent charge distribution, the polarizability, and the
dispersion coefficient. The widths of the virtual-site charge distributions are learned separately for each
element (see Section~\ref{sec:si-initial-values}). A separate part of the readout is used for MBD.

The total energy is
\begin{equation}
  E = \sum_i e_i + E_{\mathrm{Coul}} + E_{\mathrm{pol}} + E_{\mathrm{disp}} + \sum_i e_i^{\mathrm{MBD}}.
  \label{eq:total-energy}
\end{equation}

The learned atomic energies $e_i$ describe the short-range intramolecular and intermolecular interactions that
arise from the overlap of electron densities, such as exchange repulsion and charge transfer, together with
corrections to the approximate treatment of charge penetration and short-range polarization in the explicit
terms. The electrostatic energy of the permanent charge distribution and the polarization energy are described
in Section~\ref{sec:electrostatics}. The pairwise dispersion energy takes the form
\begin{equation}
  E_{\mathrm{disp}} = -\sum_{i<j} \frac{C_{6,ij}}{\hat{r}_{ij}^{\,6}}, \qquad
  C_{6,ij} = \frac{2\,C_{6,i}\,C_{6,j}}{C_{6,i} + C_{6,j}},
  \label{eq:dispersion}
\end{equation}
in which the pair coefficients are obtained from the predicted atomic coefficients $C_{6,i}$ with a
harmonic-mean combining rule,\cite{grimme2004dispersion} and the interatomic distances are softened to
$\hat{r}$ to remove the divergence of $r^{-6}$ at short range (see Section~\ref{sec:si-nonbonded}).

Finally, the atomic MBD energies\cite{tkatchenko2012mbd} $e_i^{\mathrm{MBD}}$ are predicted as part of the readout head
output that is trained directly against reference energies from the coupled-fluctuating-dipole model
(CFDM)\cite{donchev2006mbd} (see Section~\ref{sec:si-cfdm}). This separate readout keeps MBD separable from
the other contributions and allows us to generate training data for this readout head efficiently. Unlike the
explicit terms, this contribution is not evaluated from an analytical many-body expression during simulation.
Because the head reads out the local atomic features, it provides a learned approximation to the CFDM MBD
within the receptive field of the network (nominally the sum of the message-passing cutoffs,
$\sum_t r_c^{(t)}$, when intervening atoms relay messages, but only $\max_t r_c^{(t)}$ between fragments with
no atoms in between). Full architectural details are given in Section~\ref{sec:si-architecture}, and the
values of all hyperparameters of the production model, including network dimensions and cutoffs, are listed in
Table~\ref{tab:si-hyperparameters}.

\subsection{Electrostatics and polarization}
\label{sec:electrostatics}

\begin{figure}[t]
  \centering
  \includegraphics[width=\textwidth]{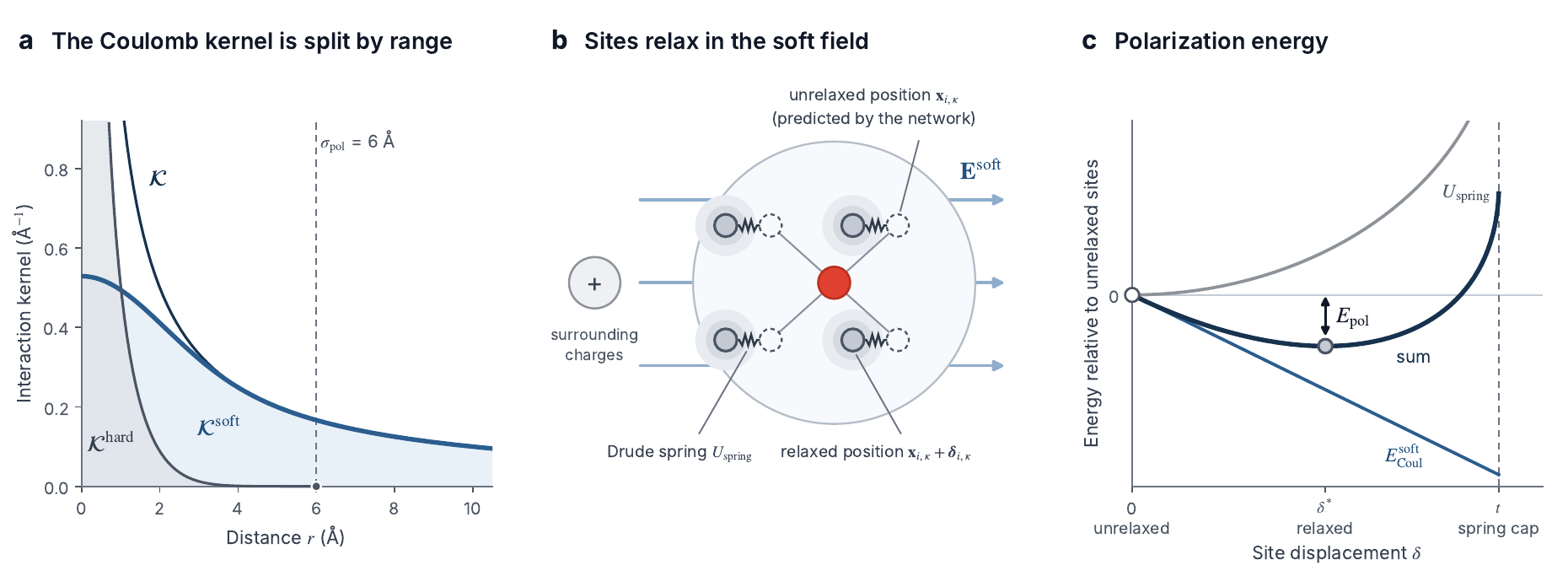}
  \caption{
  Polarization with a range-split Coulomb kernel. (a)~The Coulomb kernel $\mathcal{K}$, shown for two point
  charges, is split into a soft part $\mathcal{K}^{\mathrm{soft}}$, the far component of the \emph{u}-series,
  which equals $1/r$ beyond the switching distance $\sigma_{\mathrm{pol}}$, and a short-range remainder
  $\mathcal{K}^{\mathrm{hard}} = \mathcal{K} - \mathcal{K}^{\mathrm{soft}}$, which vanishes beyond
  $\sigma_{\mathrm{pol}}$. Only $\mathcal{K}^{\mathrm{soft}}$ drives the relaxation of the virtual sites.
  (b)~The virtual sites of an atom are tethered by Drude springs to their unrelaxed positions
  $\mathbf{x}_{i,\kappa}$ and are displaced by $\boldsymbol{\delta}_{i,\kappa}$ in the electric field
  $\mathbf{E}^{\mathrm{soft}}$ that the surrounding charges generate through the soft kernel. (c)~Energy of a
  single site as a function of its displacement $\delta$ in a fixed field (schematic). The soft electrostatic
  energy $E_{\mathrm{Coul}}^{\mathrm{soft}}$ decreases with the displacement, whereas the spring energy
  $U_{\mathrm{spring}}$ increases and confines the site to within a distance $t$ of its unrelaxed position; the
  relaxed displacement $\delta^{*}$ minimizes their sum. The polarization energy $E_{\mathrm{pol}}$ is the
  value of this sum at the minimum relative to the energy of the unrelaxed sites.
  }
  \label{fig:induction}
\end{figure}

Electrostatic interactions decay slowly with distance, as $1/r$ between charges, and dominate the interactions
of charged and highly polar molecules. Such molecules are ubiquitous in biology; many protein side chains,
nucleic acids, cofactors, and drug molecules carry formal charges, and binding sites often bring such groups
into close contact. The electrostatic interaction between two groups depends in part on their environment
because the charge distribution of every molecule is polarized by the local electric field generated by the
surrounding molecules. This response screens electrostatic interactions to varying degrees according to the
dielectric properties of the environment, such that, for example, the screening is much stronger in aqueous
solution than in the interior of a protein. Polarization is a cooperative many-body effect. A model trained on
small clusters is unlikely to generalize reliably to the condensed phase if it captures polarization only
implicitly. Borrowing the underlying mechanism from physics, PENNe instead models polarization explicitly and
self-consistently, with electrostatics separated into two parts: the interactions of a permanent charge
distribution predicted by the network, and the induced response of that distribution to its environment.

\emph{Permanent electrostatics.} The permanent charge distribution of each atom consists of a core charge at
the nucleus and $K$ charges on virtual sites, displaced from the nucleus by a bounded distance, whose
positions and charges are predicted by the network. Together, these charges represent the atomic monopole,
dipole, and higher multipole moments, which allows the model to describe anisotropic features of atomic
interactions, such as those caused by lone pairs. Each virtual-site charge is modeled as a diffuse,
exponentially decaying distribution, and each core charge is modeled as a point charge, so that the Coulomb
interaction is damped where charge distributions overlap at short range---an effect known as charge
penetration---and approaches the point-charge limit at larger separations. The permanent electrostatic energy
is
\begin{equation}
  E_{\mathrm{Coul}} = k_C \sum_{a<b} q_a q_b\, \mathcal{K}(r_{ab}; w_a, w_b),
  \label{eq:coulomb}
\end{equation}
where $k_C$ is the Coulomb constant, the sum runs over all pairs of charges $a$ and $b$ (nuclear cores and
virtual sites) on different atoms, $q_a$ is the charge at site \emph{a} and $w_a$ the width of its
distribution, and $\mathcal{K}$ is the interaction kernel for two diffuse charges (see
Section~\ref{sec:si-nonbonded}).

\emph{Polarization.} To describe polarization, PENNe models the virtual sites as Drude oscillators
(Figure~\ref{fig:induction}b);\cite{lamoureux2003drude} each site is attached by a spring to its unrelaxed
position predicted by the neural network and can be displaced by the electric field of the surrounding
charges. Given the predicted site charges, the force constant is chosen such that the combined linear response
of the sites of each atom reproduces its network-predicted polarizability $\alpha_i$. Because each induced
dipole in turn changes the field experienced by all other sites, the displacements must be determined
self-consistently. PENNe obtains them by minimizing the sum of the electrostatic and spring energies with
respect to the displacements $\boldsymbol{\delta}_{i,\kappa}$ of all sites,
\begin{equation}
  \min_{\{\boldsymbol{\delta}_{i,\kappa}\}} \Bigl[ E_{\mathrm{Coul}}^{\mathrm{soft}}
  (\{\mathbf{x}_{i,\kappa} + \boldsymbol{\delta}_{i,\kappa}\})
  + \sum_{i,\kappa} U_{\mathrm{spring}}(\lVert \boldsymbol{\delta}_{i,\kappa} \rVert) \Bigr],
  \label{eq:relaxation}
\end{equation}
where $\mathbf{x}_{i,\kappa}$ is the unrelaxed position of virtual site $\kappa$ of atom $i$. The minimization
is carried out iteratively, with Anderson acceleration.\cite{anderson1965acceleration} The spring potential
$U_{\mathrm{spring}}$, taken from the QMPFF force field,\cite{donchev2005qmpff} is harmonic for small
displacements, but stiffens at larger ones to confine each site to within a distance $t$ of its unrelaxed
position (see Section~\ref{sec:si-nonbonded}).

Two further choices determine what the polarization energy contains. The interactions that drive the
relaxation are evaluated not with the full kernel of Eq.~\ref{eq:coulomb} but with a softened kernel, the far
component of the \emph{u}-series decomposition,\cite{predescu2020useries} which equals $1/r$ beyond a
switching distance $\sigma_{\mathrm{pol}}$ and is smoothly attenuated at shorter distances
(Figure~\ref{fig:induction}a). The induced response is thus driven mainly by intermediate- and long-range
fields (Figure~\ref{fig:induction}b), whereas short-range effects, where the overlap of electron densities
limits the accuracy of a simple electrostatic model, are left to the learned short-range energy. This
softening, together with the confining spring potential, also prevents the polarization catastrophe---the
unphysical runaway polarization that can occur when induced dipoles approach one another closely. The
polarization energy is then defined as the change in energy upon relaxation (Figure~\ref{fig:induction}c),
\begin{equation}
  E_{\mathrm{pol}} = \Bigl[ E_{\mathrm{Coul}}^{\mathrm{soft}}(\text{relaxed})
  + \sum_{i,\kappa} U_{\mathrm{spring}} \Bigr] - E_{\mathrm{Coul}}^{\mathrm{soft}}(\text{unrelaxed}).
  \label{eq:polarization}
\end{equation}

It contains both the favorable electrostatic energy gained as the sites relax and the energy required to
stretch the springs, with the latter representing the energy needed to distort the electron density of each
atom. The permanent electrostatic energy $E_{\mathrm{Coul}}$, evaluated with the full kernel on the unrelaxed
charge distribution, is unaffected by the relaxation, so that permanent and induced contributions remain
cleanly separated.

Because the charges, site positions, and polarizabilities are all predicted from the local chemical
environment, this scheme combines the flexibility of a learned model with the many-body form of polarization;
the model learns from the training clusters how strongly each atom responds to an electric field, and the
self-consistent relaxation determines how these responses combine in larger systems. The self-consistent
relaxation (Eq.~\ref{eq:relaxation}) adds little to the computational cost; on H100 and H200 GPUs, it reduced
throughput by approximately 15\% for a 1566-atom system and by less than 4\% for systems of more than 16,000
atoms (see Section~\ref{sec:throughput} and Table~\ref{tab:si-timings-penne}).

\subsection{Training data and protocol}
\label{sec:training}

The training set consists mainly of QM data for small molecules and molecular clusters, covering elements H,
Li, Be, B, C, N, O, F, Na, Mg, Si, P, S, Cl, K, Br, and I\@. Using the many-body expansion of the
energy,\cite{hankins1970mbe} with each body corresponding to a molecule, we divided the energy of each cluster
into three classes of contributions (see Table~\ref{tab:training-data}):

\begin{table}[t]
  \caption{
  Reference methods used for each part of the training set, with the size of the corresponding training
  systems.
  }
  \label{tab:training-data}
  \centering
  \small
  \begin{threeparttable}
    \begin{tabular}{@{}l>{\raggedright\arraybackslash}p{4.6cm}rrr@{}}
      \toprule
      Contribution & Reference method & Median atom & Max.~atom & Number of \\
      & & count & count & data points \\
      \midrule
      Monomer deformation & $\omega$B97M-V/def2-TZVPPD & 29 & 201 & 18.0M \\
      Two-body interaction & CCSD(T), PNO-LCCSD(T*)-F12b/aVDZ, and ML-corrected MP2 & 32 & 144 & 56.4M \\
      Nonadditive many-body & MP2/aVDZ + CFDM dispersion & 56 & 268 & 6.5M \\
      Liquid droplets (forces only) & DES-XFF\cite{donchev2026desxff} & 800 & 1000 & 0.2M \\
      \bottomrule
    \end{tabular}
  \end{threeparttable}
\end{table}

\begin{itemize}
  \item
    The \emph{deformation energies} of individual molecules (monomers), that is, the changes in their energies
    as their geometries change, were computed with DFT using the \mbox{$\omega$B97M-V} functional and the
    \mbox{def2-TZVPPD} basis set.\cite{mardirossian2017wb97mv,weigend2005def2,rappoport2010property}
  \item
    The \emph{two-body interaction energies} of pairs of molecules (dimers) were computed at the
    coupled-cluster level of accuracy, using canonical CCSD(T),\cite{raghavachari1989ccsdt}
    \mbox{PNO-LCCSD(T*)-F12b} with the \mbox{aug-cc-pVDZ-F12} (\mbox{aVDZ-F12}) basis
    set,\cite{peterson2008f12,sylvetsky2017augf12} or ML-corrected MP2 (MP2 energies corrected to the
    coupled-cluster level with a machine-learned model). \mbox{PNO-LCCSD(T*)-F12b} is an explicitly correlated
    local approximation to CCSD(T) that is applicable to larger
    dimers.\cite{schwilk2017pnolccsd,ma2017pnof12,werner2018pno,adler2007f12,werner2020molpro} For
    \mbox{PNO-LCCSD(T*)-F12b} calculations, we omit the F12 suffix of the basis set in the remainder of the
    text for the sake of brevity.
  \item
    The \emph{nonadditive many-body interaction energies} of trimers and larger clusters, that is, the part of
    their interaction energy not accounted for by the sum of two-body terms, were computed with MP2/aVDZ (aVDZ
    denotes the \mbox{aug-cc-pVDZ} basis set\cite{dunning1989ccpvdz,kendall1992aug}) and supplemented with a
    correction for MBD obtained from the CFDM (see Section~\ref{sec:si-cfdm}).
\end{itemize}

The MBD correction is needed because MP2 describes dispersion only at the pairwise
level.\cite{gonthier2019threebody} Nonadditive dispersion, whose leading three-body contribution is the
Axilrod--Teller--Muto triple-dipole term,\cite{axilrod1943triple,muto1943} first appears at third order in the
intermolecular interaction and is thus absent from MP2 many-body
energies.\cite{huang2015mp2atm,rezac2015threebody} The CFDM includes MBD to all orders in the dipole coupling.
Accounting for MBD has been shown to be important for accurate condensed-phase
simulation.\cite{donchev2026desxff}

The training set also includes a smaller set of liquid configurations: spherical droplets cut from
liquid-phase simulations of water and nine small organic compounds (Table~\ref{tab:training-data}; the
compounds are listed in Section~\ref{sec:si-loss}). For these configurations, we fit only forces computed with
\mbox{DES-XFF},\cite{donchev2026desxff} a force field parameterized solely against QM data; no bulk
properties, such as densities, were used as targets.

The training loss is a weighted sum of squared-error terms (see Section~\ref{sec:si-loss}). For each QM
dataset, the loss includes a term for either monomer deformation energies or molecular-cluster interaction
energies, as appropriate. On DFT-generated data, additional terms fit forces, dipole moments, electrostatic
potentials, atomic polarizabilities, and $C_6$ coefficients; for the liquid droplets, only forces are fit.

In contrast to the total-energy protocols used for most MLIPs, we fit each energy directly using the many-body
expansion of the energy: for dimers, the two-body interaction energy; for trimers, the nonadditive three-body
energy; and so on. All QM interaction energies computed for this work, both for the training data and for the
benchmarks of Section~\ref{sec:results}, were corrected for basis-set superposition error (BSSE) with the
counterpoise method.\cite{boys1970counterpoise,gray2022cp} During training, all energy components needed for
the many-body expansion are batched together and computed within a single forward pass. The interaction energy
is then regressed directly against the QM reference. This allows different levels of theory (DFT, MP2, and
coupled-cluster theory) to be combined within one training set without conflicting labels---an approach that
draws on our earlier experience fitting physics-based interaction models to QM data.\cite{donchev2026desxff}

To assess the role of the explicit physical terms, we trained an ablated model, \mbox{PENNe-nonpol}, in which the
polarization term is omitted while the architecture and training protocol are otherwise unchanged; we report
results for this variant throughout. We also attempted to train models without any explicit nonbonded terms.
Such models could not be fit to our interaction-energy training data, however, because the training set
includes clusters whose molecules are far enough apart that no two atoms on different molecules are within the
message-passing cutoff of each other. A purely local model exchanges no messages between such molecules and
thus necessarily predicts an interaction energy of zero, whereas the reference interaction energy, which at
these separations is dominated by electrostatics, polarization, and dispersion, is nonzero. Fitting
interaction energies directly exposes this limitation but does not cause it; local message-passing
architectures such as ours can be fit to total energies and forces in the conventional
way.\cite{batzner2022nequip,batatia2022mace} For any model without explicit long-range terms, regardless of
how it is trained, the predicted energy of two fragments separated by more than the cutoff is exactly the sum
of their separate energies, so the implied interaction energy is again zero. This is a central motivation for
the explicit long-range terms that a growing number of MLIPs now include. Unless otherwise noted, our use of
``PENNe'' below refers to the full, polarizable model.

\section{Results}
\label{sec:results}

\subsection{PENNe reproduces local coupled-cluster interaction energies for systems larger than those in its
  coupled-cluster training data}
\label{sec:qm-benchmarks}

\begin{figure}[t]
  \centering
  \includegraphics[width=\textwidth]{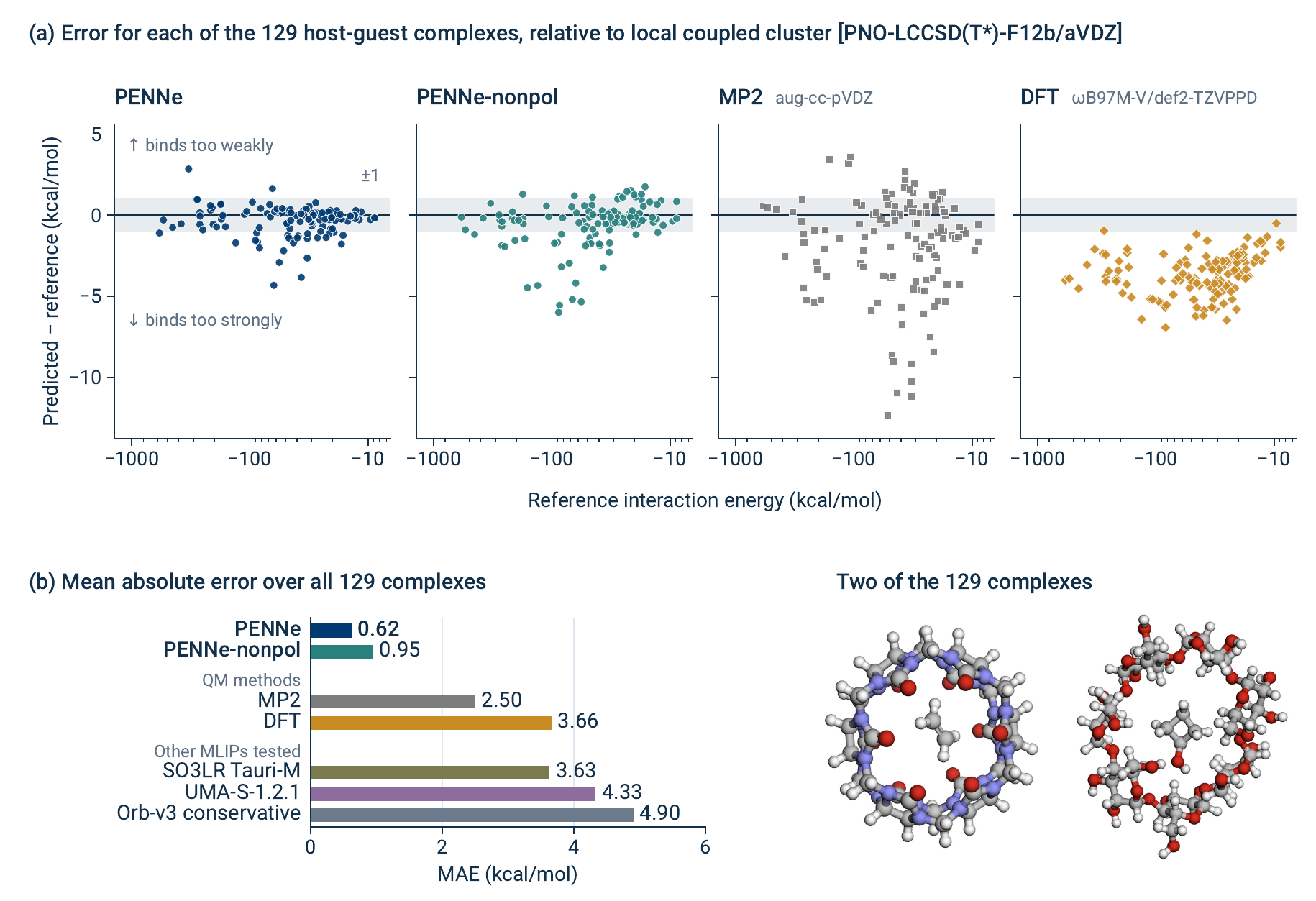}
  \caption{
  Host-guest interaction-energy errors for 129 complexes. (a)~Predicted-minus-reference error of each complex
  relative to \mbox{PNO-LCCSD(T*)-F12b/aVDZ} for both PENNe variants, MP2/aVDZ, and DFT
  (\mbox{$\omega$B97M-V/def2-TZVPPD}), plotted against the reference interaction energy on a logarithmic axis, with
  the strongest binders to the left. Negative errors indicate binding that is too strong, and the shaded band
  marks $\pm$1~kcal\,mol$^{-1}$. (b)~MAEs for these methods and the most accurate model from each of the three
  best-performing external model families, selected by set-wide MAE: SO3LR \mbox{Tauri-M}, \mbox{UMA-S-1.2.1},
  and \mbox{Orb-v3} conservative. The renderings show two of the 129 complexes.
  }
  \label{fig:host-guest}
\end{figure}

\begin{table}[t]
  \caption{
  QM benchmark MAEs (kcal\,mol$^{-1}$). In each column, bold and italic values are the lowest and
  second-lowest entries, respectively. QM methods are listed first, followed by the external models in
  alphabetical order (size variants ordered S, M, L) and both PENNe variants. Protein-ligand entries are
  set-wide MAEs over individual cutouts, rather than averages of target MAEs. Dashes indicate values that are
  unpublished, were not computed, or are not applicable (\mbox{$\omega$B97M-V/def2-TZVPPD} is the reference
  level for TorsionNet500).
  }
  \label{tab:qm-benchmarks}
  \centering
  \small
  \setlength{\tabcolsep}{4pt}
  \begin{threeparttable}
    \begin{tabular}{@{}lrrrrrrr@{}}
      \toprule
      Model & Host-guest & Protein-ligand & PLF547 & QUID & PLA15 & GlcMal & TorsionNet500 \\
      \midrule
      $\omega$B97M-V/def2-TZVPPD & 3.66 & 0.91 & 0.17 & 0.35 & -- & 0.56 & -- \\
      MP2/aVDZ & 2.50 & 0.99\tn{d} & 0.26 & 1.27 & -- & 0.63 & -- \\
      \midrule
      AceFF-2-OMOL & 5.98 & 2.64 & 0.95 & 0.70 & 5.33 & 0.81 & 0.26 \\
      AIMNet2-2025 & 5.41 & 2.56 & 0.83 & 0.66 & 9.42 & 1.21 & 0.47 \\
      MACE-POLAR-1-M\tnote{c} & -- & -- & 0.37 & 0.27 & 3.35 & -- & -- \\
      MACE-POLAR-1-L\tnote{c} & -- & -- & 0.47 & 0.26 & 3.68 & -- & -- \\
      Orb-v3 conservative & 4.90 & 8.38 & 0.40 & 0.58 & 11.57 & \textbf{0.51} & 0.08 \\
      SO3LR Tauri-S & 3.68 & 2.33 & 0.91 & 1.23\tn{a} & 3.74 & 1.37 & 0.81\tn{b} \\
      SO3LR Tauri-M & 3.63 & 2.23 & 0.66 & 0.97\tn{a} & 3.81 & 1.36 & 0.62\tn{b} \\
      SO3LR Tauri-L & 4.28 & 1.97 & 0.73 & 0.60\tn{a} & 6.42 & 0.93 & 0.51\tn{b} \\
      UMA-S-1.2.1 & 4.33 & 11.25 & 0.27 & 0.62 & 12.86 & 0.57 & \textit{0.03} \\
      UMA-M-1.1 & 4.46 & 10.08 & 0.25 & 0.67 & 13.66 & \textbf{0.51} & \textbf{0.02} \\
      \midrule
      PENNe-nonpol & \textit{0.95} & \textit{0.37} & \textit{0.17} & \textbf{0.15} & \textit{2.91} & 0.83 & 0.43 \\
      PENNe & \textbf{0.62} & \textbf{0.26} & \textbf{0.15} & \textit{0.18} & \textbf{2.88} & 1.14 & 0.39 \\
      \bottomrule
    \end{tabular}
    \begin{tablenotes}\footnotesize
      \item[a]
        Our SO3LR Tauri QUID MAEs cover the 90 dimers with \mbox{LNO-CCSD(T)} reference energies (42
        equilibrium and 48 nonequilibrium) and thus differ from the published values for the 42 equilibrium
        dimers.\cite{so3lr2026tauri}
      \item[b]
        SO3LR Tauri TorsionNet500 entries are published MAEs relative to PBE0+MBD reference energies, the
        level of theory of its energy training data;\cite{so3lr2026tauri} all other TorsionNet500 entries are
        scored against our \mbox{$\omega$B97M-V/def2-TZVPPD} recomputation of the reference energies.
      \item[c]
        \mbox{MACE-POLAR-1} entries are published values\cite{batatia2026macepolar} (QUID values are from the
        \mbox{ML-PEG} benchmark site\cite{kasoar2026mlpeg}), not evaluations performed here.
      \item[d]
        MP2/aVDZ energies were obtained for 415 of the 449 protein-ligand cutouts (see
        Section~\ref{sec:qm-benchmarks}).
    \end{tablenotes}
  \end{threeparttable}
\end{table}

\begin{figure}[t]
  \centering
  \includegraphics[width=\textwidth]{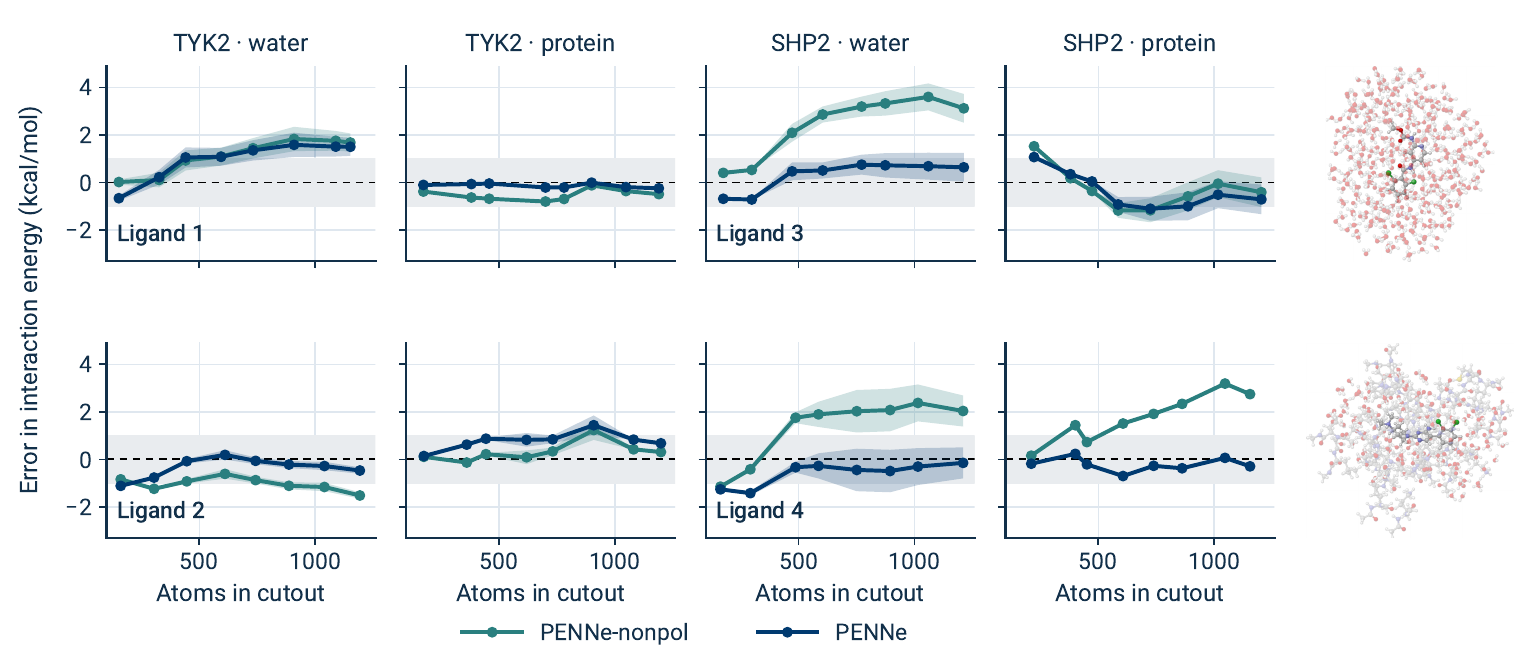}
  \caption{
  PENNe interaction energies follow the size dependence of the reference as the environment of the ligand
  grows. Interaction-energy error as a function of system size for ligands in water and in protein
  environments (TYK2 and SHP2 systems). Shaded bands represent a partial estimate of the uncertainty of the
  composite reference (see Section~\ref{sec:si-composite}). Errors of the polarizable PENNe variant show no
  consistent underbinding as the cutout grows, whereas the errors of \mbox{PENNe-nonpol} exhibit a bias toward
  underbinding in three of the four series for the charged SHP2 ligands.
  }
  \label{fig:size-scaling}
\end{figure}

\begin{figure}[t]
  \centering
  \includegraphics[width=0.92\textwidth]{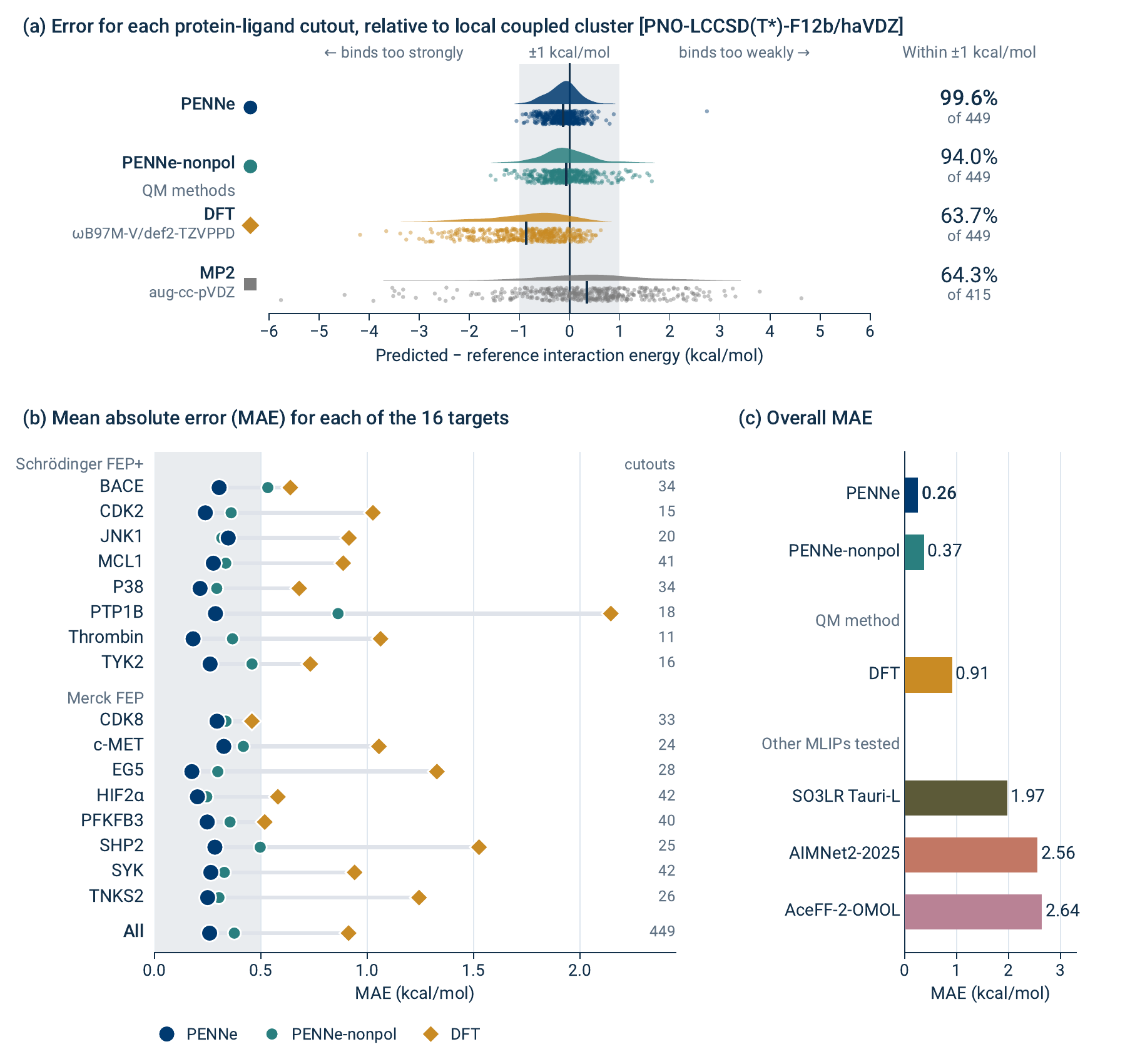}
  \caption{
  Protein-ligand interaction-energy errors relative to \mbox{PNO-LCCSD(T*)-F12b/haVDZ}\@.
  (a)~Predicted-minus-reference error for each of the 449 cutouts with both PENNe variants and two QM methods,
  DFT (\mbox{$\omega$B97M-V/def2-TZVPPD}) and MP2/aVDZ\@. Each point is one cutout, the curve above each row shows
  the distribution of errors, and the vertical tick marks the mean signed error. The shaded band marks
  $\pm$1~kcal\,mol$^{-1}$, and the percentages give the fraction of cutouts within it. MP2 energies were
  obtained for 415 of the cutouts; MP2 is thus omitted from (b) and (c). (b)~MAEs of both PENNe variants and
  DFT for each of the 16 targets; the shaded region marks MAEs below 0.5~kcal\,mol$^{-1}$. The All row weights
  each cutout equally. (c)~Set-wide MAEs of the same three methods and of three external MLIPs: SO3LR
  \mbox{Tauri-L}, \mbox{AIMNet2-2025}, and \mbox{AceFF-2-OMOL}\@. These are the most accurate models from the
  three model families with the lowest MAEs among the eight external models we evaluated; MLIPs that we were
  unable to evaluate are not represented. Figure~\ref{fig:si-per-target} presents the per-target comparison
  for all eight as a heatmap.
  }
  \label{fig:protein-ligand}
\end{figure}

We first assessed accuracy on QM benchmarks. For monomer deformation energies of drug-like molecules in our
internal benchmark suites, the two PENNe variants attained energy root-mean-square errors (RMSEs) of
approximately 0.4~kcal\,mol$^{-1}$ and component-wise force RMSEs of approximately 0.8~kcal\,mol$^{-1}$
Å$^{-1}$. These errors are comparable to, and in some cases larger than, those of the other MLIPs we
evaluated. A similar pattern is observed for monomer deformation energies on the
GlcMal\cite{marianski2016glcmal} and TorsionNet500\cite{rai2022torsionnet} benchmarks shown in
Table~\ref{tab:qm-benchmarks}, where both PENNe variants have mean absolute errors (MAEs) comparable to those
of some models and up to $\sim$0.6~kcal\,mol$^{-1}$ higher than those of the best-performing models we tested.
In our tests of PENNe models of different sizes, monomer-deformation accuracy on both internal and external
benchmarks improved as the network was made larger, and the size of the production model presented in this
work (with approximately 700,000 parameters) reflects a balance between this accuracy and evaluation
throughput. Noncovalent-interaction accuracy, in contrast, was largely insensitive to the size of the network,
and PENNe models much smaller than the production model remained accurate, consistent with the explicit
long-range terms reducing the representational burden on the network. On the host-guest interaction-energy
benchmarks, protein-ligand interaction-energy benchmarks, and external noncovalent benchmarks described below,
the two PENNe variants were the most accurate of the methods we evaluated.

\emph{Host-guest complexes.} We considered a set of 129 host-guest complexes. Many of these systems are highly
charged and subject to strong many-body polarization and non-negligible MBD, making them a demanding
extrapolation test. Relative to \mbox{PNO-LCCSD(T*)-F12b} interaction energies (see Methods for the basis
sets),\cite{schwilk2017pnolccsd,ma2017pnof12,werner2018pno,adler2007f12,werner2020molpro} PENNe achieved a
set-wide MAE of 0.62~kcal\,mol$^{-1}$, approximately fourfold lower than that of MP2/aVDZ
(2.50~kcal\,mol$^{-1}$) and 5.8-fold below that of SO3LR \mbox{Tauri-M} (3.63~kcal\,mol$^{-1}$), the most
accurate of the evaluated external MLIPs (Figure~\ref{fig:host-guest}). DFT at the
\mbox{$\omega$B97M-V/def2-TZVPPD} level,\cite{mardirossian2017wb97mv,weigend2005def2,rappoport2010property}
itself far more computationally demanding than any of the MLIPs, systematically overbound these complexes (MAE
3.66~kcal\,mol$^{-1}$). Removing polarization (\mbox{PENNe-nonpol}) increased the MAE to
0.95~kcal\,mol$^{-1}$.

\emph{System-size scaling.} Beyond accuracy at a given system size, a physically sound model should capture
how the interaction energy of a ligand changes as its environment grows, a property that short-range MLIPs,
which neglect interactions beyond their cutoff, do not always reproduce.\cite{yue2021shortrange} We
constructed concentric protein and solvent cutouts of up to $\sim$1200 atoms surrounding four ligands (two
each from the TYK2\cite{wang2015fep} and SHP2\cite{schindler2020merck} systems), increasing either the protein
radius or the number of explicit water molecules. Because full \mbox{PNO-LCCSD(T*)-F12b} calculations are
prohibitive at these system sizes, the reference interaction energies were computed with a composite many-body
approach (see Section~\ref{sec:si-composite}), which shares parts of the approximation hierarchy used for the
training data---notably MP2/aVDZ for three-body contributions and the CFDM for MBD\@. The interaction energies
predicted by PENNe followed the size dependence of these references across the full range, with errors that
remained below approximately 1.6~kcal\,mol$^{-1}$ in magnitude and showed no consistent underbinding as the
cutouts grew (Figure~\ref{fig:size-scaling}). The errors of \mbox{PENNe-nonpol}, in contrast, were higher
(between 2 and 4~kcal\,mol$^{-1}$) for the larger cutouts in three of the four series for the charged SHP2
ligands, indicating that explicit polarization is needed to capture how the interaction energy of a charged
ligand evolves with its environment. The shaded bands in Figure~\ref{fig:size-scaling} represent a partial
uncertainty estimate for the composite reference that does not include all sources of reference error.

\emph{Protein-ligand cutouts from free-energy benchmark suites.} We evaluated interaction energies for 449
protein-ligand cutouts (mean size of 228 atoms) drawn from the Schrödinger FEP+\cite{wang2015fep} and Merck
FEP\cite{schindler2020merck} benchmark suites for free-energy perturbation (FEP) calculations (eight targets
each), using \mbox{PNO-LCCSD(T*)-F12b/haVDZ} references (haVDZ denotes the \mbox{heavy-aug-cc-pVDZ-F12} basis set,
in which diffuse functions are added only to non-hydrogen atoms). The interaction energies predicted by PENNe
and \mbox{PENNe-nonpol} agreed closely with the references across the full set (MAEs of 0.26 and 0.37
kcal\,mol$^{-1}$, respectively; 99.6\% and 94.0\% of cutouts within 1 kcal\,mol$^{-1}$, respectively;
Figure~\ref{fig:protein-ligand}a). The two QM methods we evaluated had MAEs approximately 3.5 to 4 times
larger than those of PENNe, despite being far more computationally demanding. The
\mbox{$\omega$B97M-V/def2-TZVPPD} MAE was 0.91~kcal\,mol$^{-1}$, with 63.7\% of cutouts within
1~kcal\,mol$^{-1}$ and with interaction energies that were too attractive for most cutouts. Due to hardware
memory limitations, we were unable to obtain energies with MP2/aVDZ for 34 systems. On the remaining subset,
MAEs were 0.99~kcal\,mol$^{-1}$, 0.25 kcal\,mol$^{-1}$, and 0.37~kcal\,mol$^{-1}$ for MP2, PENNe, and
\mbox{PENNe-nonpol}, respectively. On a per-target basis, the PENNe variants were the two most accurate models
for all 16 targets, with PENNe MAEs between 0.18 and 0.35~kcal\,mol$^{-1}$ (Figure~\ref{fig:protein-ligand}b).
Figure~\ref{fig:protein-ligand}c compares the set-wide MAEs with those of the most accurate model from each of
the three best-performing external model families among those we evaluated; the per-target comparisons for all
evaluated external models appear in Figure~\ref{fig:si-per-target}.

\emph{Additional QM benchmarks.} Table~\ref{tab:qm-benchmarks} summarizes MAEs for our internal host-guest and
protein-ligand benchmarks together with those for five additional public benchmarks. Three of them test
noncovalent interactions relevant to drug binding. PLF547 contains 547 complexes of ligands with protein
fragments, such as amino-acid side chains, and PLA15 contains 15 ligands complexed with their complete protein
active sites (259 to 584 atoms). Both sets use reference interaction energies derived from \mbox{MP2-F12} and
\mbox{DLPNO-CCSD(T)}\cite{riplinger2013dlpno,riplinger2013triples} calculations; for PLA15, these were used
for the two-body (ligand-fragment) interaction energies, and the nonadditive contributions were computed with
DFT\@.\cite{kriz2020plf547pla15} QUID\cite{puleva2025quid} contains dimers of up to 64 atoms that model
ligand-pocket interaction motifs at equilibrium and nonequilibrium geometries. We evaluated the 90 dimers (42
equilibrium and 48 nonequilibrium) for which QUID provides \mbox{LNO-CCSD(T)} reference interaction energies;
the authors of QUID validated this level of theory against quantum Monte Carlo calculations for the
equilibrium dimers. The other two benchmarks test intramolecular conformational energies:
GlcMal\cite{marianski2016glcmal} contains conformers of glucose and $\alpha$-maltose with
\mbox{DLPNO-CCSD(T)/CBS} reference energies, and TorsionNet500\cite{rai2022torsionnet} contains torsional
energy profiles of 500 drug-like molecular fragments. For TorsionNet500, we recomputed the reference energies
at the \mbox{$\omega$B97M-V/def2-TZVPPD} level used for our monomer training data and scored all models
against them except SO3LR Tauri. For the SO3LR family of models, Table~\ref{tab:qm-benchmarks} lists the
published MAEs relative to PBE0+MBD, the level of theory used in the models' training
data.\cite{so3lr2026tauri}

Both PENNe variants had lower MAEs on PLF547 and PLA15 than any of the evaluated external models: 0.15 and
0.17~kcal\,mol$^{-1}$ on PLF547 and 2.88 and 2.91~kcal\,mol$^{-1}$ on PLA15 for PENNe and \mbox{PENNe-nonpol},
respectively. The larger errors on PLA15 are examined in Section~\ref{sec:si-pla15}. Some external models had
lower MAEs on GlcMal and TorsionNet500, both of which test intramolecular conformational energies rather than
intermolecular interactions; as noted above, this is the regime in which the production model trades some
accuracy for throughput. QUID MAEs were 0.18 and 0.15~kcal\,mol$^{-1}$ for PENNe and \mbox{PENNe-nonpol},
respectively. \mbox{MACE-POLAR-1-L} and \mbox{MACE-POLAR-1-M} values in the table are published results, which
are available for three benchmarks;\cite{batatia2026macepolar} licensing restrictions prevented us from
evaluating those models directly.

\subsection{PENNe reproduces the properties of liquid water and organic liquids}
\label{sec:liquids}

\begin{figure}[t]
  \centering
  \includegraphics[width=0.9\textwidth]{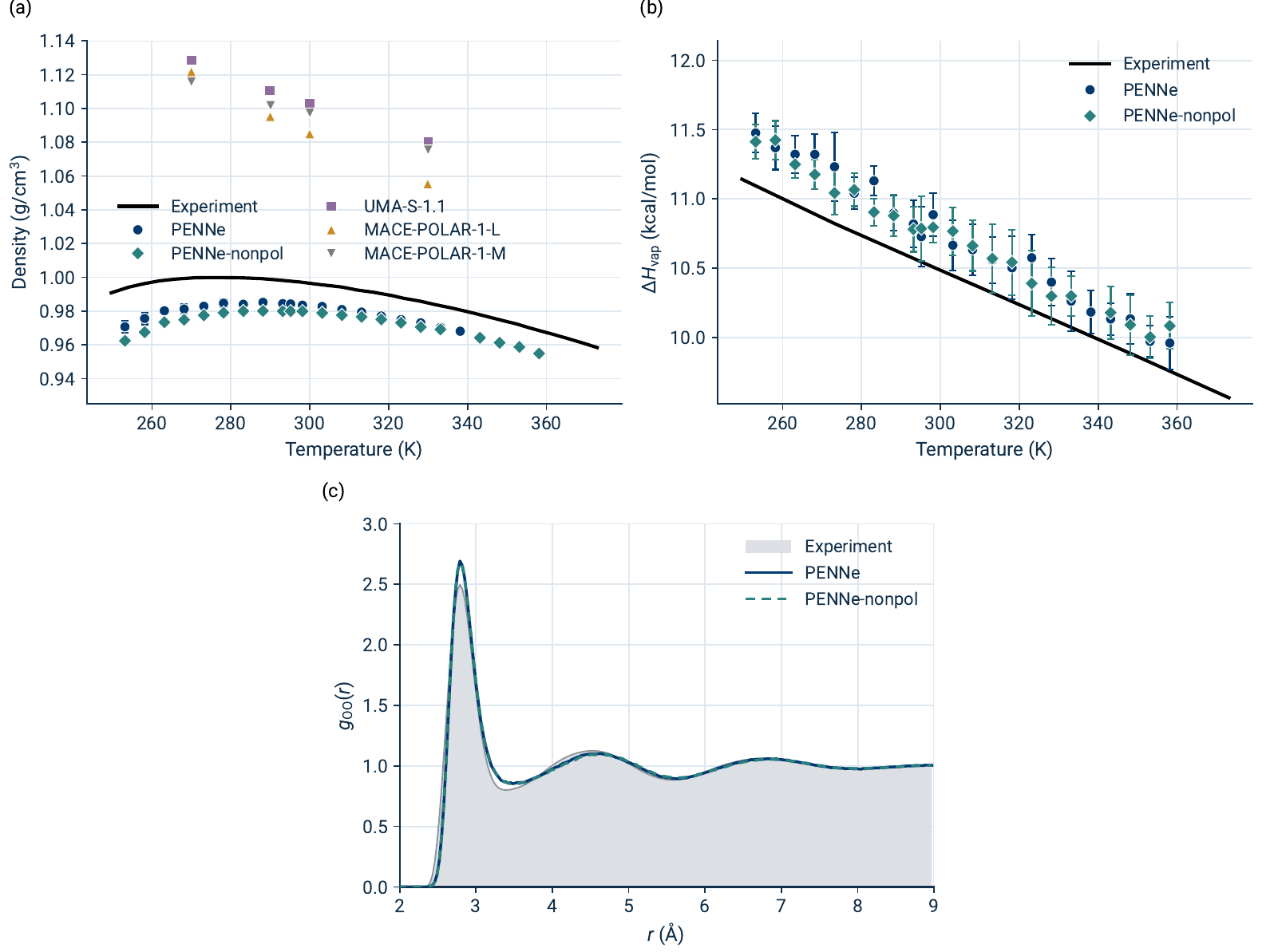}
  \caption{
  Properties of liquid water. (a)~Density of neat water as a function of temperature. (b)~Enthalpy of
  vaporization, $\Delta H_{\mathrm{vap}}$. (c)~Oxygen-oxygen radial distribution function of liquid water at
  ambient conditions. In (a) and (b), experimental references for the
  density\cite{wagner2002iapws,speedy1987supercooled} and the enthalpy of vaporization\cite{wagner2002iapws}
  are shown as solid lines; PENNe and \mbox{PENNe-nonpol} are shown as points, with error bars indicating the
  associated confidence intervals. Markers in (a) show the densities predicted by the external models
  \mbox{MACE-POLAR-1-L},\cite{batatia2026macepolar} \mbox{MACE-POLAR-1-M},\cite{batatia2026macepolar} and
  \mbox{UMA-S-1.1},\cite{uma2025} digitized from the \mbox{MACE-POLAR-1} preprint.\cite{batatia2026macepolar}
  In (c), the gray shaded region shows the function derived from X-ray and neutron scattering
  experiments,\cite{soper2013rdf} and the solid and dashed lines show PENNe and \mbox{PENNe-nonpol},
  respectively, which nearly coincide.
  }
  \label{fig:water}
\end{figure}

The temperature dependence of the density of liquid water, which passes through a maximum near 4~$^\circ$C,
reflects a balance between hydrogen-bond organization and thermal disruption and has sometimes been
incorporated into empirical water models through fitting.\cite{abascal2005tip4p2005} Both PENNe variants
tracked the experimental density\cite{wagner2002iapws,speedy1987supercooled} over the simulated range
(approximately 253--358~K), including the presence of a density maximum (Figure~\ref{fig:water}a). Near room
temperature, our simulations slightly underestimated the density (0.984 and 0.980~g~cm$^{-3}$ for PENNe and
\mbox{PENNe-nonpol}, respectively, at 298.15~K, compared with 0.997~g~cm$^{-3}$ experimentally), whereas the
external MLIPs shown for comparison (\mbox{MACE-POLAR-1-L} and
\mbox{MACE-POLAR-1-M},\cite{batatia2026macepolar} and \mbox{UMA-S-1.1}\cite{uma2025}) overestimated it by
approximately 10\% across the temperature range, likely having inherited this deviation from the
\mbox{$\omega$B97M-V} reference data of their OMol25 training set\cite{levine2025omol25} rather than from
their architectures. Batatia et~al.\cite{batatia2026macepolar}~reached the same conclusion, noting that models
with substantially different architectures trained on the same data agree closely on the density.

We note that PENNe's training data included large clusters of water labeled with highly accurate forces
computed with \mbox{DES-XFF}\@.\cite{donchev2026desxff} Our simulations did not account for nuclear quantum
effects (NQEs). Simulation studies have not reached a consensus on the magnitude, or in some cases, the sign
of the effect of NQEs on the density of liquid water, and most water models predict that NQEs leave the
density essentially unchanged or lower it.\cite{ceriotti2016nqe,markland2018nqe,cheng2019water} In
path-integral simulations, however, \mbox{DES-XFF} reproduced the experimental densities of both light and
heavy water, and comparison with classical simulations indicated that NQEs increase the density of liquid
water at all temperatures studied, by 1.4\% at room temperature and by as much as 5\% in the supercooled
regime.\cite{donchev2026desxff} The underestimation of the density that we observed with classical sampling
(1.3\% and 1.7\% at 298.15~K for PENNe and \mbox{PENNe-nonpol}, respectively, increasing to 2.3\% and 3.1\% at
253~K) is consistent in sign with this prediction and comparable to it in magnitude. Classical and
path-integral simulations with \mbox{DP-CC}, a water-specific deep neural-network potential trained at the
CCSD(T) level,\cite{liu2026dpcc} also found that NQEs increase the density, although the reported effect is
smaller than our residual. The enthalpy of vaporization, which probes the energetic organization of the liquid
more directly, was reproduced to within approximately 4\%; at 298.15~K, PENNe and \mbox{PENNe-nonpol} gave
10.9 and 10.8~kcal\,mol$^{-1}$, respectively, compared with 10.51~kcal\,mol$^{-1}$
experimentally.\cite{wagner2002iapws} Both variants remained within approximately 0.4~kcal\,mol$^{-1}$ of
experiment over the simulated range (Figure~\ref{fig:water}b). For the enthalpy of vaporization of water,
\mbox{DES-XFF} predicted that NQEs lower the value by 0.64~kcal\,mol$^{-1}$ at room
temperature,\cite{donchev2026desxff} so the overestimation that we observed with classical sampling is
likewise consistent in sign with this prediction.

\begin{figure}[t]
  \centering
  \includegraphics[width=\textwidth]{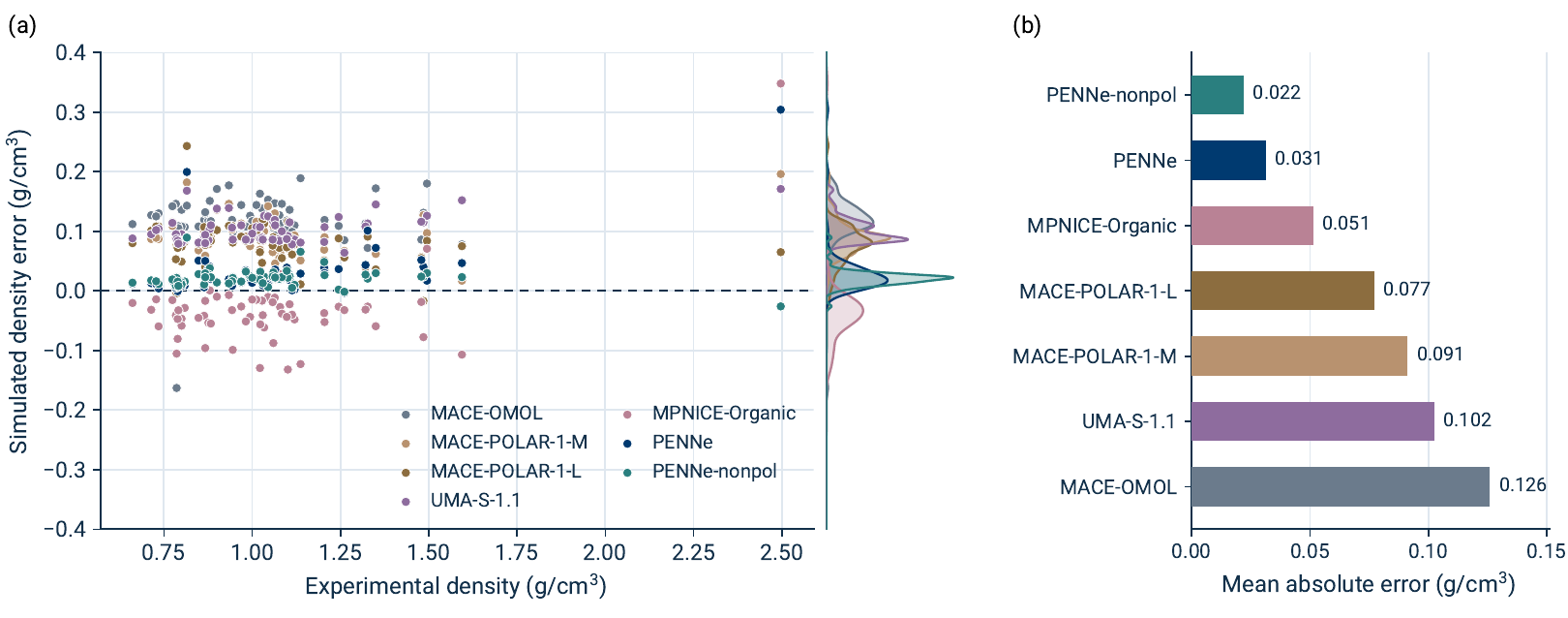}
  \caption{
  Residuals and MAEs of simulated organic-liquid densities. (a)~Signed density errors (simulation minus
  experiment) for both PENNe variants and for five external MLIPs, whose densities were taken from the
  corresponding publications,\cite{weber2025mpnice,batatia2026macepolar} plotted against the experimental
  densities of 61 organic liquids. Each liquid was simulated at the temperature of the experimental
  measurement. The curves on the right show the distribution of density errors for each model. The residual
  distributions of both PENNe variants are the narrowest and show a small positive bias. (b)~MAEs of the
  simulated densities across the same 61 liquids.
  }
  \label{fig:liquid-densities}
\end{figure}

We also examined the radial distribution functions (RDFs) of liquid water at ambient conditions
(Figures~\ref{fig:water}c and~\ref{fig:si-water-rdfs}). The oxygen-oxygen RDFs of PENNe and
\mbox{PENNe-nonpol} were nearly identical and closely followed the RDF derived from X-ray and neutron
scattering experiments,\cite{soper2013rdf} with the first peak at 2.8~Å in both simulation and experiment. The
remaining deviations, most notably a higher first peak in the simulations (2.7 compared with 2.5), can largely
be attributed to the neglect of NQEs in our simulations.\cite{ceriotti2016nqe}

For a broader condensed-phase test, we used the molecular-liquid density benchmark of Weber
et~al.\cite{weber2025mpnice} We compared both PENNe variants with five external MLIPs:
\mbox{MACE-OMOL},\cite{batatia2026macepolar} \mbox{MACE-POLAR-1-L} and
\mbox{MACE-POLAR-1-M},\cite{batatia2026macepolar} \mbox{MPNICE-Organic},\cite{weber2025mpnice} and
\mbox{UMA-S-1.1}.\cite{uma2025} \mbox{MPNICE-Organic} results are not available for 1-octanol, which was thus
removed from the benchmark, leaving 61 liquids. The simulated and experimental densities of the individual
liquids are listed in Table~\ref{tab:si-liquid-densities}. For both PENNe variants, the residual distributions
were the narrowest of all models evaluated and showed a small positive bias, that is, a slight overestimation
of the density (Figure~\ref{fig:liquid-densities}a), and their MAEs (0.031 and 0.022~g~cm$^{-3}$ for PENNe and
\mbox{PENNe-nonpol}, respectively, or approximately 3\% and 2\% of a typical density) were roughly a factor of
two below that of the best external model (\mbox{MPNICE-Organic}, 0.051~g cm$^{-3}$). The remaining models
spanned 0.08--0.13~g cm$^{-3}$ (Figure~\ref{fig:liquid-densities}b). Three of the 61 liquids (acetone,
benzene, and methanol) were also represented among the training droplets (see Section~\ref{sec:training});
excluding them, the MAEs were 0.032 and 0.022~g cm$^{-3}$ for PENNe and \mbox{PENNe-nonpol}, respectively, and
the ranking of all seven models was unchanged. The densities of organic liquids are the only condensed-phase
benchmark in this report on which \mbox{PENNe-nonpol} was more accurate than PENNe (the enthalpies of
vaporization of water obtained with the two variants differ by only 0.1~kcal\,mol$^{-1}$, which is within
their statistical uncertainty).

\subsection{PENNe predicts hydration free energies of neutral molecules and ions}
\label{sec:hydration}

\begin{figure}[t]
  \centering
  \includegraphics[width=\textwidth]{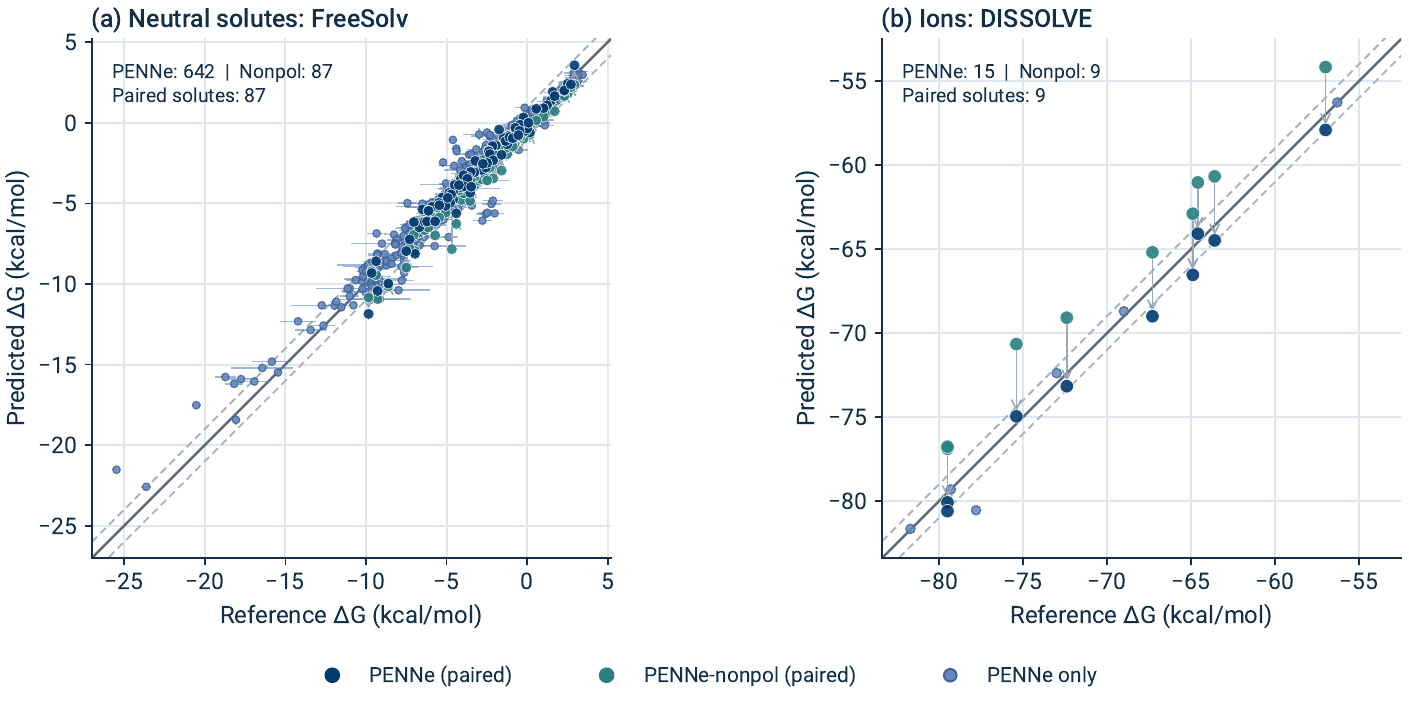}
  \caption{
  Hydration free energies of (a)~neutral FreeSolv molecules and (b)~DISSOLVE ions. Dark blue and teal circles
  show PENNe and \mbox{PENNe-nonpol} predictions for solutes with both models; lighter blue circles show
  predictions for solutes simulated with PENNe only. Arrows point from nonpolarizable to polarizable
  predictions. Horizontal error bars show the experimental uncertainties listed in FreeSolv, and vertical bars
  show the statistical uncertainties of the simulations. No per-ion reference uncertainties are available, but
  they were estimated by the authors of DISSOLVE to be approximately 1.5 kcal\,mol$^{-1}$. The diagonal marks
  exact agreement, and dashed lines mark deviations of $\pm$1 kcal\,mol$^{-1}$. Ionic predictions include a
  Galvani contribution fitted separately to each model's available ions; the bars do not include uncertainty
  in that fitted correction. Table~\ref{tab:hydration} separately summarizes results from the full sets and
  shared subsets.
  }
  \label{fig:hydration}
\end{figure}

Hydration free energies test the solute-water energetics of individual molecules as well as the quality of the
underlying water model against experiment. We evaluated all 642 neutral molecules in the FreeSolv
database\cite{mobley2014freesolv} with PENNe (Figure~\ref{fig:hydration}a). The MAE was 0.51~kcal\,mol$^{-1}$,
with an RMSE of 0.76~kcal\,mol$^{-1}$ and a mean signed error of $+0.16$~kcal\,mol$^{-1}$ (prediction minus
experiment). Of the 642 predictions, 88\% were within 1~kcal\,mol$^{-1}$ of experiment. The largest absolute
error was 3.95~kcal\,mol$^{-1}$; Section~\ref{sec:si-hydration} examines the larger errors, and
Table~\ref{tab:si-freesolv-outliers} lists the 20 largest.

Due to the high computational cost of these simulations, we limited our ablation test to a random subset of 87
of these molecules. On this shared subset, the MAEs were 0.43 and 0.53~kcal\,mol$^{-1}$ for PENNe and
\mbox{PENNe-nonpol}, respectively, with mean signed errors of +0.11 and $-0.44$~kcal\,mol$^{-1}$.
Table~\ref{tab:hydration} provides results from the full solute set and the shared subset. Both variants
retained sub-kcal\,mol$^{-1}$ MAEs for neutral hydration, although the \mbox{PENNe-nonpol} predictions were biased
toward more favorable hydration.

\begin{table}[t]
  \caption{
  Hydration free-energy errors in kcal\,mol$^{-1}$. Signed error is prediction minus reference; positive
  values indicate that the predicted hydration free energy is less favorable than the experimental reference
  value. All simulated results and the subset shared by both models are scored separately. Ionic predictions
  include a charge-dependent Galvani correction fitted separately to all available ions for each model.
  }
  \label{tab:hydration}
  \centering
  \small
  \begin{threeparttable}
    \begin{tabular}{@{}lllrrrr@{}}
      \toprule
      Dataset & Set & Model & $n$ & MAE & RMSE & Mean signed \\
      \midrule
      FreeSolv & All simulated & PENNe & 642 & 0.51 & 0.76 & $+0.16$ \\
      FreeSolv & Shared & PENNe & 87 & 0.43 & 0.56 & $+0.11$ \\
      FreeSolv & Shared & PENNe-nonpol & 87 & 0.53 & 0.73 & $-0.44$ \\
      DISSOLVE & All simulated & PENNe & 15 & 0.82 & 1.09 & $-0.57$ \\
      DISSOLVE & Shared & PENNe & 9 & 0.95 & 1.04 & $-0.74$ \\
      DISSOLVE & Shared & PENNe-nonpol & 9 & 2.97 & 3.08 & $+2.97$ \\
      \bottomrule
    \end{tabular}
  \end{threeparttable}
\end{table}

To place these results in context, we compared them with published FreeSolv results for two other MLIPs,
\mbox{FeNNix-Bio1(M)}\cite{ple2026timings} and $\lambda$-MACE,\cite{moore2026lambdamace} and with the
predictions of the general Amber force field (GAFF)\cite{wang2004gaff} that are distributed with
FreeSolv\cite{mobley2014freesolv,duarte2017freesolv} (Table~\ref{tab:freesolv}). Over all 642 molecules, the
GAFF predictions had an MAE of 1.11~kcal\,mol$^{-1}$ and an RMSE of 1.54~kcal\,mol$^{-1}$, approximately twice
the errors of PENNe. Because the published MLIP results cover different sets of molecules, we scored PENNe on
each of these sets and estimated the uncertainty of its RMSE on each by bootstrap resampling of the molecules.
\mbox{FeNNix-Bio1(M)} results are available for 640 molecules (its developers excluded two molecules whose
alchemical simulations were unstable). On these 640 molecules, PENNe had an MAE of 0.51~kcal\,mol$^{-1}$ and
an RMSE of 0.76~kcal\,mol$^{-1}$ (95\% bootstrap interval, 0.68--0.84~kcal\,mol$^{-1}$), compared with 0.70
and 0.98~kcal\,mol$^{-1}$ reported for \mbox{FeNNix-Bio1(M)}; PENNe's errors were lower both for the 466
molecules without halogens and for the 174 molecules that contain halogens. $\lambda$-MACE results are
available for two small subsets: 70 molecules selected for their relevance to medicinal chemistry, and 14
larger molecules for which the GAFF predictions have particularly large errors. On the first subset, PENNe had
an RMSE of 0.69~kcal\,mol$^{-1}$ (0.47--0.93~kcal\,mol$^{-1}$), compared with 0.59~kcal\,mol$^{-1}$ reported
for $\lambda$-MACE; on the second, PENNe had an RMSE of 0.95~kcal\,mol$^{-1}$ (0.51--1.32~kcal\,mol$^{-1}$),
compared with 1.37~kcal\,mol$^{-1}$ for $\lambda$-MACE\@. The intervals for these two subsets are wide, so we
do not regard either difference as conclusive.

\begin{table}[t]
  \caption{
  Hydration free-energy errors for FreeSolv molecules in kcal\,mol$^{-1}$, for PENNe and for other models with
  published results, scored against experiment on the molecules covered by the published results. The
  \mbox{FeNNix-Bio1(M)}\cite{ple2026timings} and $\lambda$-MACE\cite{moore2026lambdamace} values are those reported
  by the developers of these models. The PENNe errors and the errors of the GAFF predictions distributed with
  FreeSolv\cite{mobley2014freesolv,duarte2017freesolv} were computed for the same molecules. A dash indicates
  that a value was not reported.
  }
  \label{tab:freesolv}
  \centering
  \small
  \begin{threeparttable}
    \begin{tabular}{@{}lrlrr@{}}
      \toprule
      Molecules & $n$ & Model & MAE & RMSE \\
      \midrule
      All molecules & 642 & PENNe & 0.51 & 0.76 \\
      & & GAFF & 1.11 & 1.54 \\
      \midrule
      All except two molecules\tnote{a} & 640 & PENNe & 0.51 & 0.76 \\
      & & FeNNix-Bio1(M) & 0.70 & 0.98 \\
      & & GAFF & 1.11 & 1.54 \\
      \midrule
      \quad without halogens & 466 & PENNe & 0.46 & 0.69 \\
      & & FeNNix-Bio1(M) & 0.60 & 0.83 \\
      & & GAFF & 1.05 & 1.44 \\
      \midrule
      \quad with halogens & 174 & PENNe & 0.64 & 0.90 \\
      & & FeNNix-Bio1(M) & 0.98 & 1.30 \\
      & & GAFF & 1.29 & 1.78 \\
      \midrule
      Medicinal-chemistry subset\tnote{b} & 70 & PENNe & 0.46 & 0.69 \\
      & & $\lambda$-MACE & -- & 0.59 \\
      & & GAFF & 0.97 & 1.11 \\
      \midrule
      High-error subset\tnote{b} & 14 & PENNe & 0.70 & 0.95 \\
      & & $\lambda$-MACE & 1.19 & 1.37 \\
      & & GAFF & 4.18 & 4.63 \\
      \bottomrule
    \end{tabular}
    \begin{tablenotes}\footnotesize
      \item[a]
        The \mbox{FeNNix-Bio1(M)} results exclude methanesulfonyl chloride and 1,4-benzoquinone; its results for
        halogen-containing molecules were obtained with separately equilibrated solute and solvent
        charges.\cite{ple2026timings}
      \item[b]
        Subsets defined by the developers of $\lambda$-MACE:\cite{moore2026lambdamace} 70 molecules selected
        for their relevance to medicinal chemistry, and 14 larger molecules selected because the GAFF
        predictions for them have large errors.
    \end{tablenotes}
  \end{threeparttable}
\end{table}

We additionally evaluated 15 monovalent ions from DISSOLVE:\cite{nevolianis2023dissolve} eight carboxylate
anions and seven protonated amines (substituted ammonium ions) (Figure~\ref{fig:hydration}b,
Table~\ref{tab:hydration}). Our initial focus on protonated amines and carboxylates reflects the importance of
these ionizable groups in drug discovery.\cite{manallack2007pka} Some \mbox{PENNe-nonpol} simulations crashed
due to bond-breaking events, while all simulations performed in this work with PENNe ran stably, possibly
suggesting that explicit polarization can improve simulation stability for charged species; results are
available for nine ions with \mbox{PENNe-nonpol}, and the reported accuracy describes only those completed
cases. A more extensive ionic evaluation is in progress.

Comparison with single-ion reference values requires accounting for the Galvani potential
contribution.\cite{shi2020hydration} We estimated one charge-dependent correction by maximum likelihood for
each model, using all of its available ions (see Section~\ref{sec:si-hydration}). These corrections were
fitted to the same reference values used for scoring; the ionic errors thus describe agreement after reference
alignment. The fitted single-ion reference offset ($-0.7$ V) was found to be essentially identical for PENNe
and \mbox{PENNe-nonpol}.

After this correction, PENNe had an MAE of 0.82~kcal\,mol$^{-1}$ across all 15 ions. On the nine shared ions,
its MAE was 0.95~kcal\,mol$^{-1}$, compared with 2.97~kcal\,mol$^{-1}$ for \mbox{PENNe-nonpol}. Every completed
\mbox{PENNe-nonpol} ion had a positive residual, indicating hydration that was too weak. Its mean signed error was
+2.97~kcal\,mol$^{-1}$ (95\% stratified bootstrap interval, 2.55--3.48~kcal\,mol$^{-1}$). This bias occurred
for both cations and anions and thus cannot be removed by a Galvani correction, which acts with opposite signs
for the two charge classes. We attribute the systematic underhydration to the absence of an explicit
polarization response to the ionic electric field.

\subsection{PENNe folds the miniprotein CLN025 in an unbiased simulation}
\label{sec:folding}

\begin{figure}[t]
  \centering
  \includegraphics[width=0.84\textwidth]{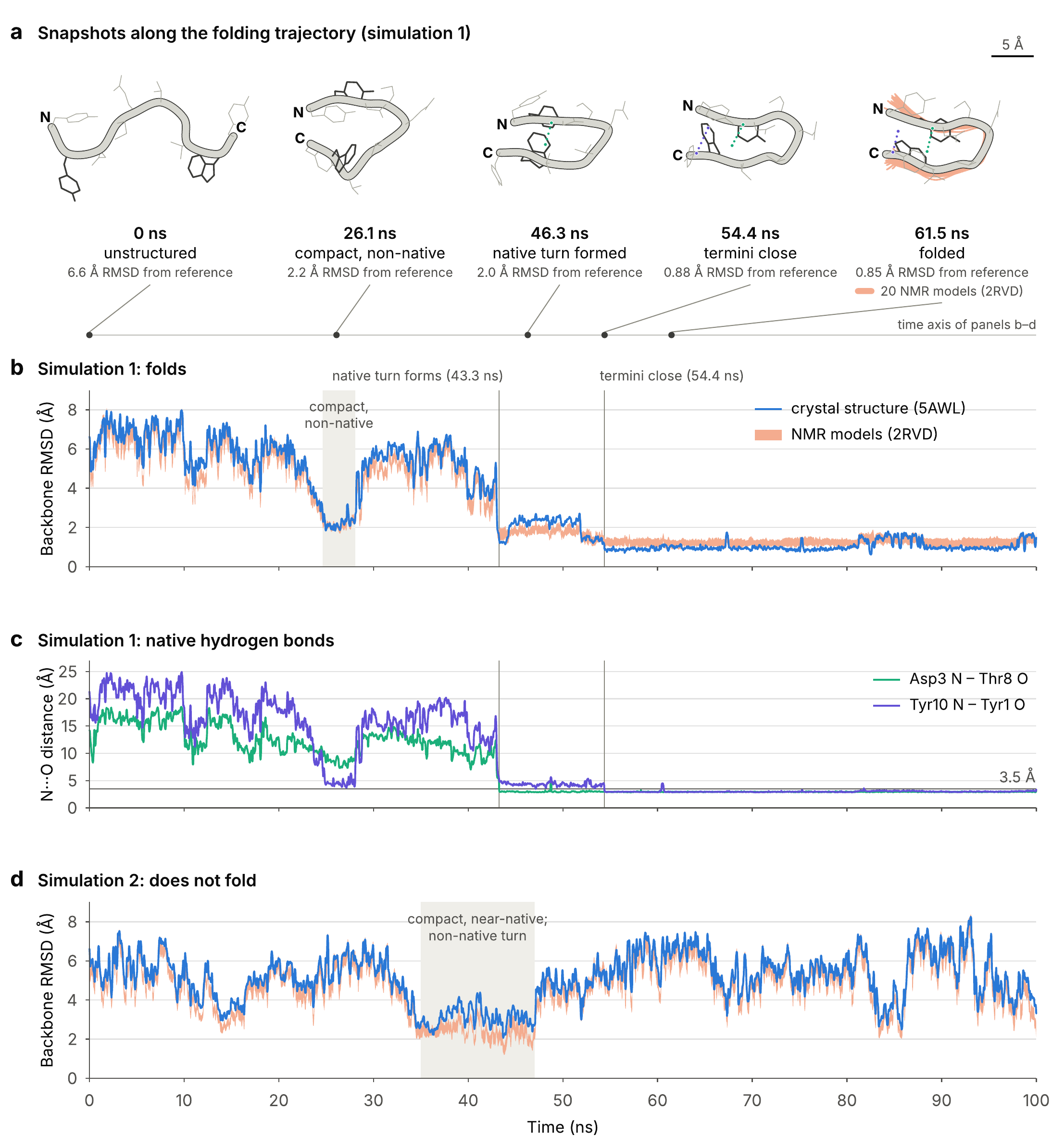}
  \caption{
  Folding of CLN025 in unbiased PENNe simulations at 322~K\@. (a)~Snapshots from simulation 1, labeled with
  the simulation time and backbone RMSD from the reference crystal structure (PDB 5AWL\cite{honda2008cln025}).
  For comparison with the experimentally determined solution structure, the folded conformation is superposed
  on the 20 models of the NMR ensemble (PDB 2RVD\cite{honda2008cln025}). Dotted lines mark the Asp3 N--Thr8 O
  and Tyr10 N--Tyr1 O hydrogen bonds for which the N$\cdots$O distance is below 3.5~Å\@. (b)~Backbone RMSD in
  simulation 1 from the crystal structure (PDB 5AWL; line) and from the 20 models of the NMR ensemble (PDB
  2RVD; band). (c)~N$\cdots$O distances for the two hydrogen bonds in simulation 1; the horizontal line marks
  3.5~Å\@. In (b) and (c), vertical lines mark formation of the native turn (43.3~ns) and closure of the
  termini (54.4~ns). (d)~Backbone RMSD in simulation 2, which did not fold. Shading marks a compact,
  non-native interval in (b) and a compact, near-native interval with a non-native turn in (d). Curves are
  100-ps running medians.
  }
  \label{fig:folding}
\end{figure}

As a test of PENNe's ability to describe intramolecular, protein-water, and water-water interactions
simultaneously, we simulated CLN025,\cite{honda2008cln025} a ten-residue miniprotein that folds into a
$\beta$-hairpin on a timescale of approximately 100 ns\cite{davis2012cln025} and for which both a crystal
structure (PDB 5AWL) and a solution NMR structure (PDB 2RVD) are available.\cite{honda2008cln025} We performed
two simulations of 100~ns each at 322~K, below the experimental melting temperature of
343~K,\cite{honda2008cln025} both starting from the same unstructured conformation with different randomly
assigned initial velocities. The starting system, in which the miniprotein has no native contacts (backbone
root-mean-square deviation (RMSD) of 6.6~Å from the crystal structure), was equilibrated with a classical
force field; all simulations reported here used PENNe only. No restraints, biasing potentials, or collective
variables were applied. Simulation and analysis details appear in Sections~\ref{sec:si-md-protocols}
and~\ref{sec:si-cln025}.

In one of the two simulations, the miniprotein folded (Figure~\ref{fig:folding}). For the first 43 ns it
remained disordered, apart from a compact, non-native conformation between 24.6 and 28.1~ns. At 43.3~ns the
native turn formed; the Asp3 N--Thr8 O hydrogen bond, which defines the native strand register, was present in
94\% of frames over the following 11 ns, while the termini remained apart. At 54.4~ns the termini closed, and
the hairpin persisted for the rest of the trajectory. From 55~ns onward, the Asp3 N--Thr8 O and Tyr10 N--Tyr1
O hydrogen bonds were present in 97\% and 95\% of frames, respectively, and the register-shifted Asp3 N--Gly7
O contact\cite{satoh2006chignolin,kuhrova2012chignolin} was never formed. The median backbone RMSD over this
interval was 0.98 Å from the crystal structure and 1.03--1.44~Å from the 20 models of the NMR ensemble; for
comparison, the crystal structure differs from the NMR models by 1.42--1.85~Å\@. For all non-hydrogen atoms,
the corresponding RMSDs were 3.10~Å and 1.92--2.44~Å, compared with 3.03--3.63~Å between the experimental
structures; the side chains thus more closely resemble the solution structure. Within the folded state, the
Tyr2 and Trp9 side chains alternated between a packed arrangement (ring separation of 4.7~Å, compared with
5.2~Å in the crystal structure and 4.1--4.6~Å in the NMR models) and a looser one (7.6~Å) that was observed in
26\% of frames, including most of the interval from 81 to 88~ns.

In the other simulation, the miniprotein did not fold. Between approximately 35 and 47~ns, it adopted compact
conformations with up to 9 of the 11 native residue contacts and a backbone RMSD as low as 1.8~Å from the
crystal structure, but with a different turn (Gly7 N--Pro4 O and Thr6 N--Asp3 O hydrogen bonds). The Asp3
N--Thr8 O hydrogen bond never persisted for more than 12~ps, and the miniprotein then returned to expanded
conformations.

\subsection{PENNe is fast enough for condensed-phase validation but not for routine biomolecular sampling}
\label{sec:throughput}

\begin{figure}[t]
  \centering
  \includegraphics[width=0.8\textwidth]{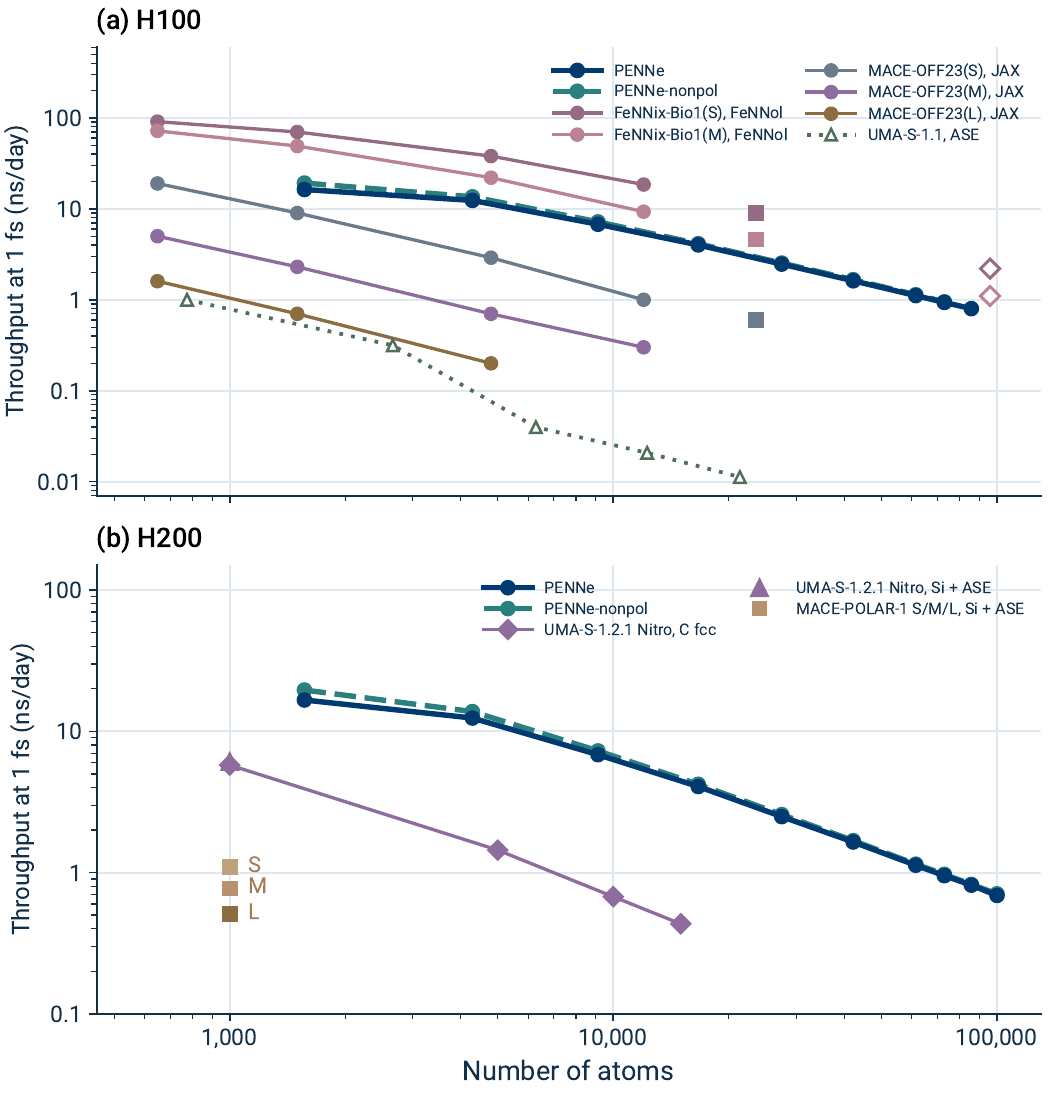}
  \caption{
  Single-GPU throughput on (a)~an H100 GPU and (b)~an H200 GPU, expressed as ns/day with a 1-fs time step, for
  systems of at least 600 atoms. Blue and teal curves show neat-water MD with PENNe and \mbox{PENNe-nonpol}.
  (a)~Where several implementations of a model have been benchmarked, the fastest reported one is shown. Solid
  curves and filled circles show FeNNol water simulations, including its JAX MACE port; squares show DHFR and
  open diamonds show 96,000-atom \mbox{Deep-HP} water runs.\cite{ple2026timings} Dotted curves and open
  triangles show ASE water timings for \mbox{UMA-S-1.1}.\cite{eastman2026timings} (b)~\mbox{UMA-S-1.2.1} Nitro
  carbon-fcc timings exclude integration;\cite{fairchem2026nitro} \mbox{UMA-S-1.2.1} Nitro and
  \mbox{MACE-POLAR-1} diamond-Si timings were computed with ASE, include velocity-Verlet integration overhead,
  and were digitized with approximately 3\% uncertainty.\cite{fairchem2026omol} The optimized A100/RTX~5090
  MACE results and all implementation details appear in Section~\ref{sec:si-timings}.
  }
  \label{fig:throughput}
\end{figure}

Because PENNe's computational cost grows much more slowly with system size than that of conventional
implementations of the electronic-structure methods used to generate its reference data, it is orders of
magnitude faster than those methods for the systems considered here. The cost of message passing scales
linearly with the number of atoms $N$, whereas the pairwise nonbonded terms scale as $N^2$ for isolated
systems and as $N \log N$ under periodic boundary conditions, for which they are evaluated with fast Fourier
transform (FFT)-based \emph{u}-series electrostatics.\cite{predescu2020useries,predescu2020midtown} We
measured single-GPU MD throughput for neat-water systems using a 1-fs time step on three different NVIDIA
GPUs: H100, H200, and A100. On an H100 GPU, throughput for PENNe and \mbox{PENNe-nonpol} was 16.3 and
19.2~ns/day, respectively, at 1566 atoms, and 1.11 and 1.14~ns/day at 61,467 atoms. On an H200 GPU, the
corresponding throughputs were 16.7 and 19.6~ns/day at 1566 atoms, and 1.13 and 1.15~ns/day at 61,467 atoms;
the largest system measured, with 100,086 atoms, ran at 0.689 and 0.707~ns/day (Figure~\ref{fig:throughput}).
The A100 results and all measured sizes are reported in Table~\ref{tab:si-timings-penne}. On H100 and H200
GPUs, the difference between the variants is largest for small systems and narrows for larger ones, in which
message passing dominates the cost and the self-consistent relaxation of Drude sites accounts for a smaller
fraction of the runtime.

Figure~\ref{fig:throughput} places these results alongside published single-GPU timings on the corresponding
hardware: \mbox{FeNNix-Bio1}, \mbox{MACE-OFF23}, and \mbox{UMA-S-1.1} on an H100
GPU,\cite{ple2026timings,eastman2026timings} and \mbox{UMA-S-1.2.1} Nitro and \mbox{MACE-POLAR-1} on an H200
GPU.\cite{fairchem2026nitro,fairchem2026omol} When multiple benchmarks using different backends were available
for the same model, the H100 panel shows the fastest reported implementation. We show \mbox{MACE-OFF23(S/M/L)}
in this panel; the SI includes \mbox{MACE-OFF24} and the alternative implementations. The H200
\mbox{MACE-POLAR-1} measurements use the official calculators with cuEquivariance. Optimized FastMACE and
\mbox{Symmetrix-XL} timings for \mbox{MACE-OFF} and \mbox{MACE-POLAR-1} were measured on A100 or RTX~5090 GPUs
and are reported separately in Section~\ref{sec:si-timings}.\cite{fastmace2026timings,
symmetrix2026timings,symmetrix2026prerelease} The published timings span different chemical systems and timed
operations; matching the GPU thus does not establish relative MD performance on a common setup.
Section~\ref{sec:si-timings} describes the compilation, its normalization, and the associated caveats.

These throughputs remain orders of magnitude below those of classical force fields, and approximately five
orders of magnitude below those of classical force fields on Anton~3,\cite{shaw2021anton3} a special-purpose
supercomputer for MD simulations. The nanosecond-timescale liquid simulations reported above are thus
comfortably within reach of direct PENNe simulation, whereas routine microsecond-timescale sampling of
protein-sized systems is not. The CLN025 simulations lie between these regimes; at 6679 atoms and with a
2.5-fs time step, each ran at approximately 21.0 ns/day on one H200 GPU, so that each 100-ns trajectory
required approximately five days.

\section{Limitations}
\label{sec:limitations}

Several limitations of the present study should be noted. First, accuracy is bounded by the coverage and level
of theory of the training data. Although two-body interaction energies are treated at the coupled-cluster
level, the nonadditive many-body contributions are computed at the MP2 level with a model-based (CFDM)
dispersion correction, and monomer deformation energies are computed at the DFT level. Although our benchmarks
indicate that PENNe reproduces local coupled-cluster interaction energies for complexes larger than its
training dimers, PENNe's intramolecular energies, which directly affect potential-energy surfaces and
conformational equilibria, remain at the DFT level. The folding of CLN025 in one of two simulations we
performed (see Section~\ref{sec:folding}) provides some limited evidence that the DFT-level intramolecular
energies do not prevent PENNe from reaching a native-like fold, but a single folding event is insufficient to
establish folding thermodynamics or kinetics. Second, MBD is described by a learned, local approximation to
the CFDM rather than by an explicit nonlocal model (see Section~\ref{sec:overview}), so its long-range
behavior is not enforced by construction. Third, all simulations reported here sample nuclear configurations
classically, and by the \mbox{DES-XFF} estimates,\cite{donchev2026desxff} the effect of the omitted NQEs is
comparable to or larger than the residual errors in the density and enthalpy of vaporization of water (see
Section~\ref{sec:liquids}). A path-integral treatment\cite{ceriotti2016nqe,markland2018nqe} with PENNe is
under active development and has yet to be carried out. Fourth, PENNe's throughput (see
Section~\ref{sec:throughput}) bounds the timescales accessible to direct simulation with the model.

Further limits on scope follow from the model's construction and training data. PENNe requires resonant
charges as input (see Section~\ref{sec:si-initial-values}), which presupposes a bond topology from which to
assign them, so systems without well-defined molecular graphs lie outside its domain. Reactive chemistry is
unsupported for two reasons: breaking bonds invalidates the resonant-charge assignment, and the training set
is restricted to configurations without broken bonds. In addition, the training set currently contains only
closed-shell, spin-restricted calculations, so open-shell chemistry is outside the model's scope. Ongoing
research aims to lift each of these restrictions.

\section{Discussion}
\label{sec:discussion}

We show here that PENNe, a physics-enhanced MLIP trained on QM and QM-derived data, accurately predicts
intermolecular interaction energies across diverse molecular systems and reproduces experimental thermodynamic
properties without having been fit to experimental data. Our electronic-structure benchmarks indicate that the
accuracy of PENNe for intermolecular interaction energies transfers to systems materially larger than its
coupled-cluster training systems. Its errors relative to \mbox{PNO-LCCSD(T*)-F12b} references were substantially
lower than those of the most accurate external MLIP we tested and, for the protein-ligand cutouts, more than
three times lower than those of \mbox{$\omega$B97M-V}; its predicted interaction energies also followed the size
dependence of composite references for cutouts of up to $\sim$1200 atoms. The external MLIPs we tested were
trained to reproduce DFT observables and were evaluated as published, so part of their error relative to
coupled-cluster references reflects their training data rather than their architectures. The experimental
benchmarks tested PENNe in conjunction with configurational sampling; PENNe reproduced the temperature
dependence of the density and enthalpy of vaporization of water, the densities of organic liquids, and the
hydration free energies of 642 neutral small molecules and 15 ionic solutes. In addition, in one of two
unbiased simulations, the miniprotein CLN025 folded from an unstructured conformation to within 1~Å backbone
RMSD of its crystal structure.

The polarization ablation provides controlled evidence, within this model family, that one of the explicit
physical terms improves accuracy. Including explicit polarization reduced the MAE from 0.95 to
0.62\,kcal\,mol$^{-1}$ for host-guest complexes and from 0.37 to 0.26\,kcal\,mol$^{-1}$ for protein-ligand
cutouts, and prevented the growth of errors with system size in three of the four protein and water cutout
series for the charged SHP2 ligands. For the nine ions with hydration predictions from both variants,
polarization reduced the MAE after reference alignment from 2.97 to 0.95\,kcal\,mol$^{-1}$ and replaced the
nonpolarizable model's systematic underhydration (mean signed error of $+2.97$~kcal\,mol$^{-1}$) with a
smaller bias toward overhydration ($-0.74$~kcal\,mol$^{-1}$). For neutral solutes, the difference was smaller
(polarization reduced the MAE from 0.53 to 0.43\,kcal\,mol$^{-1}$ on the 87 molecules evaluated with both
models), and the nonpolarizable variant was slightly more accurate for the densities of organic liquids. The
smaller benefit of explicit polarization for neutral solutes and liquid densities may reflect the fact that a
largely uniform mean polarization response can be absorbed into effective charges in homogeneous
environments,\cite{leontyev2011ecc} whereas this approximation is less effective for ionic hydration due to
the system's excess net charge. In protein interiors and binding sites, where the effective dielectric
constant is much lower than in aqueous solution,\cite{schutz2001dielectric} electrostatic interactions are
screened less and remain longer-ranged, and explicit polarization likely becomes more important.

The present analysis warrants several qualifications beyond the limitations discussed in Section\,3. For the
largest systems, the composite references carry only a partial uncertainty estimate (see Section\,S5), and,
more generally, agreement with a single reference method does not necessarily establish physical accuracy, as
high-level reference methods can disagree for large noncovalent complexes.\cite{alhamdani2021puzzle} A
separate caveat is that licensing restrictions limited our comparison to a representative rather than
exhaustive set of external MLIPs. Looking ahead, important next steps include extending coupled-cluster
coverage to the nonadditive many-body terms and monomer deformations, as well as carrying out path-integral
simulations to quantify PENNe's nuclear-quantum corrections and test whether PENNe's agreement with experiment
persists with these effects included.

The folding of CLN025 and of its parent peptide, chignolin, has been studied previously with MLIPs.
AI2BMD\cite{wang2024ai2bmd} reported folding and unfolding in unbiased 10-ns simulations started from
conformations drawn from a classical force-field trajectory, using a fragment-based DFT-trained potential for
the miniprotein and the AMOEBA force field\cite{ponder2010amoeba} for the solvent and protein-solvent
interactions. \mbox{FeNNix-Bio1},\cite{ple2026timings} which was trained on DFT data, was used to compute a
free-energy surface for chignolin (PDB~1UAO)\cite{honda2004chignolin} by enhanced sampling with a bias applied
along two backbone hydrogen-bond distances; the folded, misfolded, and unfolded states appear as minima on
this surface, but folding in unbiased simulations was not reported. The folding simulation reported here
differs in that folding occurred in unbiased dynamics from an unstructured conformation, with a single model
describing the miniprotein, the solvent, and their interactions. Further simulations are needed to determine
whether PENNe reproduces the experimental stability and folding rate of CLN025.

Like other current MLIPs, PENNe remains orders of magnitude slower than classical force fields. Although
simulations of small proteins over tens of nanoseconds are feasible (see Section~\ref{sec:folding}), it is
still too slow for both the microsecond-timescale sampling of protein-ligand systems and the large numbers of
free-energy calculations on which structure-based drug discovery relies.

\section{Methods}
\label{sec:methods}

\subsection*{Reference quantum chemistry}

Interaction energies for the host-guest and protein-ligand cutout benchmarks were computed at the
\mbox{PNO-LCCSD(T*)-F12b} level using the \mbox{aug-cc-pVDZ-F12} basis set for host-guest systems and the
\mbox{heavy-aug-cc-pVDZ-F12} basis set for protein-ligand cutouts (abbreviated in the main body as aVDZ and
haVDZ, respectively, with the F12 suffix omitted for
brevity);\cite{schwilk2017pnolccsd,ma2017pnof12,werner2018pno,adler2007f12,werner2020molpro} comparison DFT
calculations used the \mbox{$\omega$B97M-V} functional\cite{mardirossian2017wb97mv} with the
\mbox{def2-TZVPPD} basis set. All interaction energies, for every method and basis set, were corrected for
BSSE with the counterpoise method.\cite{boys1970counterpoise} The perturbative triples contribution was scaled
by the ratio of the \mbox{MP2-F12} and MP2 correlation energies (denoted T*), and density fitting was used in
all MP2 calculations. Each host-guest complex and protein-ligand cutout was taken from one randomly selected
frame of a force-field-based MD simulation of the solvated system. Basis sets and pseudopotentials for
individual elements, frozen-core definitions, and the remaining settings are given in
Sections~\ref{sec:si-qm-calculations} and~\ref{sec:si-qm-benchmarks}. Reference interaction energies for the
TYK2/SHP2 size-scaling cutouts were assembled from a composite many-body decomposition (see
Section~\ref{sec:si-composite}): two-body contributions were computed at the \mbox{PNO-LCCSD(T*)-F12b/haVDZ}
level and three-body contributions at the MP2/aVDZ level, MBD was included with the CFDM, and four-body and
higher-order electrostatic contributions were estimated with an internal polarizable oscillator model, whose
estimated error defines the uncertainty bands in Figure~\ref{fig:size-scaling}.

\subsection*{Machine-learned interatomic potentials}

PENNe and \mbox{PENNe-nonpol} were trained as described in Section~\ref{sec:training}, with the loss function
given in Section~\ref{sec:si-loss}. Optimization used schedule-free AdamW\cite{loshchilov2019adamw,
defazio2024schedulefree} (learning rate 10$^{-3}$, 40 epochs, eight GPUs); the complete set of hyperparameters
is listed in Table~\ref{tab:si-hyperparameters}. Monomer energies were fit through energy differences within
each batch rather than as absolute energies. For interaction-energy data, an additional loss term penalizes
the deviation of the summed explicit nonbonded contributions from the reference energy (for dimers, only when
the molecules are more than 5~Å apart), and the MBD readout was regressed onto the CFDM contribution to the
nonadditive energies. The QM comparison includes \mbox{UMA-M-1.1} and \mbox{UMA-S-1.2.1};\cite{uma2025}
\mbox{AIMNet2-2025};\cite{anstine2025aimnet2,nayal2026benchmark} \mbox{Orb-v3}
conservative;\cite{rhodes2025orbv3} \mbox{AceFF-2-OMOL};\cite{farr2026aceff} and SO3LR \mbox{Tauri-S},
\mbox{Tauri-M}, and \mbox{Tauri-L}\@.\cite{so3lr2026tauri} All eight external models yielded predictions for
every entry in each of the seven QM datasets. Figures~\ref{fig:host-guest}b and~\ref{fig:protein-ligand}c
show, for the respective benchmark, the most accurate model (lowest set-wide MAE) from each of the three
best-performing external model families, where variants of one model, such as SO3LR \mbox{Tauri-S}, -M, and -L
or the two UMA models, constitute a family; Table~\ref{tab:qm-benchmarks} lists all eight, and
Figure~\ref{fig:si-per-target} compares them for each protein-ligand target. All energies in
Table~\ref{tab:qm-benchmarks} are reported in kcal\,mol$^{-1}$; MAEs weight each system equally. Because we
were unable to evaluate \mbox{MACE-OMOL}, \mbox{MACE-POLAR-1}, or \mbox{MPNICE-Organic} ourselves, all results
presented here for these models, including the \mbox{MACE-POLAR-1} entries in Table~\ref{tab:qm-benchmarks},
were taken from the corresponding publications, as were the \mbox{UMA-S-1.1} results for water and organic
liquids.\cite{weber2025mpnice,batatia2026macepolar}

\subsection*{Condensed-phase simulations}

Liquid densities and enthalpies of vaporization were computed from MD simulations with PENNe and
\mbox{PENNe-nonpol} using classical nuclear sampling. Each liquid was simulated at its experimental reference
temperature(s) and compared with experiment at the same temperature. All PENNe simulations used periodic
boundary conditions and the NPT ensemble at 1~atm, with a Monte Carlo barostat\cite{chow1995mcbarostat} and a
thermostat that combines global velocity rescaling with weak Langevin coupling.\cite{bussi2007langevin}
Electrostatic interactions were evaluated with the \emph{u}-series decomposition,\cite{predescu2020useries}
dispersion was evaluated explicitly within a cutoff distance (11~Å for the water and organic-liquid
simulations and 9~Å for the hydration free-energy and CLN025 simulations) with a uniform-density correction to
the energy beyond that distance, and the Drude sites were relaxed self-consistently at every time step.
Starting configurations were prepared by brief relaxation with a classical force field. Water and the organic
liquids were simulated in cubic boxes with an initial edge length of 30~Å, using a 1-fs time step and three
replicas of 1.5~ns each. Further details of the simulation protocols are given in
Section~\ref{sec:si-md-protocols}.

Hydration free energies were computed for neutral FreeSolv molecules and for an initial subset of DISSOLVE
ions by alchemical simulation at 298.15~K in cubic boxes with an initial edge length of 35~Å (FreeSolv: seven
windows of 0.7~ns each, a 2.5-fs time step, X--H bond lengths constrained using an
implementation\cite{lippert2007integrators} of \mbox{M-SHAKE},\cite{krautler2001mshake} and constrained water
geometries; DISSOLVE: 26 windows of 1~ns each, a 1-fs time step, and no constraints);
Sections~\ref{sec:si-md-protocols} and~\ref{sec:si-hydration} describe the simulation protocols, the coverage,
the error statistics, the maximum-likelihood Galvani corrections, and the uncertainties shown. The interval
reported for the ionic mean signed error was obtained from 10,000 bootstrap resamples drawn separately for
cations and anions, with the Galvani correction refitted in each resample.

The CLN025 simulations (sequence YYDPETGTWY with charged termini) used a cubic box with an initial edge length
of 40.7~Å that contained four Na$^+$ and two Cl$^-$ ions, together with the time step and constraints of the
FreeSolv simulations. The unstructured starting conformation was the final frame of a 1.2-ns simulation at
1000~K with a classical force field, started from the crystal structure. RMSDs were computed after
least-squares fitting on the 40 backbone atoms, and a hydrogen bond was counted as formed when the N$\cdots$O
distance was at most 3.5~Å and the N--H$\cdots$O angle was at least 135$^\circ$ (see
Sections~\ref{sec:si-md-protocols} and~\ref{sec:si-cln025}).

\section*{Acknowledgments}

We thank Elizabeth Decolvenaere, Sam May, Andrew Parker, Jocelyn Sunseri, and Anna Sviripa for assistance with
data generation; Brent A.~Gregersen, Xinyi Guo, Adam McLaughlin, and \mbox{Avery} Parr for assistance with software
used during the early development of this project; and Keir Adams, Panagiotis Angelikopoulos, Michael
Eastwood, John L.~Klepeis, Robert T.~McGibbon, \mbox{Andrew} G.~Taube, and Jonathan Vandermause for helpful discussions
and feedback. We also thank Eric Martens for editorial assistance.

\clearpage

\setcounter{topnumber}{2}
\setcounter{section}{0}
\setcounter{figure}{0}
\setcounter{table}{0}
\setcounter{equation}{0}
\renewcommand{\thesection}{S\arabic{section}}
\renewcommand{\thefigure}{S\arabic{figure}}
\renewcommand{\thetable}{S\arabic{table}}
\renewcommand{\theequation}{S\arabic{equation}}
\renewcommand{\theHsection}{S\arabic{section}}
\renewcommand{\theHfigure}{S\arabic{figure}}
\renewcommand{\theHtable}{S\arabic{table}}
\renewcommand{\theHequation}{S\arabic{equation}}

\begin{center}
  {\LARGE\bfseries Supporting Information\par}
\end{center}

\begin{center}
  \textit{PENNe: Enabling Quantum-Mechanical Accuracy at Biomolecular Scale}
\end{center}

\section{Architecture and training of PENNe}
\label{sec:si-architecture}

\subsection{Overview}
\label{sec:si-overview}

PENNe is an equivariant message-passing neural-network interatomic potential. It predicts the total energy of
an $N$-atom system as the sum of learned per-atom energies, plus the nonbonded energies produced by
physics-based terms with network-predicted parameters (Eq.~\ref{eq:total-energy} of the main text). Each atom
$i$ is specified by its chemical species $s_i$ and nuclear position $\mathbf{r}_i$, and carries a set of
features. The features are (i)~a scalar (invariant) embedding of dimension $d_s,$
$\mathbf{h}_i \in \mathbb{R}^{d_s}$; (ii)~a set of $C = 8$ vector (equivariant) features
$\mathbf{v}_i = \{\mathbf{v}_{i,\kappa} \}_{\kappa=1}^C$, $\mathbf{v}_{i,\kappa} \in \mathbb{R}^3$; and (iii)
a set of physics-based features: core charges, virtual-site charges, virtual-site charge widths, atomic
polarizabilities, and atomic $C_6$ coefficients. The scalar features, vector features, and some of the
physics-based features are refined over $T$ steps of message passing.

Each atom is associated with one core at its nucleus and $K = 4$ virtual sites. The virtual-site positions are
generated from the vector features produced by message passing. We evaluate permanent electrostatic
interactions using the core charges and the virtual-site charges at these positions. To describe polarization,
the virtual sites are then treated as Drude particles: each keeps its charge and charge width and is tethered
to its unrelaxed position with a spring potential, whose spring constant is chosen based on the predicted
polarizability of its atom. The Drude particles are relaxed self-consistently in the field of the core charges
and the other Drude particles. The change in energy upon relaxation gives the polarization energy. Dispersion
interactions are evaluated between atoms using their predicted $C_6$ coefficients and the distances between
their nuclei.

The hyperparameters of the model are listed in Table~\ref{tab:si-hyperparameters} and described in detail
below.

\begin{table}[tp]
  \caption{
  Hyperparameters of the PENNe model and its training.
  }
  \label{tab:si-hyperparameters}
  \centering
  \small
  \begin{tabular}{@{}lll@{}}
    \toprule
    Category & Parameter & Value \\
    \midrule
    Architecture & Message-passing cycles $T$ & 4 \\
    & Scalar embedding size $d_s$ & 64 \\
    & Vector channels / virtual sites ($C$/$K$) & 8 / 4 \\
    & Message MLP hidden sizes & $256,\;128$ \\
    & Readout MLP hidden sizes & $256,\;128$ \\
    & Activation & GELU \\
    & Species table size & 100 \\
    & Mixture of experts & H/heavy-atom experts (message network) \\
    & Core charge offsets $c_0$ / $c_{\alpha}$ & 1.0~$e$ / 0.2~$e$~Å$^{-3}$ \\
    & Virtual-site displacement cap & 0.8~Å \\
    & Polarizability cap & 7.0~Å\textsuperscript{3} \\
    & Virtual-site charge-width range & 0.01--0.2~Å \\
    \addlinespace
    Radial basis & Type / number of basis functions & Fourier / 16 \\
    & Cutoffs $r_c^{(t)}$ (Å) & 6.0, 6.0, 6.0, 4.0 \\
    \addlinespace
    Physical terms & Coulomb kernel & diffuse exponential charge (clamp 0.1~Å) \\
    & Dispersion & pairwise $C_6$, softened within 6.0~Å \\
    & Polarization split $\sigma_{\mathrm{pol}}$ & 6.0~Å \\
    & Polarization & Drude SCF (Anderson depth 8, tolerance $10^{-4}$) \\
    & QMPFF spring cap $t$ & 1.0~Å \\
    & Many-body dispersion & MBD readout head \\
    \addlinespace
    Training & Optimizer & schedule-free AdamW \\
    & Learning rate / warmup & $10^{-3}$ / 1,000 steps \\
    & Weight decay & $10^{-5}$ \\
    & Gradient clipping (value) & 1.0 \\
    & Epochs & 40 \\
    & Validation fraction & 5\% \\
    & GPUs & 8 \\
    \bottomrule
  \end{tabular}
\end{table}

\subsection{Parameter values before message passing}
\label{sec:si-initial-values}

Scalar embeddings, core charges, and atomic polarizabilities are set to learned per-species values before
refinement with message passing. Vector features are set to zero. Virtual-site charge widths are set to
learned per-species values, restricted to $[0.01, 0.2]$ $\text{Å}$, and are not refined with message passing.
Core charge widths are zero in all calculations. Atomic $C_6$ coefficients are produced directly by the final
readout head, and thus do not have an initial value before message passing.

Each of the $C = 8$ vector channels is associated with one virtual site. The charges and positions of these
sites are refined during message passing, and the eight sites are converted into $K = 4$ virtual sites in the
readout stage (Section~\ref{sec:si-readout}). Before message passing, the charge of virtual site $\kappa$ on
atom $i$ is set to $q_{i,\kappa}^v = (Q_i^0 - q_i^{\mathrm{c}})/C$, where $v$ denotes a virtual site,
$\mathrm{c}$ denotes a core, $q_i^{\mathrm{c}}$ is the core charge of atom $i$, and $Q_i^0$ is the initial
atomic charge on atom $i$. Adding $q_i^{\mathrm{c}}$ and $\sum_{\kappa=1}^C q_{i,\kappa}^v$ yields $Q_i^0$.
For the initial atomic charges we use \emph{resonant charges}: symmetrized formal charges computed with the
msys library.\cite{si:msys} These charges are computed for each molecular graph in the system by averaging
over the formal charges of its allowed resonance structures. The sum of the resonant charges is equal to the
total system charge by construction. During message passing, charge is transferred antisymmetrically between
atoms, so that the total charge is always equal to the sum of the resonant charges, and hence to the total
system charge.

\subsection{Pairwise geometry}
\label{sec:si-geometry}

Each cycle $t = 1, \ldots, T$ operates on a distance-based pair list
$\mathcal{P}_t = \{(i, j) : r_{ij} < r_c^{(t)} \}$, where $r_{ij}$ is the distance between nucleus $i$ and
nucleus $j$, and $r_c^{(t)}$ is the distance cutoff in cycle $t$. For every pair $(i, j)$, we compute the
nucleus-nucleus distance $r_{ij}$; the nucleus-virtual distances $d_{ij,\kappa}^{nv}$ between nucleus $j$ and
each virtual site $\kappa$ on atom $i$; and the virtual-virtual distances $d_{ij,\kappa \kappa'}^{vv}$ between
virtual sites $\kappa$ and $\kappa'$ on atoms $i$ and $j$, respectively. The two sets of virtual distances are
\begin{equation}
  d_{ij,\kappa}^{nv} = \lVert \mathbf{r}_{ij} + \mathbf{v}_{i,\kappa} \rVert, \qquad d_{ij,\kappa
    \kappa'}^{vv} = \lVert \mathbf{r}_{ij} + \mathbf{v}_{i,\kappa} - \mathbf{v}_{j,\kappa'} \rVert,
  \label{eq:si-distances}
\end{equation}
where $\mathbf{r}_{ij} = \mathbf{r}_i - \mathbf{r}_j$. Nucleus-nucleus and nucleus-virtual distances are each
expanded in a Fourier radial basis with a smooth polynomial cutoff envelope,
\begin{equation}
  \phi_n^{(t)}(r) = \sin \left(\frac{n\pi r}{r_c^{(t)}}\right) \left[1 - \frac{r}{r_c^{(t)}}\right]_+^p,
    \qquad n = 1, \ldots, N_b,
  \label{eq:si-radial-basis}
\end{equation}
where $[x]_+ = \max(x, 0)$ denotes the positive part, $N_b$ is the number of basis functions, and $p = 6$ is
the exponent of the envelope cutoff. Virtual-virtual distances enter into message passing through their
relative distances $\Delta d_{ij,\kappa \kappa'}^{vv} = d_{ij,\kappa \kappa'}^{vv} - r_{ij}$, and are not
expanded in radial basis functions (Eq.~\ref{eq:si-message}).

All message outputs are multiplied by the edge taper
\begin{equation}
  w^{(t)}(r_{ij}) = \left[1 - \frac{r_{ij}}{r_c^{(t)}}\right]_+^2,
  \label{eq:si-taper}
\end{equation}
which ensures that each message vanishes with zero slope at the cutoff. The message network can produce a
nonzero output even when all radial basis functions vanish, so tapering the output keeps both the neighbor sum
and its gradient continuous as a pair crosses the cutoff.

\subsection{Message passing}
\label{sec:si-message-passing}

To form each message, we linearly map the pairwise and atomic features onto a common
$d_{\mathrm{int}}$-dimensional interaction space, and pass the sum through a multilayer perceptron (MLP) with
Gaussian error linear unit (GELU) activations:\cite{si:hendrycks2016gelu}
\begin{equation}
  \begin{aligned}
    \mathbf{m}_{ij} = \mathrm{MLP}_t \Bigl( & W_{nn}\,\boldsymbol{\phi}^{(t)}(r_{ij})
      + \Bigl[ \sum_{\kappa} W_{nv,\kappa}\,\boldsymbol{\phi}^{(t)}(d_{ij,\kappa}^{nv}) \Bigr]
      + W_{vv}\,\Delta \mathbf{d}_{ij}^{vv} + W_I\,\tilde{\mathbf{h}}_i^{(t)} \\
    & {} + W_J\,\tilde{\mathbf{h}}_j^{(t)} \Bigr).
  \end{aligned}
  \label{eq:si-message}
\end{equation}

Here $\mathbf{m}_{ij}$ is the message from $j$ to $i$, and each matrix $W$ maps its corresponding input to
dimension $d_{\mathrm{int}}$. The array $\Delta \mathbf{d}_{ij}^{vv}$ contains the relative distance
$\Delta d_{ij,\kappa \kappa'}^{vv}$ for each pair of virtual sites $\kappa$ and $\kappa'$.
$\tilde{\mathbf{h}}_i^{(t)}$ is the concatenation of $\mathbf{h}_i^{(t)}$ with the charges
$(q_i^{\mathrm{c}}, \{q_{i,\kappa}^v \}_{\kappa=1}^C),$ so that the evolving charge distribution feeds back
into the learned features. The message is tapered and rescaled,
$\tilde{\mathbf{m}}_{ij} = 10^{-2}\,w^{(t)}(r_{ij})\,\mathbf{m}_{ij}$. The dense layers of the message network
$\mathrm{MLP}_t$ are implemented as two-expert mixture-of-experts layers, with one expert specialized to
hydrogen and one to heavy atoms, chosen according to the species of the central atom $i$.

The message is partitioned into three different blocks: a scalar embedding update,
$\Delta \mathbf{h}_{ij} \in \mathbb{R}^{d_s}$; a charge-transfer coefficient, $\rho_{ij} \in \mathbb{R}$; and
$C$ vector coefficients $\mathbf{c}_{ij} \in [-0.5, 0.5]^C$. These drive the following updates:
\begin{gather}
  \mathbf{h}_i^{(t+1)} = \mathbf{h}_i^{(t)} + \sum_{j \in \mathcal{P}_t(i)} \Delta \mathbf{h}_{ij},
  \label{eq:si-scalar-update} \\
  q_{i,\kappa}^v \leftarrow q_{i,\kappa}^v - \frac{1}{C} \sum_{j \in \mathcal{P}_t(i)}(\rho_{ij} -
    \rho_{ji}),
  \label{eq:si-charge-update} \\
  \mathbf{v}_{i,\kappa}^{(t+1)} = \mathbf{v}_{i,\kappa}^{(t)} + \sum_{j \in \mathcal{P}_t(i)}
    c_{ij,\kappa}\,\mathbf{r}_{ij,\kappa}^v.
  \label{eq:si-vector-update}
\end{gather}

Here $\mathbf{r}_{ij,\kappa}^v = \mathbf{r}_{ij} + \mathbf{v}_{i,\kappa}$ is the displacement of virtual site
$\kappa$ of atom $i$ relative to the nucleus of atom $j$. The coefficients $\rho_{ij}$ and $\rho_{ji}$ are
independent network outputs, and their difference is the net charge transferred from atom $i$ to atom $j$. The
total charge is exactly conserved because $\sum_i \sum_{j \in \mathcal{P}_t(i)}(\rho_{ij} - \rho_{ji}) = 0$.
The vector update is a linear combination of displacement vectors, so it transforms in a covariant fashion
under rotations and reflections.

\subsection{Readout}
\label{sec:si-readout}

An MLP maps the features $\{\mathbf{h}_i, \lVert \mathbf{v}_{i,\kappa} \rVert, q_i^{\mathrm{c}},
q_{i,\kappa}^v \}$ onto an array that is partitioned into the atomic energy contribution $e_i$, the per-atom
contribution to the many-body dispersion (MBD) energy $e_i^{\mathrm{MBD}}$, and the parameters of the
physics-based nonbonded terms. This MLP does not use a mixture of experts. The nonbonded parameters are the
core charge $\tilde{q}_i^{\mathrm{c}}$, the dispersion coefficient $C_{6,i}$, and the polarizability
$\alpha_i$.

The $C$ vector channels are linearly projected onto $K$ virtual-site displacements, and each displacement is
bounded to $0.8\,\text{Å}$, through $\mathbf{v}_{i,\kappa} \leftarrow 0.8\,\text{Å} \cdot \tanh(\lVert
\mathbf{v}_{i,\kappa} \rVert)\,\mathbf{v}_{i,\kappa}/\lVert \mathbf{v}_{i,\kappa} \rVert$. The charges of the
resulting $K$ sites are scaled by $C/K$ to preserve the total virtual-site charge of each atom.

All nonbonded parameters produced by the MLP are subsequently transformed. The $C_6$ coefficient is
transformed as $C_{6,i} = \exp [4.5 + 7 \tanh(f_i^{C_6})]$, where $f_i^{C_6}$ is the raw $C_6$ output from the
readout MLP\@. The polarizability is predicted as a correction to its per-species initial value $\alpha_i^0$
and capped: $\alpha_i = \min(\alpha_i^0 + 0.1 f_i^{\alpha}, 7.0\,\text{Å}^3)$, where $f_i^{\alpha}$ is the raw
readout output.

The core charge is obtained from a positive transform with two offsets:
$\tilde{q}_i^{\mathrm{c}} = 2(f_i^{\mathrm{c}})^2 + c_0 + c_{\alpha} \alpha_i$, where $f_i^{\mathrm{c}}$ is
the raw output, $c_0 = 1.0$~$e$, and $c_{\alpha} = 0.2$~$e$~Å$^{-3}$. The constant offset ensures that every
core carries a charge of at least +1~$e$, so that the virtual sites generally carry negative charge. To
conserve the total atomic charge, we subtract $(\tilde{q}_i^{\mathrm{c}} - q_i^{\mathrm{c}})/K$ from the
charge of each virtual site. This redistributes charge between the core and its virtual sites while keeping
the atomic charge unchanged.

The polarizability-dependent offset increases the core charge by an amount proportional to $\alpha_i$. The
charge redistribution, in turn, leads to more negative virtual-site charges for more polarizable atoms. Since
the Drude spring constant scales as $(q_i^v)^2/\alpha_i$ (Eq.~\ref{eq:si-spring}), increasing the magnitude of
the virtual-site charges for more polarizable atoms keeps their Drude spring constants from becoming too
small. This in turn improves numerical stability.

\subsection{Nonbonded interactions}
\label{sec:si-nonbonded}

\emph{S1.6.1.~Electrostatics.} The Coulomb energy is
\begin{equation}
  E_{\mathrm{Coul}} = k_C \sum_{(a,b) \in \mathcal{I}} q_a q_b\,\mathcal{K}(r_{ab}; w_a, w_b),
  \label{eq:si-coulomb}
\end{equation}
where $k_C = 332.06$~kcal Å mol$^{-1}$ $e^{-2}$ is the Coulomb constant. The set $\mathcal{I}$ contains each
distinct pair of charged particles, excluding self-interactions and pairs belonging to the same host atom. It
consists of core-core, core-virtual, and virtual-virtual pairs. The kernel $\mathcal{K}$ describes the
interaction of diffuse, exponentially decaying charge distributions:
\begin{equation}
  \mathcal{K}(r_{ab}; w_a, w_b) = \frac{1}{\tilde{r}_{ab}} \left[1 - \left(1 + \frac{11}{16}
    \frac{\tilde{r}_{ab}}{w_{ab}} + \frac{3}{16} \left(\frac{\tilde{r}_{ab}}{w_{ab}}\right)^2 + \frac{1}{48}
    \left(\frac{\tilde{r}_{ab}}{w_{ab}}\right)^3\right) \exp \left(-
    \frac{\tilde{r}_{ab}}{w_{ab}}\right)\right].
  \label{eq:si-kernel}
\end{equation}

The distance is clamped from below at 0.1~Å, $\tilde{r} = \max(r, 0.1\;\text{Å})$. Virtual sites carry a
charge distribution width $w$, and cores have distribution widths $w = 0$. For two diffuse sites, the pair
width is $w_{ab} = \sqrt{(w_a^2 + w_b^2)/2}$. For one diffuse site $a$ and one point charge $b$, the pair
width is $w_a$\emph{.} For two point charges we use the Coulomb kernel $1/r_{ab}$. The diffuse damping
function, given by the term in square brackets, softens the Coulomb interaction at short range and approaches
unity for $\tilde{r} \gg w_{ab}$, where the kernel recovers the point-charge form $1/\tilde{r}_{ab}$.

For $r > 0.1\,\text{Å}$ and $w_a = w_b = w$, Equation~\ref{eq:si-kernel} is exactly the Coulomb integral for
two exponential charge distributions of width $w$. For nonzero widths $w_a \neq w_b$, it is an approximation
to the Coulomb integral. In this case, the approximation assigns both distributions the width $w_{ab}$ given
above, which preserves the second moment of their combined distribution. We use this approximation because, as
$w_a \to w_b$, the exact expression involves the difference of large, nearly equal terms. This subtraction
makes direct evaluation numerically unstable, even though the Coulomb integral itself varies smoothly and
remains finite.

\emph{S1.6.2.~Dispersion.} Pairwise dispersion takes the softened $C_6$ form
\begin{equation}
  E_{\mathrm{disp}} = - \sum_{i<j} \frac{C_{6,ij}}{\hat{r}_{ij}^{\,6}},
  \label{eq:si-dispersion}
\end{equation}
with harmonic-mean combining rules
\begin{equation}
  C_{6,ij} = \frac{2\,C_{6,i}\,C_{6,j}}{C_{6,i} + C_{6,j}}.
  \label{eq:si-combining}
\end{equation}

The sum in Eq.~\ref{eq:si-dispersion} runs over all unique pairs of atoms. Internuclear distances are passed
through a polynomial softening transform, $\hat{r} = s(r)$, which removes the $r^{-6}$ divergence inside the
softening radius $r_s = 6$~Å:
\begin{equation}
  \hat{r}_{ij} = s(r_{ij}) =
  \begin{cases}
    \dfrac{r_s}{8} \left[3 + 6 \left(\dfrac{r_{ij}}{r_s}\right)^2 -
      \left(\dfrac{r_{ij}}{r_s}\right)^4\right], & 0 \leq r_{ij} < r_s, \\[1.5ex]
    r_{ij}, & r_{ij} \geq r_s.
  \end{cases}
  \label{eq:si-softening}
\end{equation}

\emph{S1.6.3.~Polarization.} Polarization is modeled with Drude oscillators,\cite{si:lamoureux2003drude} a
role taken by the virtual sites themselves. Each virtual site is tethered to its unrelaxed position, and
relaxed self-consistently in the softened field of the cores and the other Drude charges. The polarization
energy contains the difference in electrostatic energy before and after relaxation, as computed with the
softened electrostatic kernel $\mathcal{K}^{\mathrm{soft}}$ (Eq.~\ref{eq:polarization} in the main text). The
permanent electrostatic energy involves the full kernel applied to the unrelaxed sites
(Eq.~\ref{eq:si-coulomb}). Together, this gives three electrostatic terms, two of which involve the unrelaxed
sites. In practice, we evaluate the two unrelaxed terms together using $\mathcal{K}^{\mathrm{hard}}$ (defined
below), and evaluate the relaxed term using $\mathcal{K}^{\mathrm{soft}}$.

The two kernels are characterized by a switching distance, $\sigma_{\mathrm{pol}} = 6$~Å\@. The soft kernel
$\mathcal{K}^{\mathrm{soft}}(r)$ is the far component of the \emph{u}-series:\cite{si:predescu2020useries}
\begin{equation}
  \mathcal{K}^{\mathrm{soft}}(r) =
  \begin{cases}
    \dfrac{1}{\sigma_{\mathrm{pol}}} P \left(\dfrac{r^2}{\sigma_{\mathrm{pol}}^2}\right), & 0 \leq r <
      \sigma_{\mathrm{pol}}, \\[1.5ex]
    \dfrac{1}{r}, & r \geq \sigma_{\mathrm{pol}},
  \end{cases}
  \label{eq:si-soft-kernel}
\end{equation}
where $P$ is the dimensionless far part of the \emph{u}-series decomposition. This kernel is used during Drude
relaxation. The hard kernel vanishes beyond $\sigma_{\mathrm{pol}}$ and is evaluated once on the unrelaxed
charge distribution:
\begin{equation}
  \mathcal{K}^{\mathrm{hard}}(r; w_a, w_b) =
  \begin{cases}
    \mathcal{K}(r; w_a, w_b) - \dfrac{1}{\sigma_{\mathrm{pol}}} P
      \left(\dfrac{r^{\,2}}{\sigma_{\mathrm{pol}}^2}\right), & r < \sigma_{\mathrm{pol}}, \\[1.5ex]
    0, & r \geq \sigma_{\mathrm{pol}}.
  \end{cases}
  \label{eq:si-hard-kernel}
\end{equation}

The Drude displacements $\boldsymbol{\delta}_{i,\kappa}$ are obtained by self-consistent-field (SCF)
minimization
\begin{equation}
  \min_{\{\boldsymbol{\delta}_{i,\kappa}\}} \left[E_{\mathrm{Coul}}^{\mathrm{soft}}(\{\mathbf{r}_i\},
    \{\mathbf{x}_{i,\kappa} + \boldsymbol{\delta}_{i,\kappa}\}) + \sum_{i,\kappa} U_{\mathrm{spring}}(\lVert
    \boldsymbol{\delta}_{i,\kappa} \rVert)\right],
  \label{eq:si-relaxation}
\end{equation}
where $\mathbf{r}_i$ are the nuclear positions and $\mathbf{x}_{i,\kappa}$ are the virtual-site positions. SCF
minimization is performed with Anderson acceleration\cite{si:anderson1965acceleration} (mixing depth 8;
convergence tolerance $10^{-4}$). The Drude particles are tethered to their unrelaxed positions by the
anharmonic spring potential of the QMPFF force field,\cite{si:donchev2005qmpff}
\begin{equation}
  U_{\mathrm{spring}}(\delta) = k_D\,t^2 \left[1 - \sqrt{\max \left(1 -
    \frac{\delta^2}{t^2},\,0\right)}\right], \qquad k_D = \frac{K\,(q_i^v)^2\,k_C}{\alpha_i},
  \label{eq:si-spring}
\end{equation}
where $t = 1$~Å\@. Recall that $K$ is the number of virtual sites and $k_C$ is the Coulomb constant.

For small displacements, $U_{\mathrm{spring}} \approx k_D\,\delta^2/2$. In a weak electric field $\mathbf{E}$,
the Drude displacement that balances this spring force with the electrostatic force is
$\boldsymbol{\delta} = q_i^v \mathbf{E}/k_D$. The atomic dipole moment of $K$ Drude particles is thus
$\boldsymbol{\mu}_i = K q_i^v \boldsymbol{\delta} = K(q_i^v)^2 \mathbf{E}/k_D$. The dipole moment is related
to the atomic polarizability through $\boldsymbol{\mu}_i = (\alpha_i/k_C) \mathbf{E}$, which gives the spring
constant in Eq.~\ref{eq:si-spring}. For displacements that are comparable to $t$, the potential stiffens and
confines each Drude particle to within $t$ of its unrelaxed position.

\emph{S1.6.4.~Many-body dispersion.} The part of the final readout that predicts a per-atom MBD energy
contribution is trained against reference energies from the coupled-fluctuating-dipole model
(Section~\ref{sec:si-cfdm}). It provides a learned approximation to the MBD energy. Because it operates on
local atomic features, this head is restricted to the receptive field of the message-passing network (at least
6~Å and at most 22~Å)\@. Unlike the other nonbonded terms, it does not evaluate an explicit nonlocal
expression.

\emph{S1.6.5.~Forces.} Atomic forces are computed as the negative gradient of the total energy using
reverse-mode automatic differentiation. We first relax the Drude displacements to self-consistency. At
convergence, the energy is stationary with respect to these displacements, so they can be held fixed when
evaluating the forces without backpropagating through the SCF iterations. Differentiating the forces with
respect to model parameters during training, however, requires accounting for how the relaxed displacements
change with those parameters. In the adjoint calculation, we retain only the local curvature of each Drude
spring in the Hessian with respect to the displacements. This omits electrostatic contributions to the
Hessian, including coupling between Drude particles. Both the SCF relaxation and the force evaluation include
the electrostatic interactions.

\subsection{Loss function}
\label{sec:si-loss}

Training minimizes a weighted sum of per-dataset, per-quantity contributions. Each loss term $\tau$
contributes the mean of a squared-error loss multiplied by a weight $w_{\tau}$,
\begin{equation}
  \mathcal{L} = \sum_{\mathrm{datasets}} \sum_{\tau \in \mathrm{terms}}
    w_{\tau}\,\frac{1}{M_{\tau}}\,\mathrm{SSE}_{\tau}.
  \label{eq:si-loss}
\end{equation}

Here $M_{\tau}$ is the number of targets and $\mathrm{SSE}_{\tau}$ the sum of squared errors for term $\tau$.
Frames with non-finite or outlying errors are handled by norm clipping, with a soft clamp at 100 and hard
rejection at 1000, in the units of the respective quantity.

Monomer energies are learned without an absolute offset. Rather than regressing against absolute total
energies, the loss is formed from all within-batch pairwise energy differences, scaled as $(E_a -
E_b)/\sqrt{2}$ so that the error distribution of the differences matches that of individual conformations.
Forces, dipole moments, electrostatic potential (ESP) values, atomic polarizabilities, and atomic $C_6$
coefficients are also fit where reference data is available. ESP values are evaluated on grid points in shells
4--6~Å from the molecule. The dipole moment $\boldsymbol{\mu}$ and the ESP $V$ at a grid point $\mathbf{g}$
are computed from the charge distribution after SCF relaxation,
\begin{gather}
  \boldsymbol{\mu} = \sum_a q_a(\bar{\mathbf{r}}_a - \mathbf{R}_{\mathrm{COM}}),
  \label{eq:si-dipole} \\
  V(\mathbf{g}) = k_C \sum_a q_a \mathcal{K}(\lVert \mathbf{g} - \bar{\mathbf{r}}_a \rVert; w_a, 0),
  \label{eq:si-potential}
\end{gather}
where $a$ runs over all cores and virtual sites, $\bar{\mathbf{r}}_a$ denotes their positions (the nuclear
positions $\mathbf{r}_i$ for core charges and the relaxed positions
$\mathbf{x}_{i,\kappa} + \boldsymbol{\delta}_{i,\kappa}$ for virtual sites), $\mathbf{R}_{\mathrm{COM}}$ is
the center of mass of the molecule, and the ESP is evaluated for a unit point test charge with the Coulomb
kernel of Eq.~\ref{eq:si-kernel}.

Interaction-energy datasets are handled as follows. For each system in the dataset, we record the atoms that
belong to each component $s$ together with the sign of that component, $\sigma_s = \pm 1$. In a dimer
calculation, for example, the components are the full dimer, the first monomer, and the second monomer, and
the signs are $\sigma_s = +1, -1, -1$. The nonadditive trimer interaction energy is the total interaction
energy minus the sum of the constituent dimer interaction energies. The components are the full trimer, each
dimer, and each monomer, with respective signs $\sigma_s = +1, -1, +1$.

The predicted interaction energies and interaction forces are formed as
\begin{equation}
  E^{\mathrm{int}} = \sum_s \sigma_s\,E_s, \qquad \mathbf{F}^{\mathrm{int}} = \sum_s \sigma_s\,\mathbf{F}_s.
  \label{eq:si-interaction}
\end{equation}

These predictions are fit to the corresponding reference values in the dataset. In addition, we include a loss
term that penalizes the difference between the sum of the physics-based nonbonded contributions and the
reference interaction energy. This loss encourages the physics-based terms to capture as much of the
interaction energy as possible. For dimers, this loss is only applied for geometries in which the minimum
intermolecular distance exceeds 5~Å\@. For nonadditive interaction energies, we remove the MBD contribution
from the reference, and apply this loss at all intermolecular distances.

For nonadditive interaction datasets, we apply two additional losses: (i)~A soft-clamped bias penalty,
$\mathrm{SSE}[b \tanh(2 \bar{E}/b)]$, on the batch-mean signed error $\bar{E}$ of the interaction energy, with
$b = 5.0$~kcal\,mol$^{-1}$. This loss function penalizes systematic biases in the nonadditive interaction
energy, while suppressing the effect of outliers on the estimated bias. (ii)~A regression of the MBD head onto
the CFDM reference contribution to the nonadditive energy.

As an example, a trimer nonadditive interaction energy is fit as follows. PENNe predicts the energy of each
component of the system. The component energies are summed with the appropriate signs in
Eq.~\ref{eq:si-interaction}, yielding the total predicted nonadditive energy. This prediction is fit to the
MP2 value plus the CFDM correction. We also fit the sum of the electrostatic, polarization, and pairwise
dispersion contributions to the MP2 value alone, and the MBD contribution to the CFDM value alone. A final
loss term penalizes systematic biases in the predicted nonadditive interaction energies.

For the liquid-droplet configurations (see Section~\ref{sec:training} of the main text), only forces are fit.
The droplets were cut from liquid-phase simulations of water and nine organic compounds: acetone, benzene,
dimethylamine, ethane, imidazole, methanol, N-methylacetamide, phenol, and pyrrole.

\section{Quantum chemistry calculations}
\label{sec:si-qm-calculations}

All interaction energies were computed with a full Boys-Bernardi counterpoise
correction.\cite{si:boys1970counterpoise} Unless otherwise specified, all quantum chemistry calculations used
the following settings.

\subsection{DFT}
\label{sec:si-dft}

We used the \mbox{$\omega$B97M-V} functional\cite{si:wb97mv} with the \mbox{def2-TZVPPD} orbital
basis,\cite{si:weigend2005, si:rappoport2010} as implemented in ORCA 5.0.4.\cite{si:orca5} The VV10 nonlocal
correlation contribution\cite{si:vv10} was included self-consistently. Coulomb integrals were evaluated using
density fitting with the def2/J auxiliary basis,\cite{si:weigend2006} and Hartree-Fock exchange used the
chain-of-spheres approximation (RIJCOSX)\@.\cite{si:rijcosx} We used ORCA's DEFGRID2 integration grids and
tight SCF convergence settings.

\subsection{MP2}
\label{sec:si-mp2}

We used density-fitted MP2\cite{si:mp2,si:werner2003} in Molpro\cite{si:molpro2020} with the
\mbox{aug-cc-pVDZ} (aVDZ) basis.\cite{si:dunning1989,si:kendall1992} Molpro versions used in this work ranged
from 2023.2 to 2025.1. We also used density fitting for the reference Hartree-Fock
calculations.\cite{si:polly2004} For Li, Be, Na, Mg, and K, we used the unaugmented weighted core-valence
basis \mbox{cc-pwCVDZ}\@.\cite{si:prascher2011, si:hill2017} For Si, P, S, and Cl, we used
\mbox{aug-cc-pV(D+d)Z},\cite{si:dunning2001} which includes an additional tight d shell. For Br and I, we used
the augmented weighted core-valence orbital basis \mbox{aug-cc-pwCVDZ-PP},\cite{si:peterson2010} together with
the small-core pseudopotentials ECP10MDF and ECP28MDF, respectively.\cite{si:peterson2003} These
pseudopotentials replace the innermost 10 electrons of bromine and 28 electrons of iodine.

The following shells were excluded from electron correlation: the 1s shells of B, C, N, O, F, Na, and Mg; the
neon cores of Si, P, S, Cl, and K; the explicitly represented 3s and 3p shells of bromine; and the explicitly
represented 4s and 4p shells of iodine. The Br 3d and I 4d shells were correlated. No occupied orbitals were
frozen for H, Li, or Be.

\subsection{PNO coupled cluster}
\label{sec:si-pno}

We used
\mbox{PNO-LCCSD(T*)-F12b}\cite{si:schwilk2017pnolccsd,si:ma2017pnof12,si:werner2018pno,si:adler2007f12} with
the \mbox{aVDZ-F12} basis,\cite{si:peterson2008,si:sylvetsky2017} as implemented in
Molpro.\cite{si:molpro2020} (In the main text and below, we remove the F12 basis set suffix for
\mbox{PNO-LCCSD(T*)-F12b} calculations for the sake of brevity.) T* denotes triples scaling: the perturbative
triples contribution has no direct F12 correction in \mbox{PNO-LCCSD(T)-F12b}, so we scaled it by the ratio of
the \mbox{MP2-F12} correlation energy to the MP2 correlation energy, both evaluated with the same orbital
basis as in the CCSD calculation. For interaction energies, we multiplied the unscaled triples interaction
contribution by the scaling factor of the entire system.\cite{si:marchetti2009}

For bromine and iodine, we used the same small-core pseudopotentials as in the MP2 calculations, together with
the \mbox{cc-pVDZ-PP-F12} orbital basis,\cite{si:hill2014} which includes diffuse s and p functions. For Li,
Be, Na, and Mg, we used the unaugmented core-valence basis \mbox{cc-pCVDZ-F12}.\cite{si:hillpeterson2010} For
K, we used the unaugmented weighted core-valence basis \mbox{cc-pwCVDZ}\@.\cite{si:hill2017} Hartree-Fock and
MP2 calculations were performed with density fitting. The PNO coupled-cluster calculations used the same
frozen-core treatment described above for MP2.

The PNO calculations used Molpro's very-tight domain settings (DOMOPT=VTIGHT)\@. The F12 treatment used a
Slater-type correlation factor\cite{si:tenno2004} with a geminal exponent of 0.9 bohr$^{-1}$, and the
complementary auxiliary basis set (CABS) singles correction\cite{si:adler2007f12} was included in the
Hartree-Fock reference energy.

\section{Quantum chemistry benchmarks}
\label{sec:si-qm-benchmarks}

\subsection{Host-guest systems}
\label{sec:si-host-guest}

Host-guest systems were collected from the literature and simulated in water using an in-house force field.
One frame was randomly selected from molecular dynamics (MD) for each of the 129 systems. Coupled-cluster
calculations were performed with \mbox{PNO-LCCSD(T*)-F12b} using the aVDZ basis. MP2 calculations were
performed with density fitting using the aVDZ basis. DFT calculations were performed using the
\mbox{$\omega$B97M-V} functional with the \mbox{def2-TZVPPD} basis.\cite{si:weigend2005,si:rappoport2010}

\subsection{Protein-ligand cutouts}
\label{sec:si-protein-ligand}

Protein-ligand pairs were taken from the Schrödinger and Merck free-energy perturbation (FEP) benchmark
sets.\cite{si:wang2015, si:schindler2020} Each system was simulated at 298.15 K for 100 ns using the Amber
\mbox{ff99SB*-ILDN} force field\cite{si:lindorff2010,si:best2009} for the protein, TIP3P for
water,\cite{si:jorgensen1983} TIP3P-compatible parameters for ions,\cite{si:joung2008} and GAFF2 for the
ligand.\cite{si:wang2004, si:case2023ambertools} GAFF2 torsion parameters were refit using in-house tools. One
frame was selected at random for each ligand. In each frame we selected protein residues near the ligand,
cleaved the peptide bonds linking them to the rest of the protein, and capped the newly exposed N- and
C-termini with acetyl and N-methylamide groups, respectively. We added an average of six waters within 7
$\text{Å}$ of the ligand, yielding a final system consisting of the ligand, the protein cutout, and nearby
water molecules.

Protein residues and water molecules were selected as follows. For each ligand, we targeted a total of 225
atoms and equal numbers of protein residues and water molecules. Using an average of 24 atoms per residue and
three atoms per water molecule, we set the target counts to
$n_{\mathrm{waters}} = n_{\mathrm{residues}} = (225 - N_{\mathrm{ligand}})/27$, where $N_{\mathrm{ligand}}$ is
the number of ligand atoms, $n_{\mathrm{waters}}$ is the number of water molecules, and
$n_{\mathrm{residues}}$ is the number of residues. For each group, we randomly selected half the target number
from within 3.5 Å of the ligand, then selected the other half at random from the remaining candidates within 7
Å\@. The resulting systems contained an average of 228 atoms.

Coupled-cluster calculations were performed with \mbox{PNO-LCCSD(T*)-F12b} using the \mbox{heavy-aug-cc-pVDZ}
(haVDZ) basis, which augments only non-hydrogen atoms with diffuse functions. We set the PNO occupation
threshold to $10^{-9}$ for both the LMP2 and CCSD steps to reduce PNO truncation errors in the pairwise and
MBD energies. MP2 calculations were performed with the aVDZ basis using density fitting. DFT calculations were
performed with the \mbox{$\omega$B97M-V} functional and the \mbox{def2-TZVPPD} basis.

\section{PLA15}
\label{sec:si-pla15}

PENNe's interaction-energy errors are substantially larger for the PLA15 set\cite{si:kriz2020} than for other
protein-ligand benchmarks (Table~\ref{tab:qm-benchmarks}). The PLA15 two-body reference calculations differed
from ours in their treatment of explicit correlation, which affects the magnitude of the basis-set error. The
authors used \mbox{MP2-F12/cc-pVDZ-F12} interaction energies with a \mbox{DLPNO-CCSD(T)/aVDZ} $-$ MP2/VDZ
correction.\cite{si:riplinger2013a,si:riplinger2013b} Hence PLA15 used F12 only at the MP2 level, while we
used F12 at the coupled-cluster level throughout our training and benchmark calculations. With F12,
double-zeta calculations typically achieve an accuracy comparable to that of conventional triple-zeta
calculations.\cite{si:knizia2009}

To assess how the choice of reference affects PENNe's apparent error, we recalculated the two-body interaction
energies for two PLA15 systems, 10GS and 2VW5, using \mbox{PNO-LCCSD(T*)-F12b/aVDZ}\@. Using the recalculated
references shifted the mean signed error from $-1.80$ to $-0.19$ kcal\,mol$^{-1}$ and reduced the mean
absolute error (MAE) from 1.80 to 0.19 kcal\,mol$^{-1}$. These results suggest that basis-set incompleteness
in the PLA15 references accounts for much of PENNe's apparent two-body error in these systems. Although the
calculations also differ in their treatment of local correlation, we expect this effect to be smaller because
of the tight thresholds used in both methods, and because PENNe agrees well with the \mbox{LNO-CCSD(T)} references
for QUID.\cite{si:nagy2019,si:puleva2025}

The PLA15 benchmark used
\mbox{B3LYP-D3/DZVP-DFT}\cite{si:becke1993,si:stephens1994,si:grimme2010,si:godbout1992} for the nonadditive
component of the interaction energy. The authors did not specify whether they included the optional three-body
dispersion term. In our internal protein-ligand benchmark, we used \mbox{PNO-LCCSD(T*)-F12b/haVDZ} for the
full interaction energy. This treats all nonadditive contributions, including MBD, at the coupled-cluster
level. For training, we used MP2 for the nonadditive energy and added the MBD contribution from the
CFDM\@.\cite{si:donchev2006mbd} Against the PLA15 references, PENNe's nonadditive errors for 10GS and 2VW5 had
opposite signs, with a mean signed error of $-0.71$ kcal\,mol$^{-1}$. The nonadditive MAE was 1.29
kcal\,mol$^{-1}$, compared with 1.80 kcal\,mol$^{-1}$ for the two-body energies. Higher-level calculations for
the two PLA15 systems would help determine how much of the nonadditive discrepancy comes from the PLA15
reference.

\section{Composite reference interaction energies}
\label{sec:si-composite}

The cutouts used in the system-size scaling benchmark (up to approximately 1200 atoms) are too large for a
uniform \mbox{PNO-LCCSD(T*)-F12b} treatment, so their reference interaction energies were assembled from a
composite many-body decomposition. The interaction energy of each cutout was decomposed into $n$-body
contributions. For the two-body contribution, we summed the interaction energies of all ligand-fragment pairs
(dimers). These interaction energies were computed at the \mbox{PNO-LCCSD(T*)-F12b/haVDZ} level of
theory.\cite{si:schwilk2017pnolccsd,si:ma2017pnof12,si:werner2018pno,si:adler2007f12} For the three-body
contribution, we summed the nonadditive interaction energies of all trimers formed by the ligand and two other
fragments. These calculations were performed with MP2/aVDZ\@. The interaction energies were corrected with the
CFDM for MBD (Section~\ref{sec:si-cfdm}), and with an internal polarizable oscillator model for four-body and
higher-order electrostatic contributions. The uncertainty bands in Figure~\ref{fig:size-scaling} reflect the
estimated uncertainty in these contributions. For each cutout, we calculated the relative error in the
oscillator model's summed three-body nonadditive energy, using the corresponding MP2/aVDZ value as the
reference. We then multiplied the model's four-body and higher-order electrostatic correction by that relative
error to estimate the uncertainty (Figure~\ref{fig:size-scaling}).

\section{The coupled-fluctuating-dipole model}
\label{sec:si-cfdm}

To supply the MBD missing from our MP2 nonadditive calculations, and to supervise the MBD head of PENNe, we
used the coupled-fluctuating-dipole model (CFDM),\cite{si:donchev2006mbd} which includes MBD at all orders. In
the CFDM, each atom $i$ is represented by an isotropic quantum harmonic (Drude) oscillator characterized by a
static polarizability $\alpha_i$ and a characteristic frequency $\omega_i$. The oscillators are coupled
through a (damped) dipole-dipole interaction tensor $\mathbf{T}_{ij}$. Because the resulting Hamiltonian is
quadratic, it can be solved exactly by diagonalizing the $3N \times 3N$ coupling matrix
\begin{equation}
  \mathbf{C}_{ij} = \omega_i^2\,\delta_{ij}\,\mathbf{1} + (1 -
    \delta_{ij})\,\omega_i\,\omega_j\,\sqrt{\alpha_i\,\alpha_j}\;\mathbf{T}_{ij},
  \label{eq:si-cfdm-matrix}
\end{equation}
and the dispersion energy is the change in zero-point energy upon coupling (in atomic units),
\begin{equation}
  E_{\mathrm{CFDM}} = \frac{1}{2} \sum_{p=1}^{3N} \sqrt{\lambda_p}\;-\;\frac{3}{2} \sum_{i=1}^N \omega_i,
  \label{eq:si-cfdm-energy}
\end{equation}
where $\lambda_p$ are the eigenvalues of $\mathbf{C}$. This expression contains the dispersion energy to all
orders in the dipole coupling and is equivalent to the MBD model\cite{si:tkatchenko2012mbd} and, for
dipole-coupled oscillators, to the random-phase approximation for the correlation
energy.\cite{si:tkatchenko2013acfdt} Expanded to second order, it recovers pairwise London dispersion with
$C_{6,ij} = 3/2\,\alpha_i \alpha_j\,\omega_i \omega_j/(\omega_i + \omega_j)$; at third order, it yields the
Axilrod-Teller-Muto triple-dipole term.\cite{si:axilrod1943triple,si:muto1943} The nonadditive MBD energy used
as a reference is obtained by subtracting the sum of the CFDM interaction energies of the dimers in a cluster
from the CFDM interaction energy of the full cluster, where each interaction energy is $E_{\mathrm{CFDM}}$ of
the system relative to its isolated monomers; this follows the same $n$-body decomposition used for the
quantum-mechanical interaction energies (Section~\ref{sec:si-loss}).

\section{Per-target protein-ligand errors}
\label{sec:si-per-target}

\begin{figure}[t]
  \centering
  \includegraphics[width=\textwidth]{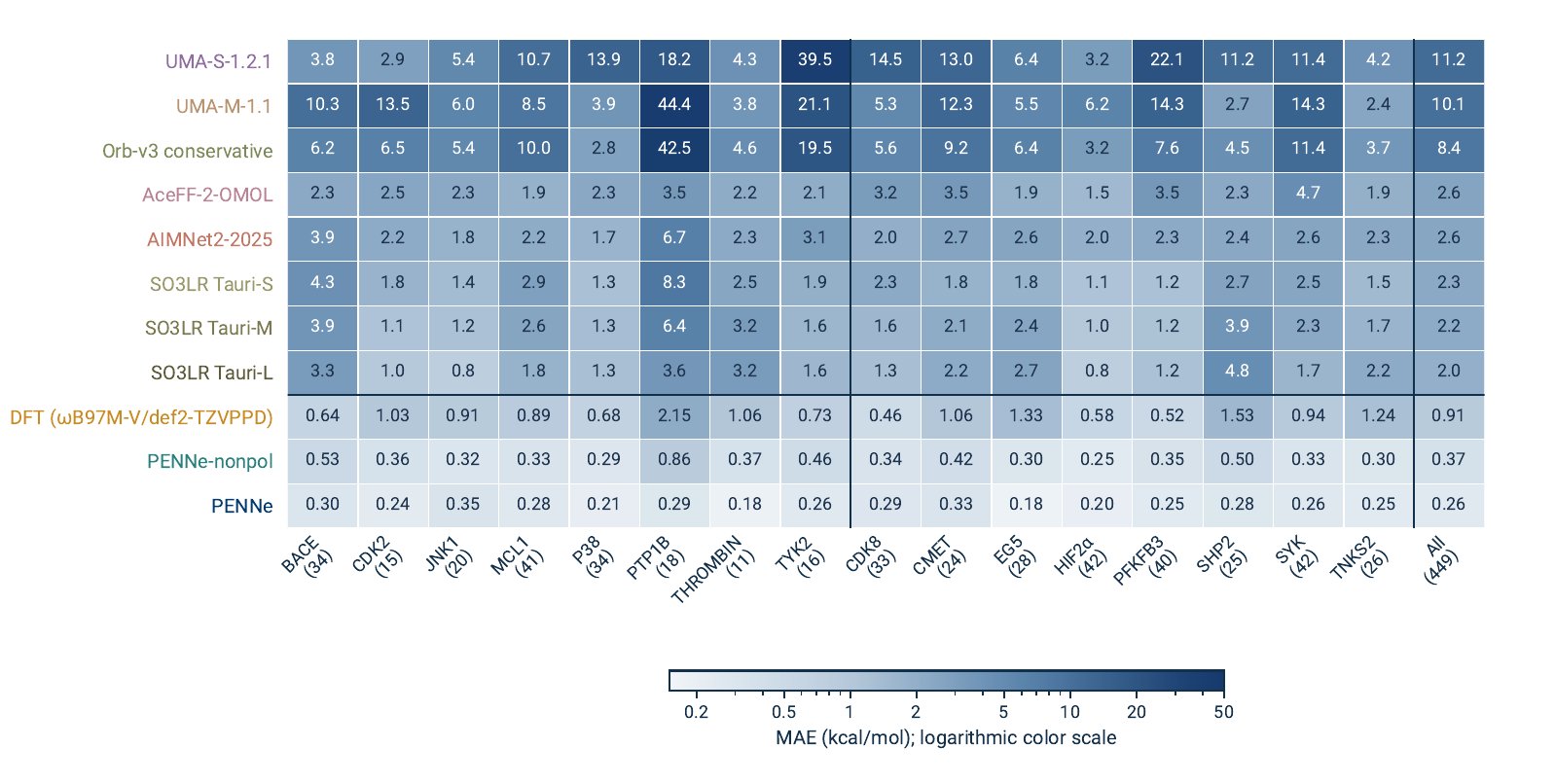}
  \caption{
  Full protein-ligand comparison by target. Figure~\ref{fig:protein-ligand} of the main text displays only the
  most accurate model from each of the three best-performing external model families; this SI heatmap includes
  all eight, together with DFT and both PENNe variants. Cells give MAEs in kcal\,mol$^{-1}$ relative to
  \mbox{PNO-LCCSD(T*)-F12b}, with a logarithmic color scale. External rows are ordered by decreasing set-wide
  MAE.
  }
  \label{fig:si-per-target}
\end{figure}

Figure~\ref{fig:protein-ligand} of the main text shows only the most accurate model, by set-wide MAE, from
each of the three best-performing external model families. Figure~\ref{fig:si-per-target} retains the fuller
comparison across all eight external models and 16 targets. Both PENNe variants have lower per-target MAEs
than every external model in this set.

\suppressfloats[t]

\section{Molecular dynamics protocols}
\label{sec:si-md-protocols}

\subsection{General settings}
\label{sec:si-md-general}

Unless otherwise specified, all simulations used the following protocol. Each system was parameterized as
applicable with TIP3P for water,\cite{si:jorgensen1983} TIP3P-compatible parameters for
ions,\cite{si:joung2008} Amber \mbox{ff99SB*-ILDN}\cite{si:lindorff2010} (which builds on other
modifications\cite{si:best2009,si:hornak2006ff99sb} to Amber99\cite{si:wang2000amber99}) for proteins, and
GAFF2 for organic molecules.\cite{si:wang2004,si:case2023ambertools} It was then prepared using staged NVT and
NPT relaxation for 1 ps each, followed by 1 ps of MD in the NPT ensemble. The final frame was used as input to
PENNe simulations. PENNe MD was performed with periodic boundary conditions in the NPT ensemble using the
velocity-Verlet integrator,\cite{si:swope1982velocityverlet} a mixed thermostat, and a Monte Carlo
barostat.\cite{si:chow1995} The pressure was set to 1 atm (1.01325 bar). The mixed thermostat combined global
velocity rescaling with a weak Langevin thermostat.\cite{si:bussi2007langevin} The Langevin thermostat used a
relaxation time of 250 ps. The thermostat was applied every 60 fs and the barostat every 80 fs. Every 80 fs,
two Monte Carlo volume moves were attempted, one before and one after a 20 fs integration block. Electrostatic
interactions were computed using the $C^1$-continuous \emph{u}-series
construction\cite{si:predescu2020useries} with $b \approx 1.63$ and $r_{\mathrm{cut}} = 6$ Å, and spread to
the grid using the CubeS$_2$ kernel with $\nu = 3$.\cite{si:predescu2020midtown} Dispersion was evaluated
explicitly within a cutoff of 9 Å (11~Å in the simulations of water and organic liquids), and approximated
with a uniform-density estimate of the attractive $- C_6/r^6$ interactions beyond the cutoff. The
uniform-density estimate was used to correct potential energies but not forces. The pair lists for
message-passing and nonbonded interactions were computed with a margin of 1.1 Å, and updated every 20 fs or
after a barostat update. Drude particles were relaxed self-consistently in every time step.

\subsection{FreeSolv}
\label{sec:si-md-freesolv}

Each system from FreeSolv\cite{si:mobley2014} was prepared in a 35 Å cubic box and simulated at a temperature
of 298.15 K\@. We used a time step of 2.5 fs and simulated each system with 7 alchemical windows for 0.7 ns
per window. Covalent X-H bond lengths and water geometries were constrained using an in-house table based on
quantum-mechanical reference values. The X-H bond-length constraints were enforced using an
implementation\cite{si:lippert2007integrators} of \mbox{M-SHAKE}\@.\cite{si:krautler2001mshake} The
center-of-mass velocity was reset to zero every 200 fs.

\subsection{DISSOLVE}
\label{sec:si-md-dissolve}

Each system from DISSOLVE\cite{si:nevolianis2023dissolve} was prepared in a 35 Å cubic box and simulated at a
temperature of 298.15 K\@. We used a time step of 1 fs and simulated each system with 26 alchemical windows
for 1 ns per window. Bond lengths and water geometries were not constrained. The center-of-mass velocity was
reset to zero every 200 fs.

\subsection{Organic liquids and water}
\label{sec:si-md-liquids}

Each system of the molecular-liquid density benchmark\cite{si:weber2025} was prepared in a 30 Å cubic box and
simulated at a temperature matching its experimental reference. Temperatures ranged from 258 K to 408 K\@.
Each system was simulated with three replicas for 1.5 ns each. We used a time step of 1 fs and a dispersion
cutoff of 11 Å\@. The thermostat was applied every 16 fs and the barostat every 64 fs. The neighbor list was
updated every 16 fs. Bond lengths and water geometries were not constrained. The center-of-mass velocity was
reset to zero every 160 fs. The simulations of liquid water used exactly the same protocol, at temperatures
from 253~K to 358~K.

\subsection{CLN025}
\label{sec:si-md-cln025}

CLN025\cite{si:honda2008} was prepared in a 40.7 Å cubic box with 4 Na$^+$ ions and 2 Cl$^-$ ions to balance
charge and to approximate an ionic concentration of 150 mM\@. Initial relaxation was performed with 100 ps
each of NVT relaxation, NPT relaxation, and NPT MD\@. We used a temperature of 322 K and a time step of 2.5
fs. Bond lengths and water geometries were constrained as in the FreeSolv simulations. The center-of-mass
velocity was reset to zero every 2 ps.

\section{Computational throughput and published external timings}
\label{sec:si-timings}

\begin{figure}[t]
  \centering
  \includegraphics[width=\textwidth]{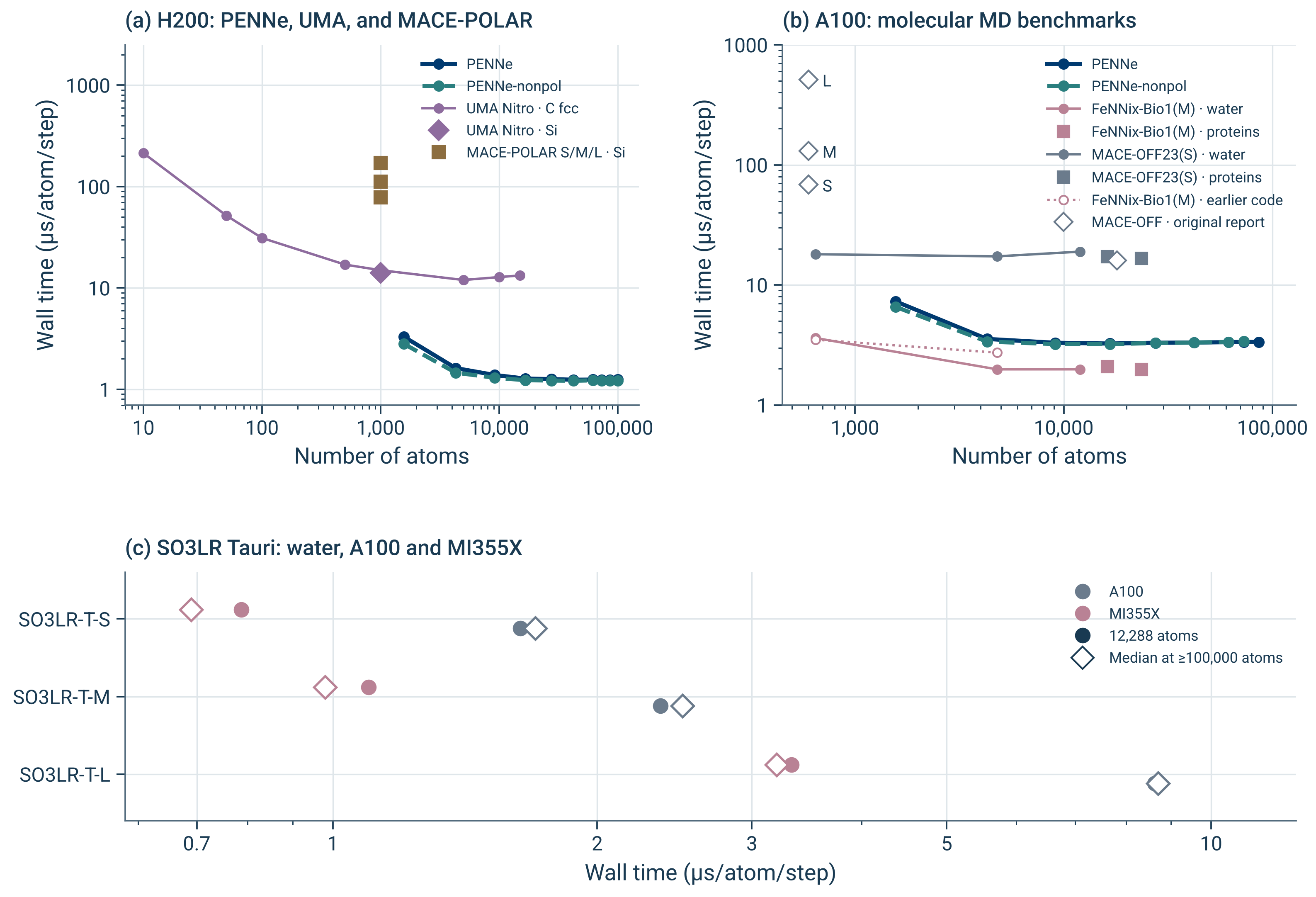}
  \caption{
  Published single-GPU timings expressed as wall time per atom per step, together with our PENNe measurements.
  (a)~H200 benchmarks and (b)~A100 molecular benchmarks, each including PENNe and \mbox{PENNe-nonpol} measured
  on the indicated GPU\@. Symbols distinguish water, solvated proteins, and data from the earlier
  \mbox{MACE-OFF} report. (c)~SO3LR Tauri timings for water. Filled circles are timings for a water box with
  12,288 atoms, and open diamonds are medians for systems with at least 100,000 atoms.
  }
  \label{fig:si-timings-normalized}
\end{figure}

\begin{figure}[t]
  \centering
  \includegraphics[width=0.95\textwidth]{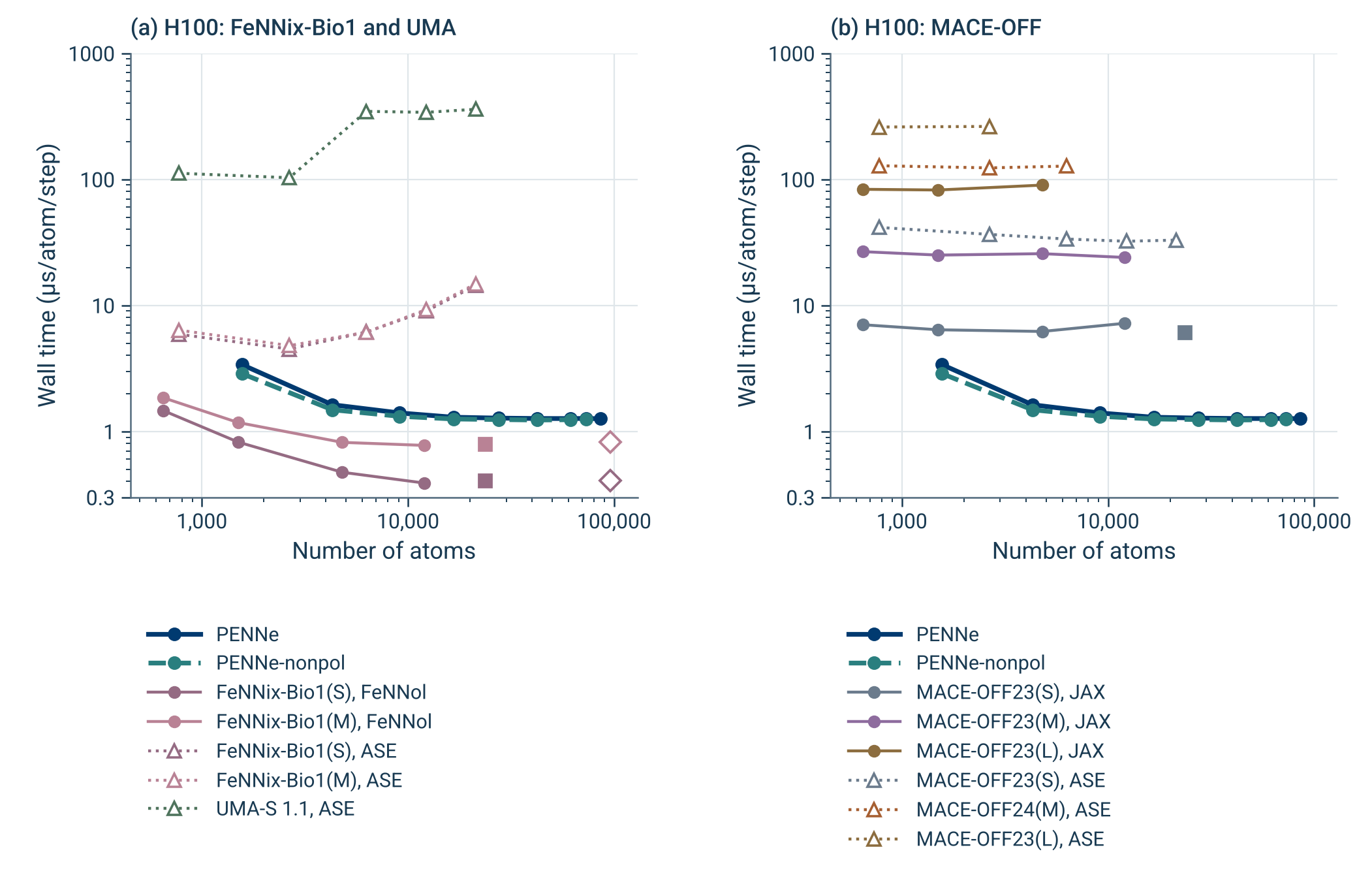}
  \caption{
  H100 timings for (a)~\mbox{FeNNix-Bio1} and \mbox{UMA-S-1.1} and (b)~\mbox{MACE-OFF}, with measured PENNe
  and \mbox{PENNe-nonpol} curves in both panels. Source H's native FeNNol MD and JAX MACE port are represented
  by filled circles for the smaller water boxes, squares for DHFR, and open diamonds for the 96,000-atom
  \mbox{Deep-HP} water runs. Open triangles and dotted curves represent source E's independent ASE water
  measurements.
  }
  \label{fig:si-timings-h100}
\end{figure}

\begin{figure}[t]
  \centering
  \includegraphics[width=0.9\textwidth]{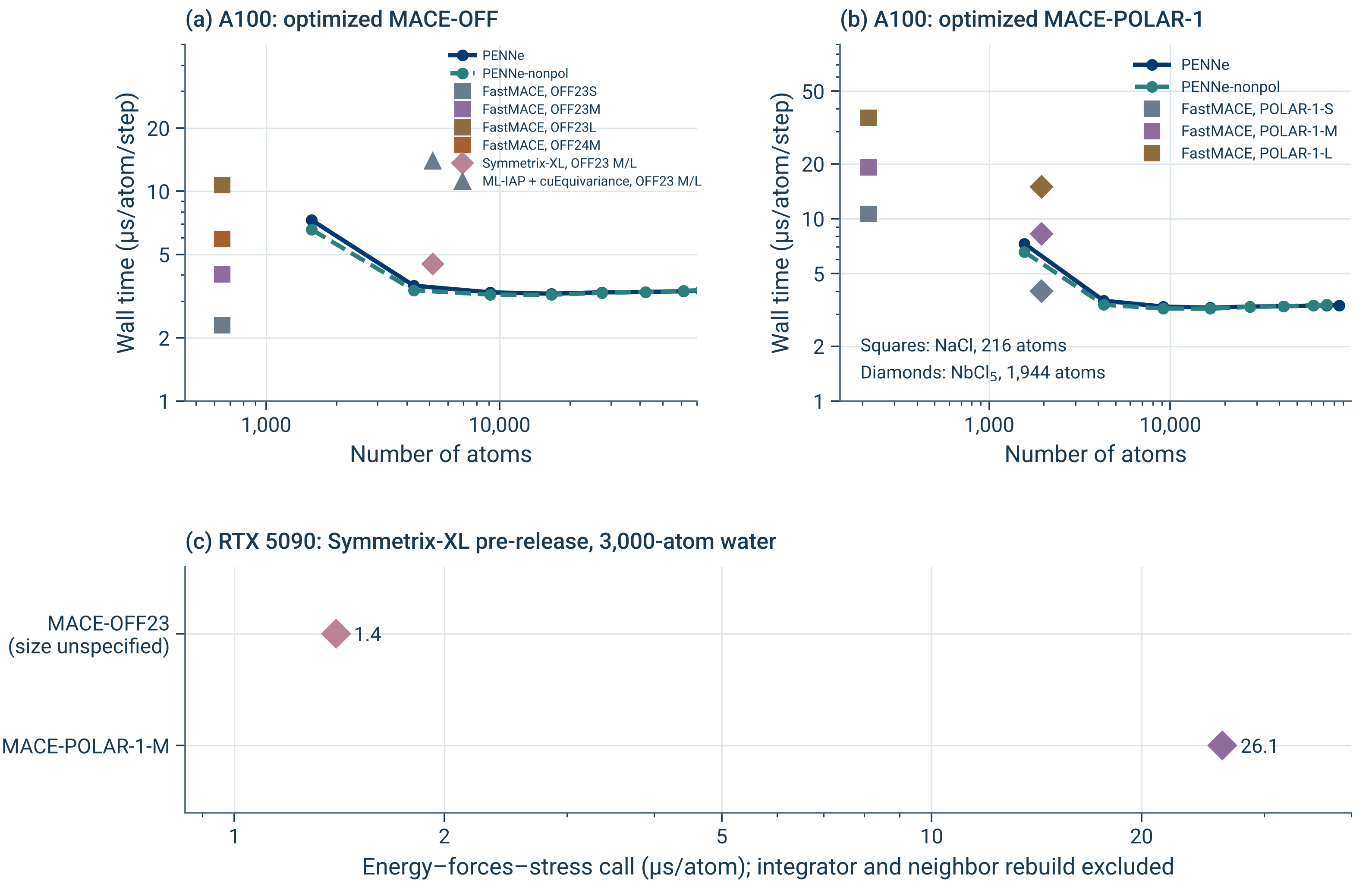}
  \caption{
  Optimized MACE implementations. (a)~A100 \mbox{MACE-OFF} water measurements from FastMACE (648 atoms) and
  \mbox{Symmetrix-XL/ML-IAP} plus cuEquivariance (5184 atoms); the latter checkpoint is M or L\@. (b)~A100
  FastMACE \mbox{MACE-POLAR-1} measurements for two crystals, NaCl (squares, 216 atoms) and NbCl$_5$
  (diamonds, 1944 atoms). The PENNe and \mbox{PENNe-nonpol} curves repeat the A100 water timings from panel
  (a). (c)~RTX~5090 energy-forces-stress calls for 3000-atom water using the \mbox{Symmetrix-XL} pre-release,
  excluding integration and neighbor-list rebuilding.
  }
  \label{fig:si-timings-mace}
\end{figure}

We collected published single-GPU timings of other machine-learned interatomic potentials (MLIPs) to place the
throughput of PENNe in context. We note that the hardware, chemical systems, model versions, numerical
precision, and operations included in the calculations differ across sources. Figure~\ref{fig:throughput} in
the main text shows performance on H100 and H200 GPUs for systems of at least 600 atoms. The fuller collection
is summarized in Figures~\ref{fig:si-timings-normalized}, \ref{fig:si-timings-h100},
and~\ref{fig:si-timings-mace}, and Tables~\ref{tab:si-timings-h100}--\ref{tab:si-timings-so3lr}.

\suppressfloats[t]

When multiple implementations of the same model were benchmarked on an H100 GPU, Figure~\ref{fig:throughput}
shows the faster reported implementation: native FeNNol for \mbox{FeNNix-Bio1(S/M)}, and FeNNol's JAX port for
\mbox{MACE-OFF23(S/M/L)}\@. Figure~\ref{fig:si-timings-h100} and Table~\ref{tab:si-timings-ase} also show the
independent benchmarks of Eastman et al., who compared several external models under a common ASE protocol on
an H100 GPU.\cite{si:eastman2026timings}

\subsection{Normalization and reporting}
\label{sec:si-timings-normalization}

For a system of $N$ atoms, we express the wall time per MD step or model evaluation as follows:
\begin{equation}
  c = \frac{10^3\,t_{\mathrm{ms}}}{N} = \frac{86{,}400\,\Delta t_{\mathrm{fs}}}{N\,v}.
  \label{eq:si-wall-time}
\end{equation}

Here, $c$ is the wall time in $\mu$s/atom/step, $t_{\mathrm{ms}}$ is the measured wall time in milliseconds
for one MD step or model evaluation, $v$ is the reported MD throughput in ns/day, and $\Delta t_{\mathrm{fs}}$
is the associated integration time step in femtoseconds. Figure~\ref{fig:throughput} expresses throughput in
equivalent ns/day normalized to a 1-fs time step. For the UMA Nitro carbon benchmark, we use the wall time per
energy-and-force evaluation as the wall time per step.

\subsection{H100 molecular benchmarks (source H)}
\label{sec:si-timings-h100}

Source H is version~6 of the \mbox{FeNNix-Bio1} preprint, dated November~24, 2026.\cite{si:ple2026timings} We
use the throughputs listed in its Supplementary Table~5 and plotted in its Figure~9a for
\mbox{FeNNix-Bio1(S)}, \mbox{FeNNix-Bio1(M)}, and the FeNNol JAX implementation of \mbox{MACE-OFF23(S/M/L)}\@.
The single-GPU records use one H100~80GB GPU\@. The FeNNix series cover water boxes of 648, 1500, 4800,
12,000, and 96,000 atoms, plus solvated DHFR at 23,558 atoms. The source reports peak performance in millions
of steps per day, equivalent to ns/day at 1~fs. The source does not report numerical precision.

Source H uses FeNNol's MD engine through the DHFR system and switches to the \mbox{FeNNol/Tinker-HP} \mbox{Deep-HP}
interface at 96,000 atoms. This implementation change coincides with a change in per-atom cost. In
Figure~\ref{fig:si-timings-h100}a, open diamonds denote the 96,000-atom water runs using the \mbox{Deep-HP}
interface.

The H100 \mbox{MACE-OFF23} timings use FeNNol's JAX port, with weights converted from the official models. The
source also shows published timings of the optimized CUDA implementation of \mbox{MACE-OFF23(S)}, but these
were measured on an A100 GPU\@. We thus use the measured JAX timings for the H100 comparison
(Figure~\ref{fig:si-timings-h100}b and Table~\ref{tab:si-timings-h100}).

\subsection{PENNe timings (source P)}
\label{sec:si-timings-penne}

We measured MD throughput for neat water on one NVIDIA H100, H200, or A100 GPU per run, using a 1-fs time
step. The H100 and A100 series cover eight sizes from 1566 to 72,963 atoms, plus 85,812 atoms for PENNe only;
the H200 series covers ten sizes from 1566 to 100,086 atoms. Table~\ref{tab:si-timings-penne} gives the
throughputs for both PENNe and \mbox{PENNe-nonpol} at every measured size. The PENNe measurements include
self-consistent relaxation of Drude sites, which is absent in \mbox{PENNe-nonpol}. At 61,467 atoms, throughput
for PENNe and \mbox{PENNe-nonpol} is 1.11 and 1.14~ns/day on an H100 GPU, 1.13 and 1.15~ns/day on an H200 GPU,
and 0.421 and 0.419~ns/day on an A100 GPU, respectively. At the largest H200 size, 100,086 atoms, PENNe and
\mbox{PENNe-nonpol} reach 0.689 and 0.707~ns/day.

\subsection{H200 solid-state benchmarks (sources N and O)}
\label{sec:si-timings-h200}

Source N is the UMA Nitro benchmark in fairchem pull request~2245.\cite{si:fairchem2026nitro} It measures
energy and force evaluations for \mbox{UMA-S-1.2.1} on carbon fcc systems, with approximately 50 neighbors per
atom, using a single 141-GB H200 GPU\@. We show the Nitro implementation, which uses TF32. The timed region
excludes the MD integrator and I/O; inclusion of graph construction is not specified. Nitro ran out of memory
at 20,000 atoms with the reported default settings, so its series ends at 15,000 atoms.

Source O is the fairchem OMol benchmark at commit 36b17c6.\cite{si:fairchem2026omol} It uses a 1000-atom
diamond-Si system and includes ASE VelocityVerlet overhead, with 200 warm-up steps followed by 100 timed,
CUDA-synchronized steps. The calculations use \mbox{UMA-S-1.2.1} Nitro or the official \mbox{MACE-POLAR-1}
calculators with cuEquivariance, with float32 and TF32 matrix multiplication allowed. The values were
digitized from the released plot, with an estimated uncertainty of approximately 3\%.
Figure~\ref{fig:si-timings-normalized}a and Table~\ref{tab:si-timings-h200} show the H200 timings from sources
N and O alongside our PENNe water timings.

\subsection{A100 benchmarks (sources G, C, and K)}
\label{sec:si-timings-a100}

Source G reports single-time-step \mbox{FeNNix-Bio1(M)} and \mbox{MACE-OFF23(S)} simulations in
\mbox{FeNNol/Tinker-HP} on an A100~40GB GPU\@.\cite{si:gouraud2026timings} The systems comprise three water
boxes (648, 4800, and 12,000 atoms), solvated phenol-lysozyme (16,221 atoms), and solvated DHFR (23,558
atoms). We used a 1-fs time step to convert the reported MD throughputs to wall time per step. The FeNNix
developers ran \mbox{MACE-OFF23(S)} using FeNNol's JAX implementation of MACE with converted weights, as in
source H, rather than the optimized official CUDA implementation. Precision was not stated. Source C reports
two earlier A100 water benchmarks for \mbox{FeNNix-Bio1(M)}\@.\cite{si:cattin2026timings} For the same
4800-atom water box, sources C and G report 6.59~and 9.08~ns/day, respectively.

Source K contains developer-reported \mbox{MACE-OFF} timings using OpenMM on an A100~80GB GPU\@. The systems
were organic liquid boxes containing approximately 600 atoms each, and a solvated crambin system with
approximately 18,000 atoms.\cite{si:kovacs2025maceoff} These timings predate the optimized MACE engines in
sources F and X\@. Figure~\ref{fig:si-timings-normalized}b and Table~\ref{tab:si-timings-a100} summarize the
A100 benchmarks from sources G, C, and K.

\subsection{Independent H100 ASE benchmarks (source E)}
\label{sec:si-timings-ase}

Eastman et~al.~report water benchmarks on one H100~80GB GPU for \mbox{MACE-OFF23(S/L)}, \mbox{MACE-OFF24(M)},
\mbox{FeNNix-Bio1(S/M)}, and \mbox{UMA-S-1.1}.\cite{si:eastman2026timings} Table~4 of that work supplies
steps/s for 774, 2661, 6282, 12,255, and 21,384 atoms. The simulations used ASE, float32 without TF32, and a
1-fs step, with three replicate measurements of 100 steps following minimization and 100 equilibration steps.
The published benchmark scripts leave cuEquivariance~disabled for all three \mbox{MACE-OFF} models. Eastman et
al.~used turbo mode for \mbox{UMA-S-1.1} on the smaller water boxes, and switched to the slower default mode
when turbo mode exceeded the available GPU memory. Table~\ref{tab:si-timings-ase} and
Figure~\ref{fig:si-timings-h100} distinguish the timings in source E from the native FeNNol timings in source
H.

\subsection{Optimized MACE engines on A100 GPUs (sources F and X)}
\label{sec:si-timings-mace-engines}

Source F is FastMACE~1.0, commit 43a9899, using the results recorded on November~8--9,
2026.\cite{si:fastmace2026timings} It combines CUDA graphs over the MD step, model rewrites, cuEquivariance,
and OpenEquivariance on one \mbox{A100-SXM4} 80GB GPU\@. The reported arithmetic is float32 with float64
energies; selected matrix products use 3xTF32 emulation of float32 accuracy. Reported values are medians over
eight blocks of 1000 steps for \mbox{MACE-OFF} and six blocks of 256 steps for \mbox{MACE-POLAR-1}.
\mbox{MACE-OFF23(S/M/L)} and \mbox{MACE-OFF24(M)} were timed on 648-atom water: their costs are 2.30, 4.02,
10.7, and 5.94~$\mu$s/atom/step, respectively. \mbox{MACE-POLAR-1} S/M/L were timed on 216-atom NaCl and
1944-atom NbCl$_5$ crystals; the latter costs are 4.00, 8.28, and 14.9~$\mu$s/atom/step.
Figure~\ref{fig:si-timings-mace}b and Table~\ref{tab:si-timings-fastmace} give the timings for both crystals.

Source X compares two implementations of \mbox{MACE-OFF23} in LAMMPS, \mbox{Symmetrix-XL} and
\mbox{ML-IAP-Kokkos} with cuEquivariance. Both timings measure 20 LAMMPS steps with fixed coordinates and no
neighbor-list rebuilds, using float32 precision on one A100~80GB GPU\@.\cite{si:symmetrix2026timings} The
reported costs for 5184-atom water are 4.50 and 13.99~$\mu$s/atom/step, respectively
(Figure~\ref{fig:si-timings-mace}a). Source X does not specify whether it used the medium or large
\mbox{MACE-OFF23} model. Both have the reported 5 Å cutoff.

\subsection{Symmetrix-XL pre-release on an RTX 5090 GPU (source R)}
\label{sec:si-timings-symmetrix}

Source R is the v0.2.0-prepare branch at commit 8fea813, dated November~8,
2026.\cite{si:symmetrix2026prerelease} Reported timings are for a periodic water box with 3000 atoms on one
RTX~5090 GPU\@. The median time to compute the energy, forces, and stress was 1.398~$\mu$s/atom for
\mbox{MACE-OFF23} (size unspecified) and 26.130~$\mu$s/atom for \mbox{MACE-POLAR-1-M}\@. The float32 direct
execution path uses one setup call and one warm-up followed by three timed calls; integration and
neighbor-list reconstruction are excluded.

Figure~\ref{fig:si-timings-mace}c shows the RTX 5090 results, and Table~\ref{tab:si-timings-symmetrix} lists
them alongside source X's A100 timings.

\subsection{SO3LR Tauri (source T)}
\label{sec:si-timings-so3lr}

Source T reports timings for SO3LR Tauri S, M, and L on an A100 GPU and an AMD MI355X
GPU\@.\cite{si:so3lr2026tauri} These are liquid-water simulations with flash kernels, cell-grid neighbor
search, and particle-mesh Ewald electrostatics and dispersion. The model uses float32, the MD state uses
float64, and reduced-precision matrix multiplication is disabled. Simulations used a time step of 0.5~fs.
Figure~\ref{fig:si-timings-normalized}c and Table~\ref{tab:si-timings-so3lr} show the timings for the
12,288-atom water box and the median timings in fast memory mode for systems with at least 100,000 atoms.

\clearpage

\begin{table}[p]
  \caption{
  H100 molecular benchmarks. The normalized wall time $c$ is in $\mu$s/atom/step. Water boxes using the FeNNol
  engine and the 96,000-atom \mbox{Deep-HP} run are listed separately. All \mbox{MACE-OFF23} timings use the
  FeNNol JAX port.
  }
  \label{tab:si-timings-h100}
  \centering
  \small
  \begin{tabular}{@{}lllrrl@{}}
    \toprule
    Model / code & GPU & System & Atoms & $c$ & Src. \\
    \midrule
    PENNe & H100 & Neat water & 1,566--85,812 & 1.26--3.38 & P \\
    PENNe-nonpol & H100 & Neat water & 1,566--72,963 & 1.23--2.87 & P \\
    FeNNix-Bio1(S) & H100 & Water; FeNNol & 648--12,000 & 0.389--1.47 & H \\
    FeNNix-Bio1(S) & H100 & Solvated DHFR & 23,558 & 0.408 & H \\
    FeNNix-Bio1(S) & H100 & Water; Deep-HP & 96,000 & 0.409 & H \\
    FeNNix-Bio1(M) & H100 & Water; FeNNol & 648--12,000 & 0.774--1.85 & H \\
    FeNNix-Bio1(M) & H100 & Solvated DHFR & 23,558 & 0.797 & H \\
    FeNNix-Bio1(M) & H100 & Water; Deep-HP & 96,000 & 0.818 & H \\
    MACE-OFF23(S) & H100 & Water; JAX port & 648--12,000 & 6.21--7.2 & H \\
    MACE-OFF23(S) & H100 & DHFR; JAX port & 23,558 & 6.11 & H \\
    MACE-OFF23(M) & H100 & Water; JAX port & 648--12,000 & 24--26.7 & H \\
    MACE-OFF23(L) & H100 & Water; JAX port & 648--4,800 & 82.3--90 & H \\
    \bottomrule
  \end{tabular}
\end{table}

\begin{table}[p]
  \caption{
  PENNe MD throughput in ns/day for neat water, using a 1-fs time step and one GPU per run.
  }
  \label{tab:si-timings-penne}
  \centering
  \small
  \begin{tabular}{@{}rrrrrrr@{}}
    \toprule
    & \multicolumn{2}{c}{H100} & \multicolumn{2}{c}{H200} & \multicolumn{2}{c}{A100} \\
    \cmidrule(lr){2-3} \cmidrule(lr){4-5} \cmidrule(l){6-7}
    Atoms & PENNe & Nonpol & PENNe & Nonpol & PENNe & Nonpol \\
    \midrule
    1,566 & 16.3 & 19.2 & 16.7 & 19.6 & 7.56 & 8.39 \\
    4,293 & 12.4 & 13.6 & 12.4 & 13.8 & 5.67 & 5.96 \\
    9,123 & 6.76 & 7.19 & 6.84 & 7.27 & 2.87 & 2.94 \\
    16,653 & 4.01 & 4.14 & 4.07 & 4.22 & 1.60 & 1.61 \\
    27,489 & 2.47 & 2.53 & 2.49 & 2.57 & 0.952 & 0.957 \\
    42,225 & 1.62 & 1.66 & 1.65 & 1.68 & 0.617 & 0.618 \\
    61,467 & 1.11 & 1.14 & 1.13 & 1.15 & 0.421 & 0.419 \\
    72,963 & 0.935 & 0.950 & 0.951 & 0.972 & 0.353 & 0.350 \\
    85,812 & 0.799 & - & 0.815 & 0.825 & 0.301 & - \\
    100,086 & - & - & 0.689 & 0.707 & - & - \\
    \bottomrule
  \end{tabular}
\end{table}

\begin{table}[p]
  \caption{
  H200 timings. The normalized wall time $c$ is in $\mu$s/atom/step. Ranges give the minimum and maximum
  across the listed sizes.
  }
  \label{tab:si-timings-h200}
  \centering
  \small
  \begin{tabular}{@{}lllrrl@{}}
    \toprule
    Model / code & GPU & System & Atoms & $c$ & Src. \\
    \midrule
    PENNe & H200 & Neat water & 1,566--100,086 & 1.24--3.31 & P \\
    PENNe-nonpol & H200 & Neat water & 1,566--100,086 & 1.22--2.81 & P \\
    UMA-S-1.2.1 Nitro & H200 & C fcc; model only & 10--15,000 & 12--214 & N \\
    UMA-S-1.2.1 Nitro & H200 & Diamond Si; ASE & 1,000 & 14.1 & O \\
    MACE-POLAR-1-S & H200 & Diamond Si; ASE & 1,000 & 78.5 & O \\
    MACE-POLAR-1-M & H200 & Diamond Si; ASE & 1,000 & 112 & O \\
    MACE-POLAR-1-L & H200 & Diamond Si; ASE & 1,000 & 170 & O \\
    \bottomrule
  \end{tabular}
\end{table}

\begin{table}[p]
  \caption{
  A100 molecular benchmarks. The normalized wall time $c$ is in $\mu$s/atom/step. Source G used a 40-GB A100
  GPU, source K used an 80-GB A100 GPU, and source C did not specify memory.
  }
  \label{tab:si-timings-a100}
  \centering
  \small
  \begin{tabular}{@{}lllrrl@{}}
    \toprule
    Model / code & GPU & System & Atoms & $c$ & Src. \\
    \midrule
    PENNe & A100 & Neat water & 1,566--85,812 & 3.25--7.30 & P \\
    PENNe-nonpol & A100 & Neat water & 1,566--72,963 & 3.21--6.57 & P \\
    FeNNix-Bio1(M) & A100 & Water & 648--12,000 & 1.98--3.61 & G \\
    FeNNix-Bio1(M) & A100 & Solvated proteins & 16,221--23,558 & 1.98--2.09 & G \\
    MACE-OFF23(S) & A100 & Water & 648--12,000 & 17.3--18.9 & G \\
    MACE-OFF23(S) & A100 & Solvated proteins & 16,221--23,558 & 16.7--17.2 & G \\
    FeNNix-Bio1(M), earlier code & A100 & Water & 648--4,800 & 2.73--3.5 & C \\
    MACE-OFF23(S) & A100 & Organic liquids & 600 & 68.6 & K \\
    MACE-OFF(M) & A100 & Organic liquids & 600 & 131 & K \\
    MACE-OFF23(L) & A100 & Organic liquids & 600 & 514 & K \\
    MACE-OFF24(M) & A100 & Solvated crambin & 18,000 & 16 & K \\
    \bottomrule
  \end{tabular}
\end{table}

\begin{table}[p]
  \caption{
  Independent H100 water benchmarks using ASE (source E)\@. The normalized wall time $c$ is in
  $\mu$s/atom/step. All runs use one 80-GB H100 GPU.
  }
  \label{tab:si-timings-ase}
  \centering
  \small
  \begin{tabular}{@{}lllrrl@{}}
    \toprule
    Model / code & GPU & System & Atoms & $c$ & Src. \\
    \midrule
    FeNNix-Bio1(S) & H100 & Water; ASE & 774--21,384 & 4.5--14.4 & E \\
    FeNNix-Bio1(M) & H100 & Water; ASE & 774--21,384 & 4.79--14.8 & E \\
    MACE-OFF23(S) & H100 & Water; ASE & 774--21,384 & 32.3--41.5 & E \\
    MACE-OFF24(M) & H100 & Water; ASE & 774--6,282 & 123--128 & E \\
    MACE-OFF23(L) & H100 & Water; ASE & 774--2,661 & 260--263 & E \\
    UMA-S-1.1 & H100 & Water; ASE & 774--21,384 & 103--360 & E \\
    \bottomrule
  \end{tabular}
\end{table}

\begin{table}[p]
  \caption{
  FastMACE timings (source F)\@. $c$ is the full MD-step cost in $\mu$s/atom/step. All runs use one
  \mbox{A100-SXM4} 80GB GPU.
  }
  \label{tab:si-timings-fastmace}
  \centering
  \small
  \begin{tabular}{@{}lllrrl@{}}
    \toprule
    Model / code & GPU & System & Atoms & $c$ & Src. \\
    \midrule
    MACE-OFF23(S) & A100 & Water; FastMACE & 648 & 2.3 & F \\
    MACE-OFF23(M) & A100 & Water; FastMACE & 648 & 4.02 & F \\
    MACE-OFF23(L) & A100 & Water; FastMACE & 648 & 10.7 & F \\
    MACE-OFF24(M) & A100 & Water; FastMACE & 648 & 5.94 & F \\
    MACE-POLAR-1-S & A100 & NaCl; FastMACE & 216 & 10.6 & F \\
    MACE-POLAR-1-S & A100 & NbCl$_5$; FastMACE & 1,944 & 4 & F \\
    MACE-POLAR-1-M & A100 & NaCl; FastMACE & 216 & 19.2 & F \\
    MACE-POLAR-1-M & A100 & NbCl$_5$; FastMACE & 1,944 & 8.28 & F \\
    MACE-POLAR-1-L & A100 & NaCl; FastMACE & 216 & 35.7 & F \\
    MACE-POLAR-1-L & A100 & NbCl$_5$; FastMACE & 1,944 & 14.9 & F \\
    \bottomrule
  \end{tabular}
\end{table}

\begin{table}[p]
  \caption{
  \mbox{Symmetrix-XL} and \mbox{ML-IAP} comparisons. The cost $c$ is in $\mu$s/atom/step for X and
  $\mu$s/atom/call for R.
  }
  \label{tab:si-timings-symmetrix}
  \centering
  \small
  \begin{tabular}{@{}lllrrl@{}}
    \toprule
    Model / code & GPU & System & Atoms & $c$ & Src. \\
    \midrule
    MACE-OFF23(M/L), ML-IAP + cuEquivariance & A100 & Water; LAMMPS & 5,184 & 14 & X \\
    MACE-OFF23(M/L), Symmetrix-XL & A100 & Water; LAMMPS & 5,184 & 4.5 & X \\
    MACE-OFF23, size unspecified & RTX 5090 & Water; model call & 3,000 & 1.4 & R \\
    MACE-POLAR-1-M & RTX 5090 & Water; model call & 3,000 & 26.1 & R \\
    \bottomrule
  \end{tabular}
\end{table}

\begin{table}[p]
  \caption{
  SO3LR Tauri timings for liquid water on one GPU, in $\mu$s/atom/step. The two timing columns describe
  different system-size regimes.
  }
  \label{tab:si-timings-so3lr}
  \centering
  \small
  \begin{tabular}{@{}llrrl@{}}
    \toprule
    Model & GPU & $N = 12{,}288$ & Median, $N \geq 100{,}000$ & Source \\
    \midrule
    SO3LR Tauri-S & A100 & 1.64 & 1.7 & T \\
    SO3LR Tauri-M & A100 & 2.36 & 2.5 & T \\
    SO3LR Tauri-L & A100 & 8.63 & 8.7 & T \\
    SO3LR Tauri-S & MI355X & 0.787 & 0.69 & T \\
    SO3LR Tauri-M & MI355X & 1.1 & 0.98 & T \\
    SO3LR Tauri-L & MI355X & 3.33 & 3.2 & T \\
    \bottomrule
  \end{tabular}
\end{table}

\clearpage

\section{Hydration free energies: coverage, ionic reference alignment, and residuals}
\label{sec:si-hydration}

\subsection{Coverage and chemical identities}
\label{sec:si-hydration-coverage}

We evaluated all 642 neutral FreeSolv molecules with PENNe and 87 of those molecules with \mbox{PENNe-nonpol}.
The remaining 555 neutral molecules contribute only to the polarizable full-set statistics. On the 87 shared
molecules, the MAEs are 0.43 and 0.53~kcal\,mol$^{-1}$, the root-mean-square errors (RMSEs) are 0.56 and
0.73~kcal\,mol$^{-1}$, and the mean signed errors are $+0.11$ and $-0.44$~kcal\,mol$^{-1}$ for PENNe and
\mbox{PENNe-nonpol}, respectively. The ionic set contains 15 monovalent solutes from
DISSOLVE:\cite{si:nevolianis2023dissolve} eight carboxylate anions and seven protonated amines
(Table~\ref{tab:si-ions}). The protonated amines are substituted ammonium ions. Our initial focus on
protonated amines and carboxylates reflects the importance of ionizable amine and carboxylic-acid groups in
drug discovery;\cite{si:manallack2007pka} broader ionic evaluation is in progress. Nine ions have results for
both variants: five protonated amines and four carboxylates. \mbox{PENNe-nonpol} simulations crashed for the
remaining six ions.

\begin{table}[b]
  \caption{
  Individual ionic hydration free energies in kcal\,mol$^{-1}$. Model values include the fitted Galvani
  contribution. Parentheses give the supplied simulation uncertainties.
  }
  \label{tab:si-ions}
  \centering
  \small
  \begin{tabular}{@{}rlcrrr@{}}
    \toprule
    ID & Solute & $q/e$ & Reference & PENNe & Nonpol \\
    \midrule
    4 & Isopropylammonium & $+1$ & $-64.9$ & $-66.53$ (0.07) & $-62.90$ (0.06) \\
    6 & Cyclohexylammonium & $+1$ & $-64.6$ & $-64.08$ (0.08) & $-61.05$ (0.08) \\
    7 & Allylammonium & $+1$ & $-67.3$ & $-68.99$ (0.07) & $-65.20$ (0.07) \\
    10 & Dipropylammonium & $+1$ & $-56.3$ & $-56.27$ (0.08) & - \\
    12 & Trimethylammonium & $+1$ & $-57.0$ & $-57.91$ (0.07) & $-54.18$ (0.06) \\
    14 & Anilinium & $+1$ & $-69.0$ & $-68.70$ (0.08) & - \\
    26 & Azetidinium & $+1$ & $-63.6$ & $-64.48$ (0.07) & $-60.68$ (0.06) \\
    48 & Formate & $-1$ & $-79.5$ & $-80.09$ (0.06) & $-76.89$ (0.06) \\
    49 & Acetate & $-1$ & $-81.7$ & $-81.67$ (0.07) & - \\
    50 & Propionate & $-1$ & $-79.5$ & $-80.62$ (0.12) & $-76.77$ (0.09) \\
    51 & Hexanoate & $-1$ & $-79.3$ & $-79.33$ (0.17) & - \\
    52 & Acrylate & $-1$ & $-77.8$ & $-80.57$ (0.07) & - \\
    53 & Pyruvate & $-1$ & $-72.4$ & $-73.18$ (0.08) & $-69.09$ (0.08) \\
    54 & Benzoate & $-1$ & $-75.4$ & $-74.98$ (0.18) & $-70.67$ (0.09) \\
    104 & Chloroacetate & $-1$ & $-73.0$ & $-72.41$ (0.09) & - \\
    \bottomrule
  \end{tabular}
\end{table}

\suppressfloats[t]
\begin{figure}[t]
  \centering
  \includegraphics[width=0.9\textwidth]{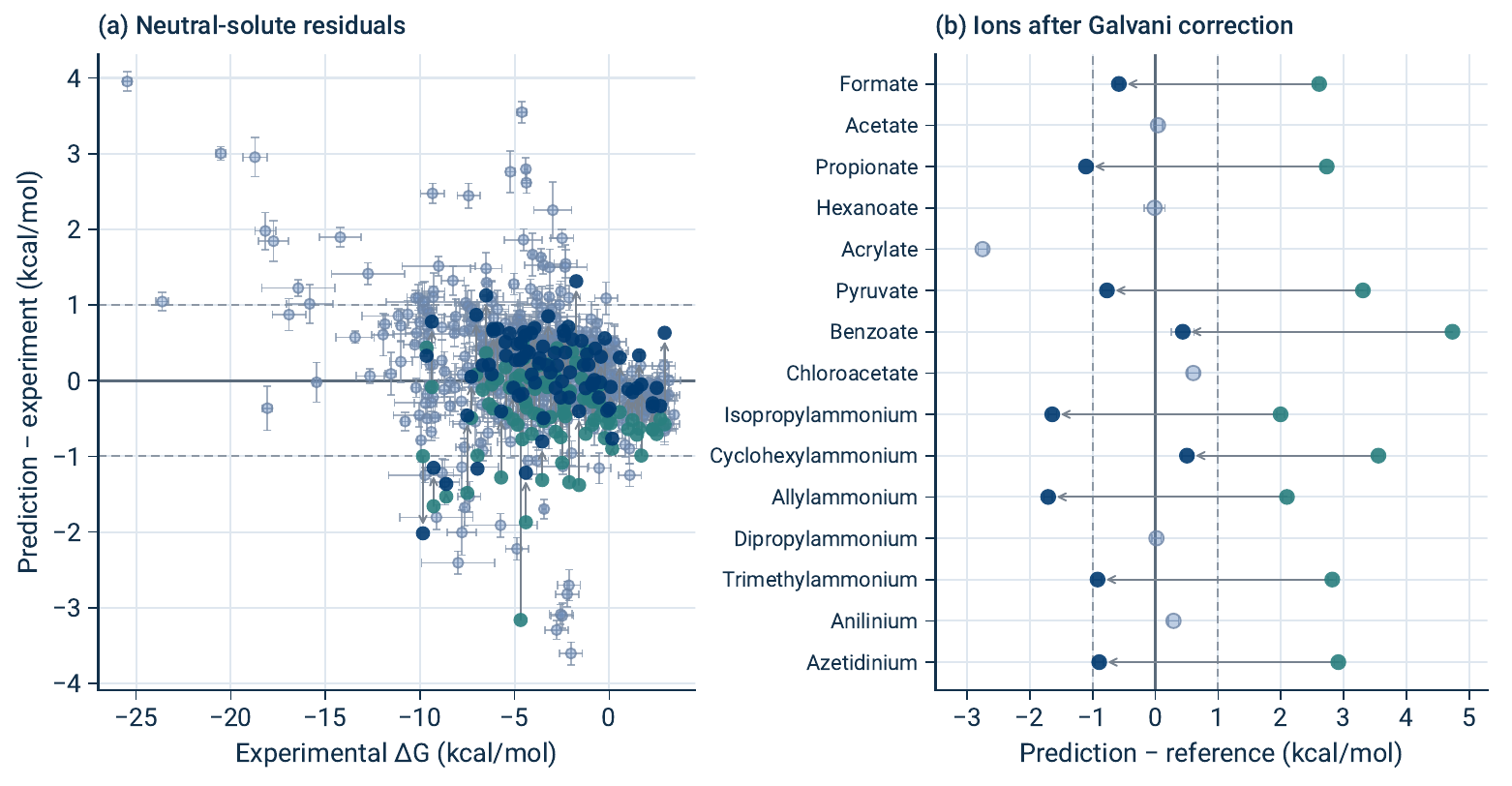}
  \caption{
  Hydration free-energy residuals. (a)~Neutral FreeSolv solutes. (b)~Individual ions after the model-specific
  Galvani corrections in Equation~\ref{eq:si-galvani}. Positive residuals indicate hydration that is too weak.
  Dark blue and teal circles show PENNe and \mbox{PENNe-nonpol} predictions for solutes with both models, and pale
  blue circles show predictions for solutes evaluated with PENNe only. Arrows point from nonpol to polarizable
  predictions. In panel~a, horizontal bars show supplied experimental uncertainties and vertical bars show
  simulation uncertainties conditional on the reference values. Panel~b shows simulation uncertainties
  horizontally; experimental uncertainties are not available for the ion set. Dashed lines mark
  $\pm 1$~kcal\,mol$^{-1}$.
  }
  \label{fig:si-hydration-residuals}
\end{figure}

\subsection{Galvani contribution and maximum-likelihood estimation}
\label{sec:si-hydration-galvani}

Single-ion hydration free energies require an electrostatic reference convention; a charge-dependent potential
contribution must be accounted for when comparing bulk simulations with single-ion reference
values.\cite{si:nevolianis2023dissolve,si:shi2020hydration} For each model $m$, we use
\begin{equation}
  G_{im}^{\mathrm{corr}} = G_{im}^{\mathrm{raw}} + z_i \delta_m, \qquad \hat{\delta}_m = \frac{\sum_{i \in
    \mathcal{I}_m} z_i(G_i^{\mathrm{ref}} - G_{im}^{\mathrm{raw}})}{\sum_{i \in \mathcal{I}_m} z_i^2}.
  \label{eq:si-galvani}
\end{equation}

Here $G_{im}^{\mathrm{corr}}$ is the corrected free energy, $G_{im}^{\mathrm{raw}}$ is the raw free energy,
$i$ is the species index, $z_i = \pm 1$ is the formal charge, $\delta_m$ is the free-energy correction per
unit charge, and $\mathcal{I}_m$ contains all available ions for model $m$. This is the maximum-likelihood
estimator for independent Gaussian residuals with a shared variance within each model. The fitted
contributions are $-16.50$~kcal\,mol$^{-1}$ for PENNe ($n = 15$) and $-16.47$~kcal\,mol$^{-1}$ for
\mbox{PENNe-nonpol} ($n = 9$). The correction thus lowers the cation free energies and raises the anion free
energies. The correction is fit to the same reference ions used for scoring; the reported ionic MAEs thus
describe residual agreement after reference alignment.

\subsection{Metrics, uncertainty, and subset sensitivity}
\label{sec:si-hydration-metrics}

We define the signed residual as $r_{im} = G_{im}^{\mathrm{corr}} - G_i^{\mathrm{ref}}$, so a positive
residual means that hydration is too weak. The ionic mean signed errors are $-0.57$~kcal\,mol$^{-1}$ for PENNe
and $+2.97$~kcal\,mol$^{-1}$ for \mbox{PENNe-nonpol}. To characterize variation across this small solute set, we
performed 10,000 bootstrap resamples separately within cations and anions, preserving the original charge
counts and refitting $\delta_m$ in each resample. The resulting percentile 95\% intervals for the mean signed
error are $[-1.05, -0.12]$~kcal\,mol$^{-1}$ and $[2.55, 3.48]$~kcal\,mol$^{-1}$, respectively. These intervals
describe solute-sampling variability conditional on the selected chemical classes and reference values.

The nonpol residuals are positive for every completed ion, with means of $+2.68$~kcal\,mol$^{-1}$ for cations
and $+3.35$~kcal\,mol$^{-1}$ for anions. A Galvani correction acts with opposite signs for the two charge
classes and cannot remove a common positive bias from both. On the nine shared ions, the MAEs are 0.95 and
2.97~kcal\,mol$^{-1}$ for PENNe and \mbox{PENNe-nonpol}, respectively. Restricting both the fit and scoring to
those same nine ions gives fitted contributions of $-16.22$ and $-16.47$~kcal\,mol$^{-1}$ and MAEs of 0.92 and
2.97~kcal\,mol$^{-1}$, respectively. The conclusion is thus unchanged when both fits use the same solutes.
Table~\ref{tab:si-ions} lists the hydration free energies of the individual ions.

\begin{table}[t]
  \caption{
  The 20 FreeSolv molecules with the largest absolute errors in the hydration free energies predicted by
  PENNe, in kcal\,mol$^{-1}$. The error is the prediction minus the experimental value, so a positive error
  means that hydration is predicted to be too weak. Database IDs, compound names, and SMILES strings are those
  of the FreeSolv database.\cite{si:mobley2014}
  }
  \label{tab:si-freesolv-outliers}
  \centering
  \footnotesize
  \setlength{\tabcolsep}{4pt}
  \begin{tabular}{@{}l>{\raggedright\arraybackslash}p{5.0cm}>{\raggedright\arraybackslash}p{4.1cm}rrr@{}}
    \toprule
    Database ID & Compound & SMILES & Experiment & PENNe & Error \\
    \midrule
    mobley\_9534740 &
      (2R,3R,4S,5S,6R)-6-(hydroxymethyl)tetrahydropyran-2,3,4,5-tetrol &
      \smiles{C([C@@H]1[C@H]([C@@H]([C@H]([C@@H](O1)O)O)O)O)O} &
      $-25.47$ &
      $-21.52$ &
      $+3.95$ \\
    mobley\_6854178 & isopropyl formate & \smiles{CC(C)OC=O} & $-2.02$ & $-5.62$ & $-3.60$ \\
    mobley\_8208692 &
      1,2,3,4-tetrachloro-5-(2,3,4,6-tetrachlorophenyl)benzene &
      \smiles{c1c(c(c(c(c1Cl)Cl)Cl)Cl)c2c(cc(c(c2Cl)Cl)Cl)Cl} &
      $-4.61$ &
      $-1.06$ &
      $+3.55$ \\
    mobley\_1717215 & methyl formate & \smiles{COC=O} & $-2.78$ & $-6.07$ & $-3.29$ \\
    mobley\_8754702 & propyl formate & \smiles{CCCOC=O} & $-2.48$ & $-5.59$ & $-3.11$ \\
    mobley\_2294995 & ethyl formate & \smiles{CCOC=O} & $-2.56$ & $-5.65$ & $-3.09$ \\
    mobley\_1896013 &
      (2S,3R,4S,5R)-oxane-2,3,4,5-tetrol &
      \smiles{C1[C@H]([C@@H]([C@H]([C@H](O1)O)O)O)O} &
      $-20.52$ &
      $-17.52$ &
      $+3.00$ \\
    mobley\_2727678 & 5-iodouracil & \smiles{c1c(c(=O)[nH]c(=O)[nH]1)I} & $-18.72$ & $-15.77$ & $+2.95$ \\
    mobley\_7455579 & isobutyl formate & \smiles{CC(C)COC=O} & $-2.22$ & $-5.04$ & $-2.82$ \\
    mobley\_667278 &
      1,2,3,4-tetrachloro-5-(2,3,4-trichlorophenyl)benzene &
      \smiles{c1cc(c(c(c1c2cc(c(c(c2Cl)Cl)Cl)Cl)Cl)Cl)Cl} &
      $-4.40$ &
      $-1.61$ &
      $+2.79$ \\
    mobley\_1396156 &
      pentachloronitrobenzene &
      \smiles{c1(c(c(c(c(c1Cl)Cl)Cl)Cl)Cl)N(=O)=O} &
      $-5.22$ &
      $-2.46$ &
      $+2.76$ \\
    mobley\_4924862 & isopentyl formate & \smiles{CC(C)CCOC=O} & $-2.13$ & $-4.83$ & $-2.70$ \\
    mobley\_8311303 &
      1,2,4,5-tetrachloro-3-(3,4-dichlorophenyl)benzene &
      \smiles{c1cc(c(cc1c2c(c(cc(c2Cl)Cl)Cl)Cl)Cl)Cl} &
      $-4.38$ &
      $-1.76$ &
      $+2.62$ \\
    mobley\_1944394 &
      [2-benzhydryloxyethyl]-dimethyl-amine &
      \smiles{CN(C)CCOC(c1ccccc1)c2ccccc2} &
      $-9.34$ &
      $-6.87$ &
      $+2.47$ \\
    mobley\_5282042 & Amitriptyline & \smiles{CN(C)CCC=C1c2ccccc2CCc3c1cccc3} & $-7.43$ & $-4.99$ & $+2.44$ \\
    mobley\_2725215 &
      nitralin &
      \smiles{CCCN(CCC)c1c(cc(cc1[N+](=O)[O-])S(=O)(=O)C)[N+](=O)[O-]} &
      $-7.98$ &
      $-10.39$ &
      $-2.41$ \\
    mobley\_5456566 &
      1,2,3,4,5-pentachloro-6-(2,3,4,5,6-pentachlorophenyl)benzene &
      \smiles{c1(c(c(c(c(c1Cl)Cl)Cl)Cl)Cl)c2c(c(c(c(c2Cl)Cl)Cl)Cl)Cl} &
      $-2.98$ &
      $-0.73$ &
      $+2.25$ \\
    mobley\_9201263 & methyl methanesulfonate & \smiles{COS(=O)(=O)C} & $-4.87$ & $-7.09$ & $-2.22$ \\
    mobley\_5200358 & aldicarb & \smiles{CC(C)(/C=N\OC(=O)NC)SC} & $-9.84$ & $-11.86$ & $-2.02$ \\
    mobley\_3265457 & 2-chlorosyringaldehyde & \smiles{COc1cc(c(c(c1O)OC)Cl)C=O} & $-7.78$ & $-9.79$ & $-2.01$ \\
    \bottomrule
  \end{tabular}
\end{table}

The full neutral set has an MAE of 0.51~kcal\,mol$^{-1}$, an RMSE of 0.76~kcal\,mol$^{-1}$, and a mean signed
error of $+0.16$~kcal\,mol$^{-1}$; 565 of 642 predictions (88\%) lie within 1~kcal\,mol$^{-1}$ of experiment.
The largest absolute error is 3.95~kcal\,mol$^{-1}$ for glucose, for which hydration is predicted to be too
weak. The other large positive residuals are dominated by polyhydroxylated sugars and polychlorinated
biphenyls. Five of the ten largest absolute errors are for alkyl formates---methyl, ethyl, propyl, isopropyl,
and isobutyl formate---for which the predicted hydration free energies are 2.82--3.60~kcal\,mol$^{-1}$ too
favorable. Table~\ref{tab:si-freesolv-outliers} lists the 20 molecules with the largest absolute errors.
Hydration free-energy residuals and uncertainties are shown in Figure~\ref{fig:si-hydration-residuals}.

\section{CLN025 folding simulations}
\label{sec:si-cln025}

For CLN025, we used the sequence YYDPETGTWY with charged termini. Starting from PDB entry
5AWL,\cite{si:honda2008} we ran 1.2 ns of MD simulation at 1000 K in the NVT ensemble, and selected the final
frame as the unfolded starting structure for PENNe simulations. For the 1000 K simulation, we used the
\mbox{DES-Amber} protein force field\cite{si:piana2020} and the \mbox{TIP4P-D} water model.\cite{si:piana2015}
Section~\ref{sec:si-md-cln025} describes the protocol for the subsequent PENNe simulations.

Root-mean-square deviations (RMSDs) were computed after least-squares fitting on the 40 backbone atoms.
Heavy-atom RMSDs used 91 non-hydrogen atoms (both C-terminal oxygens excluded), with symmetry-equivalent atoms
of Tyr, Asp, and Glu permuted to minimize the deviation. A hydrogen bond was counted as formed when the
N$\cdots$O distance was at most 3.5~Å and the N--H$\cdots$O angle was at least 135$^\circ$. Native contacts
were the 11 pairs of residues, at least three apart in sequence, with non-hydrogen atoms within 4.5~Å of each
other in the crystal structure.

\begin{figure}[t]
  \centering
  \includegraphics[width=0.78\textwidth]{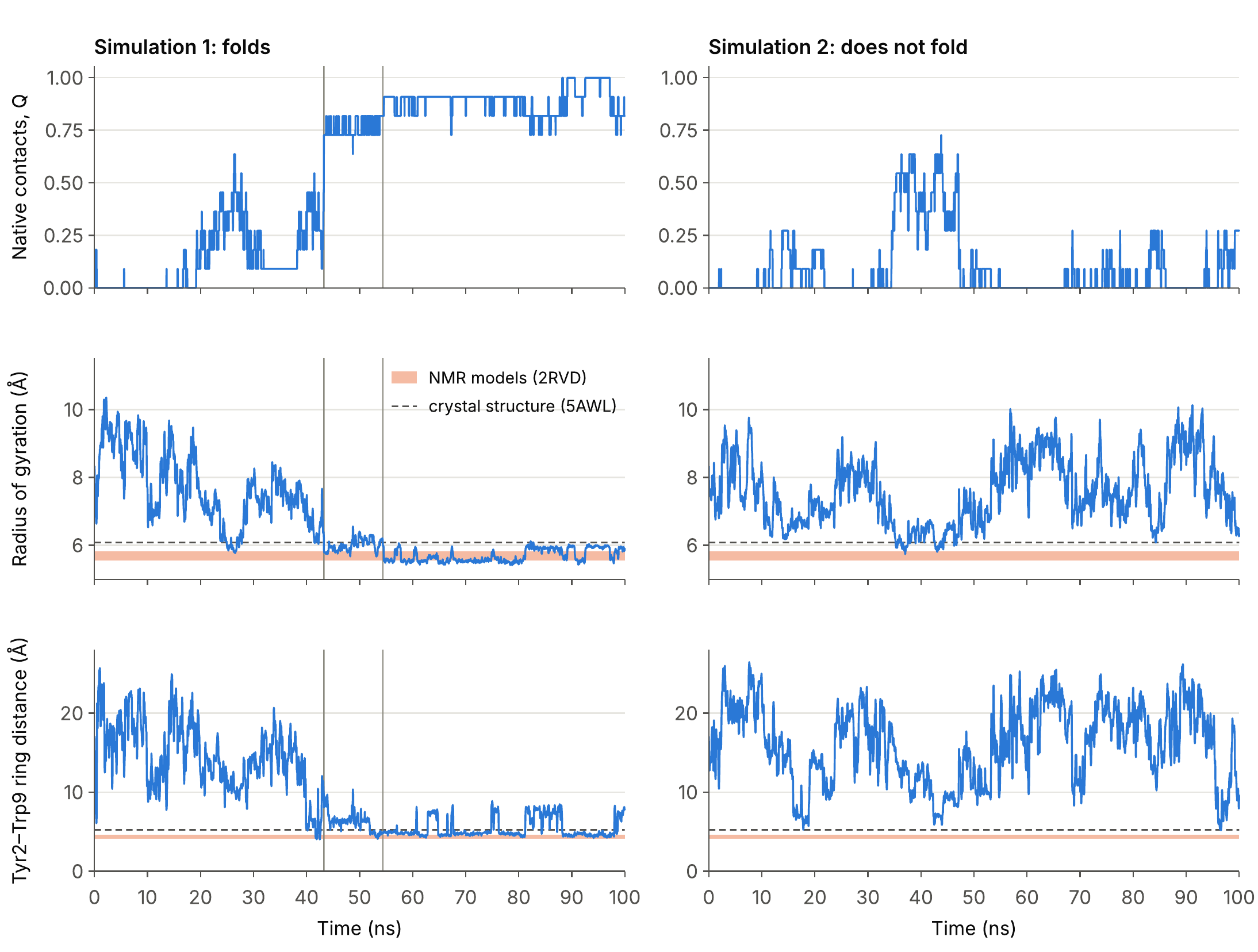}
  \caption{
  Native contacts and compaction in the two CLN025 simulations. Shown are the fraction of native contacts, Q
  (top), the radius of gyration (middle), and the distance between the Tyr2 and Trp9 ring centers (bottom).
  Results from one random velocity initialization (simulation 1) are shown on the left, and results from the
  other (simulation 2) are shown on the right. In the middle and bottom rows, dashed lines show values for the
  crystal structure (PDB 5AWL), and shaded bands show the range of the 20 models of the NMR ensemble (PDB
  2RVD\cite{si:honda2008}). Vertical lines mark formation of the native turn (43.3~ns) and closure of the
  termini (54.4~ns) in simulation 1. Curves are 100-ps running medians.
  }
  \label{fig:si-cln025-contacts}
\end{figure}

Figure~\ref{fig:si-cln025-contacts} shows the fraction of native contacts, the radius of gyration, and the
separation of the Tyr2 and Trp9 rings in both simulations. The radius of gyration is mass-weighted and uses
the same 91 non-hydrogen atoms; the ring separation is the distance between the centers of the six ring
carbons of Tyr2 and the nine ring atoms of Trp9.

\section{Structure of liquid water and densities of organic liquids}
\label{sec:si-liquids}

\begin{figure}[t]
  \centering
  \includegraphics[width=\textwidth]{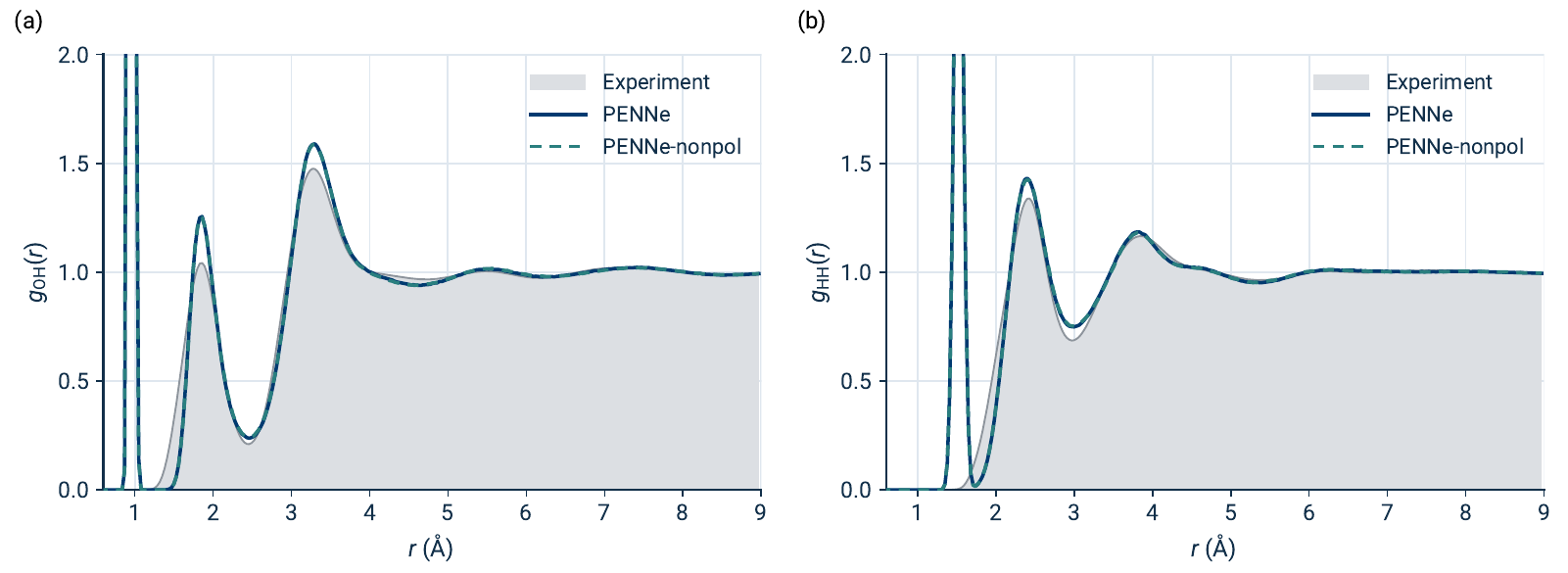}
  \caption{
  RDFs of liquid water at ambient conditions. (a)~Oxygen-hydrogen and (b)~hydrogen-hydrogen RDFs. Gray shaded
  regions show the RDFs derived from X-ray and neutron scattering experiments,\cite{si:soper2013rdf} which
  contain only intermolecular correlations; solid and dashed lines show PENNe and \mbox{PENNe-nonpol},
  respectively, which nearly coincide.
  }
  \label{fig:si-water-rdfs}
\end{figure}

Figure~\ref{fig:si-water-rdfs} compares the oxygen-hydrogen and hydrogen-hydrogen radial distribution
functions (RDFs) of liquid water, $g_{\mathrm{OH}}(r)$ and $g_{\mathrm{HH}}(r)$, from PENNe and \mbox{PENNe-nonpol}
simulations at ambient conditions (Section~\ref{sec:si-md-liquids}) with the RDFs derived from X-ray and
neutron total scattering experiments.\cite{si:soper2013rdf} The oxygen-oxygen RDF is shown in
Figure~\ref{fig:water}c of the main text. The experimental RDFs contain only intermolecular correlations, so
the intramolecular peaks of the simulations, at 0.96~Å in $g_{\mathrm{OH}}(r)$ and 1.53~Å in
$g_{\mathrm{HH}}(r)$, have no experimental counterpart and extend beyond the vertical scale of the figure.

PENNe and \mbox{PENNe-nonpol} gave nearly identical RDFs, and both reproduced the positions of the intermolecular
features. In $g_{\mathrm{OH}}(r)$, the hydrogen-bond peak was at 1.85~Å (experiment: 1.85~Å), the following
minimum at 2.46~Å (2.45~Å), and the second peak at 3.29~Å (3.28~Å)\@. In $g_{\mathrm{HH}}(r)$, the first
intermolecular peak was at 2.40~Å (2.42~Å), the following minimum at 2.99~Å (2.98~Å), and the second peak at
3.82~Å (3.85~Å)\@. The simulated peaks were higher and narrower than the experimental ones: the heights were
1.26 compared with 1.04 for the hydrogen-bond peak and 1.59 compared with 1.48 for the second peak of
$g_{\mathrm{OH}}(r)$, and 1.43 compared with 1.34 for the first intermolecular peak of $g_{\mathrm{HH}}(r)$.
Our simulations sampled the nuclei classically, whereas the experimental RDFs include the broadening that
results from the quantum-mechanical delocalization of the protons. Beyond 4~Å, the simulated and experimental
RDFs differed by at most 0.03.

Table~\ref{tab:si-liquid-densities} lists the densities of the individual organic liquids obtained with PENNe
and \mbox{PENNe-nonpol}, together with the experimental reference values of the benchmark.\cite{si:weber2025} Each
liquid was simulated at the temperature of the experimental measurement, with the protocol described in
Section~\ref{sec:si-md-liquids}. Over the 61 liquids compared in the main text, the MAEs are 0.031 and
0.022~g~cm$^{-3}$ for PENNe and \mbox{PENNe-nonpol}, respectively.

\begin{table}[tp]
  \caption{
  Densities of organic liquids in g~cm$^{-3}$ from simulations with PENNe and \mbox{PENNe-nonpol} and from
  experiment.\cite{si:weber2025} \emph{T} is the temperature of the experimental measurement and of the
  simulation. \textsuperscript{a} Not part of the 61-liquid comparison in the main text, because no
  \mbox{MPNICE-Organic} result is available for this liquid.
  }
  \label{tab:si-liquid-densities}
  \centering
  \footnotesize
  \begin{tabular}{@{}llrrrr@{}}
    \toprule
    Liquid & SMILES & T (K) & Experiment & PENNe & PENNe-nonpol \\
    \midrule
    1,2-dichloroethane & \smiles{ClCCCl} & 303 & 1.245 & 1.281 & 1.247 \\
    1,2-dimethoxyethane & \smiles{COCCOC} & 303 & 0.864 & 0.870 & 0.875 \\
    1,3-dioxolane & \smiles{C1COCO1} & 298 & 1.060 & 1.090 & 1.091 \\
    1,4-dioxane & \smiles{C1COCCO1} & 298 & 1.034 & 1.052 & 1.058 \\
    1-butanol & \smiles{CCCCO} & 298 & 0.809 & 0.818 & 0.825 \\
    1-octanol\textsuperscript{a} & \smiles{CCCCCCCCO} & 298 & 0.826 & 0.839 & 0.839 \\
    1-propanol & \smiles{CCCO} & 303 & 0.800 & 0.809 & 0.814 \\
    2-butanone & \smiles{CCC(C)=O} & 303 & 0.800 & 0.808 & 0.811 \\
    N,N-dimethylformamide & \smiles{CN(C)C=O} & 303 & 0.945 & 0.968 & 0.967 \\
    N-methyl-2-pyrrolidone & \smiles{CN1CCCC1=O} & 303 & 1.023 & 1.052 & 1.055 \\
    acetic acid & \smiles{CC(O)=O} & 303 & 1.045 & 1.058 & 1.051 \\
    acetone & \smiles{CC(C)=O} & 303 & 0.784 & 0.789 & 0.793 \\
    acetonitrile & \smiles{CC#N} & 298 & 0.786 & 0.808 & 0.808 \\
    acetophenone & \smiles{CC(=O)C1=CC=CC=C1} & 298 & 1.028 & 1.047 & 1.044 \\
    anisole & \smiles{COC1=CC=CC=C1} & 298 & 0.994 & 1.015 & 1.019 \\
    benzamide & \smiles{NC(=O)C1=CC=CC=C1} & 408 & 1.079 & 1.098 & 1.101 \\
    benzene & \smiles{C1=CC=CC=C1} & 298 & 0.876 & 0.913 & 0.903 \\
    benzenethiol & \smiles{SC1=CC=CC=C1} & 298 & 1.077 & 1.097 & 1.097 \\
    bromobenzene & \smiles{BrC1=CC=CC=C1} & 298 & 1.495 & 1.512 & 1.525 \\
    carbon tetrachloride & \smiles{ClC(Cl)(Cl)Cl} & 298 & 1.594 & 1.641 & 1.617 \\
    chlorobenzene & \smiles{ClC1=CC=CC=C1} & 298 & 1.106 & 1.124 & 1.130 \\
    chloroform & \smiles{ClC(Cl)Cl} & 303 & 1.479 & 1.531 & 1.503 \\
    cyclohexane & \smiles{C1CCCCC1} & 303 & 0.774 & 0.791 & 0.793 \\
    dibromomethane & \smiles{BrCBr} & 298 & 2.497 & 2.801 & 2.471 \\
    dichloromethane & \smiles{ClCCl} & 298 & 1.327 & 1.428 & 1.347 \\
    diethyl carbonate & \smiles{CCOC(=O)OCC} & 303 & 0.969 & 0.983 & 0.985 \\
    diethyl ether & \smiles{CCOCC} & 298 & 0.714 & 0.727 & 0.732 \\
    diethylene glycol & \smiles{OCCOCCO} & 293 & 1.120 & 1.122 & 1.130 \\
    diglyme & \smiles{COCCOCCOC} & 298 & 0.943 & 0.951 & 0.959 \\
    dimethyl carbonate & \smiles{COC(=O)OC} & 303 & 1.064 & 1.093 & 1.086 \\
    dimethyl sulfide & \smiles{CSC} & 298 & 0.848 & 0.899 & 0.876 \\
    \bottomrule
  \end{tabular}
\end{table}

\begin{table}[tp]
  \ContinuedFloat
  \caption[]{(continued)}
  \centering
  \footnotesize
  \begin{tabular}{@{}llrrrr@{}}
    \toprule
    Liquid & SMILES & T (K) & Experiment & PENNe & PENNe-nonpol \\
    \midrule
    dimethyl sulfoxide & \smiles{CS(C)=O} & 303 & 1.101 & 1.132 & 1.123 \\
    ethanol & \smiles{CCO} & 298 & 0.789 & 0.796 & 0.804 \\
    ethyl acetate & \smiles{CCOC(C)=O} & 298 & 0.900 & 0.913 & 0.914 \\
    ethyl methyl carbonate & \smiles{CCOC(=O)OC} & 298 & 1.012 & 1.031 & 1.032 \\
    ethylene carbonate & \smiles{O=C1OCCO1} & 317 & 1.321 & 1.364 & 1.348 \\
    ethylene glycol & \smiles{OCCO} & 298 & 1.113 & 1.114 & 1.118 \\
    fluorobenzene & \smiles{FC1=CC=CC=C1} & 298 & 1.022 & 1.042 & 1.041 \\
    fluoroethylene carbonate & \smiles{C1(OC(CO1)F)=O} & 298 & 1.485 & 1.525 & 1.509 \\
    formaldehyde & \smiles{C=O} & 258 & 0.815 & 1.015 & 0.904 \\
    glycerol & \smiles{OCC(O)CO} & 298 & 1.261 & 1.258 & 1.259 \\
    hexamethylphosphoramide & \smiles{CN(C)P(=O)(N(C)C)N(C)C} & 298 & 1.030 & 1.040 & 1.043 \\
    hexane & \smiles{CCCCCC} & 298 & 0.661 & 0.673 & 0.675 \\
    methanethiol & \smiles{CS} & 298 & 0.867 & 0.917 & 0.896 \\
    methanol & \smiles{CO} & 298 & 0.791 & 0.799 & 0.799 \\
    methyl acetate & \smiles{COC(C)=O} & 298 & 0.934 & 0.953 & 0.946 \\
    methyl benzoate & \smiles{COC(=O)C1=CC=CC=C1} & 303 & 1.084 & 1.105 & 1.107 \\
    methyl tert-butyl ether & \smiles{COC(C)(C)C} & 303 & 0.735 & 0.739 & 0.747 \\
    morpholine & \smiles{C1COCCN1} & 298 & 1.000 & 1.013 & 1.022 \\
    nitrobenzene & \smiles{[O-][N+](=O)C1=CC=CC=C1} & 298 & 1.204 & 1.243 & 1.253 \\
    nitromethane & \smiles{C[N+]([O-])=O} & 298 & 1.137 & 1.166 & 1.203 \\
    o-xylene & \smiles{CC1=C(C)C=CC=C1} & 278 & 0.880 & 0.921 & 0.918 \\
    propylene carbonate & \smiles{CC1COC(=O)O1} & 298 & 1.205 & 1.235 & 1.231 \\
    pyridine & \smiles{C1=CC=NC=C1} & 298 & 0.982 & 1.017 & 1.014 \\
    quinoline & \smiles{C1=CC2=CC=CN=C2C=C1} & 293 & 1.098 & 1.137 & 1.132 \\
    tert-butyl alcohol & \smiles{CC(C)(C)O} & 298 & 0.789 & 0.788 & 0.796 \\
    tetrahydrofuran & \smiles{C1CCOC1} & 303 & 0.883 & 0.903 & 0.906 \\
    thioanisole & \smiles{CSC1=CC=CC=C1} & 298 & 1.058 & 1.080 & 1.082 \\
    thiophene & \smiles{S1C=CC=C1} & 298 & 1.065 & 1.101 & 1.087 \\
    toluene & \smiles{CC1=CC=CC=C1} & 298 & 0.867 & 0.894 & 0.890 \\
    triethylamine & \smiles{CCN(CC)CC} & 298 & 0.728 & 0.740 & 0.744 \\
    vinylene carbonate & \smiles{O=C1OC=CO1} & 303 & 1.350 & 1.422 & 1.380 \\
    \bottomrule
  \end{tabular}
\end{table}


\begin{thebibliography}{124}

\bibitem{rezac2016benchmark}
  Řezáč, J.; Hobza, P. Benchmark calculations of interaction energies in noncovalent complexes and their
  applications. \textit{Chemical Reviews}, 116: 5038--5071, 2016.

\bibitem{beran2016polymorph}
  Beran, G. J.~O. Modeling polymorphic molecular crystals with electronic structure theory. \textit{Chemical
  Reviews}, 116: 5567--5613, 2016.

\bibitem{raghavachari1989ccsdt}
  Raghavachari, K.; Trucks, G.~W.; Pople, J.~A.; Head-Gordon, M. A fifth-order perturbation comparison of
  electron correlation theories. \textit{Chemical Physics Letters}, 157: 479--483, 1989.

\bibitem{schwilk2017pnolccsd}
  Schwilk, M.; Ma, Q.; Köppl, C.; Werner, H.-J. Scalable electron correlation methods. 3. Efficient and
  accurate parallel local coupled cluster with pair natural orbitals (\mbox{PNO-LCCSD}). \textit{Journal of
  Chemical Theory and Computation}, 13: 3650--3675, 2017.

\bibitem{ma2017pnof12}
  Ma, Q.; Schwilk, M.; Köppl, C.; Werner, H.-J. Scalable electron correlation methods. 4. Parallel explicitly
  correlated local coupled cluster with pair natural orbitals (\mbox{PNO-LCCSD-F12}). \textit{Journal of Chemical
  Theory and Computation}, 13: 4871--4896, 2017.

\bibitem{werner2018pno}
  Ma, Q.; Werner, H.-J. Scalable electron correlation methods. 5. Parallel perturbative triples correction for
  explicitly correlated local coupled cluster with pair natural orbitals. \textit{Journal of Chemical Theory
  and Computation}, 14: 198--215, 2018.

\bibitem{nagy2019lno}
  Nagy, P.~R.; Kállay, M. Approaching the basis set limit of CCSD(T) energies for large molecules with local
  natural orbital coupled-cluster methods. \textit{Journal of Chemical Theory and Computation}, 15:
  5275--5298, 2019.

\bibitem{kohn1965dft}
  Kohn, W.; Sham, L.~J. Self-consistent equations including exchange and correlation effects. \textit{Physical
  Review}, 140: A1133--A1138, 1965.

\bibitem{goerigk2017gmtkn55}
  Goerigk, L.; Hansen, A.; Bauer, C.; Ehrlich, S.; Najibi, A.; Grimme, S. A look at the density functional
  theory zoo with the advanced GMTKN55 database for general main group thermochemistry, kinetics and
  noncovalent interactions. \textit{Physical Chemistry Chemical Physics}, 19: 32184--32215, 2017.

\bibitem{mardirossian2017thirty}
  Mardirossian, N.; Head-Gordon, M. Thirty years of density functional theory in computational chemistry: an
  overview and extensive assessment of 200 density functionals. \textit{Molecular Physics}, 115: 2315--2372,
  2017.

\bibitem{sure2015s30l}
  Sure, R.; Grimme, S. Comprehensive benchmark of association (free) energies of realistic host--guest
  complexes. \textit{Journal of Chemical Theory and Computation}, 11: 3785--3801, 2015.

\bibitem{gray2024size}
  Gray, M.; Herbert, J.~M. Density functional theory for van der Waals complexes: Size matters. In
  \textit{Annual Reports in Computational Chemistry}, volume~20, pages 1--61. Elsevier, 2024.

\bibitem{deringer2019mlip}
  Deringer, V.~L.; Caro, M.~A.; Csányi, G. Machine learning interatomic potentials as emerging tools for
  materials science. \textit{Advanced Materials}, 31: 1902765, 2019.

\bibitem{behler2007hdnnp}
  Behler, J.; Parrinello, M. Generalized neural-network representation of high-dimensional potential-energy
  surfaces. \textit{Physical Review Letters}, 98: 146401, 2007.

\bibitem{bartok2010gap}
  Bartók, A.~P.; Payne, M.~C.; Kondor, R.; Csányi, G. Gaussian approximation potentials: The accuracy of
  quantum mechanics, without the electrons. \textit{Physical Review Letters}, 104: 136403, 2010.

\bibitem{schutt2018schnet}
  Schütt, K.~T.; Sauceda, H.~E.; Kindermans, P.-J.; Tkatchenko, A.; Müller, K.-R. SchNet---A deep learning
  architecture for molecules and materials. \textit{Journal of Chemical Physics}, 148: 241722, 2018.

\bibitem{batzner2022nequip}
  Batzner, S.; Musaelian, A.; Sun, L.; Geiger, M.; Mailoa, J.~P.; Kornbluth, M.; Molinari, N.; Smidt, T.~E.;
  Kozinsky, B. E(3)-equivariant graph neural networks for data-efficient and accurate interatomic potentials.
  \textit{Nature Communications}, 13: 2453, 2022.

\bibitem{batatia2022mace}
  Batatia, I.; Kovács, D.~P.; Simm, G. N.~C.; Ortner, C.; Csányi, G. MACE: Higher order equivariant message
  passing neural networks for fast and accurate force fields. In \textit{Advances in Neural Information
  Processing Systems}, volume~35, pages 11423--11436, 2022.

\bibitem{behler2021fourgen}
  Behler, J. Four generations of high-dimensional neural network potentials. \textit{Chemical Reviews}, 121:
  10037--10072, 2021.

\bibitem{unke2021review}
  Unke, O.~T.; Chmiela, S.; Sauceda, H.~E.; Gastegger, M.; Poltavsky, I.; Schütt, K.~T.; Tkatchenko, A.;
  Müller, K.-R. Machine learning force fields. \textit{Chemical Reviews}, 121: 10142--10186, 2021.

\bibitem{smith2017ani}
  Smith, J.~S.; Isayev, O.; Roitberg, A.~E. \mbox{ANI-1}: an extensible neural network potential with DFT
  accuracy at force field computational cost. \textit{Chemical Science}, 8: 3192--3203, 2017.

\bibitem{kovacs2025maceoff}
  Kovács, D.~P.; Moore, J.~H.; Browning, N.~J.; Batatia, I.; Horton, J.~T.; Pu, Y.; Kapil, V.; Witt, W.~C.;
  Magdău, I.-B.; Cole, D.~J.; Csányi, G. \mbox{MACE-OFF}: Short-range transferable machine learning force
  fields for organic molecules. \textit{Journal of the American Chemical Society}, 147 (21): 17598--17611,
  2025.

\bibitem{anstine2025aimnet2}
  Anstine, D.~M.; Zubatyuk, R.; Isayev, O. AIMNet2: A neural network potential to meet your neutral, charged,
  organic, and elemental-organic needs. \textit{Chemical Science}, 16: 10228--10244, 2025.

\bibitem{levine2025omol25}
  Levine, D.~S.; Shuaibi, M.; Spotte-Smith, E. W. C.; Taylor, M. G.; Hasyim, M. R.; Michel, K.; Batatia, I.;
  Csányi, G.; Dzamba, M.; Eastman, P.; Frey, N. C.; Fu, X.; Gharakhanyan, V.; Krishnapriyan, A. S.; Rackers,
  J. A.; Raja, S.; Rizvi, A.; Rosen, A. S.; Ulissi, Z.; Vargas, S.; Zitnick, C. L.; Blau, S. M.; Wood, B. M.
  The Open Molecules 2025 (OMol25) dataset, evaluations, and models, 2025. arXiv:2505.08762.

\bibitem{uma2025}
  Wood, B.~M.; Dzamba, M.; Fu, X.; Gao, M.; Shuaibi, M.; Barroso-Luque, L.; Abdelmaqsoud, K.; Gharakhanyan,
  V.; Kitchin, J.~R.; Levine, D.~S.; Michel, K.; Sriram, A.; Cohen, T.; Das, A.; Sahoo, S.~J.; Rizvi, A.;
  Ulissi, Z.~W.; Zitnick, C.~L. UMA: A family of universal models for atoms. In \textit{Advances in Neural
  Information Processing Systems}, 38: 129391--129427, 2025.

\bibitem{smith2019ani1ccx}
  Smith, J.~S.; Nebgen, B.~T.; Zubatyuk, R.; Lubbers, N.; Devereux, C.; Barros, K.; Tretiak, S.; Isayev, O.;
  Roitberg, A.~E. Approaching coupled cluster accuracy with a general-purpose neural network potential through
  transfer learning. \textit{Nature Communications}, 10: 2903, 2019.

\bibitem{benali2025qmc}
  Benali, A.; Plé, T.; Adjoua, O.; Agarawal, V.; Applencourt, T.; Blazhynska, M.; Clay III, R.; Gasperich, K.;
  Hossain, K.; Kim, J.; Knight, C.; Krogel, J. T.; Maday, Y.; Maria, M.; Montes, M.; Luo, Y.; Posenitskiy, E.;
  Villot, C.; Vishwanath, V.; Lagardère, L.; Piquemal, J.-P. Pushing the accuracy limit of foundation neural
  network models with quantum Monte Carlo forces and path integrals, 2025. arXiv:2504.07948.

\bibitem{babin2013mbpol}
  Babin, V.; Leforestier, C.; Paesani, F. Development of a ``first principles'' water potential with flexible
  monomers: Dimer potential energy surface, VRT spectrum, and second virial coefficient. \textit{Journal of
  Chemical Theory and Computation}, 9: 5395--5403, 2013.

\bibitem{daru2022ccmd}
  Daru, J.; Forbert, H.; Behler, J.; Marx, D. Coupled cluster molecular dynamics of condensed phase systems
  enabled by machine learning potentials: Liquid water benchmark. \textit{Physical Review Letters}, 129:
  226001, 2022.

\bibitem{liu2026dpcc}
  Liu, J.; Zhou, X.; Chen, J.; He, X. Coupled-cluster theory for water empowered by quantum fragmentation and
  deep learning. \textit{Journal of Chemical Information and Modeling}, 66 (17): 10754--10769, 2026.

\bibitem{zheng2021aiqm1}
  Zheng, P.; Zubatyuk, R.; Wu, W.; Isayev, O.; Dral, P.~O. Artificial intelligence-enhanced quantum chemical
  method with broad applicability. \textit{Nature Communications}, 12: 7022, 2021.

\bibitem{yu2022qaqua}
  Yu, Q.; Qu, C.; Houston, P.~L.; Conte, R.; Nandi, A.; Bowman, J.~M. \mbox{q-AQUA}: A many-body CCSD(T) water
  potential, including four-body interactions, demonstrates the quantum nature of water from clusters to the
  liquid phase. \textit{Journal of Physical Chemistry Letters}, 13: 5068--5074, 2022.

\bibitem{chen2023water}
  Chen, M.~S.; Lee, J.; Ye, H.-Z.; Berkelbach, T.~C.; Reichman, D.~R.; Markland, T.~E. Data-efficient machine
  learning potentials from transfer learning of periodic correlated electronic structure methods: Liquid water
  at AFQMC, CCSD, and CCSD(T) accuracy. \textit{Journal of Chemical Theory and Computation}, 19: 4510--4519,
  2023.

\bibitem{oneill2025water}
  O'Neill, N.; Shi, B.~X.; Baldwin, W.~J.; Witt, W.~C.; Csányi, G.; Gale, J.~D.; Michaelides, A.; Schran, C.
  Towards routine condensed phase simulations with delta-learned coupled cluster accuracy: Application to
  liquid water. \textit{Journal of Chemical Theory and Computation}, 21: 11710--11720, 2025.

\bibitem{unke2019physnet}
  Unke, O.~T.; Meuwly, M. PhysNet: A neural network for predicting energies, forces, dipole moments, and
  partial charges. \textit{Journal of Chemical Theory and Computation}, 15: 3678--3693, 2019.

\bibitem{ko2021fourth}
  Ko, T.~W.; Finkler, J.~A.; Goedecker, S.; Behler, J. A fourth-generation high-dimensional neural network
  potential with accurate electrostatics including non-local charge transfer. \textit{Nature Communications},
  12: 398, 2021.

\bibitem{unke2021spookynet}
  Unke, O.~T.; Chmiela, S.; Gastegger, M.; Schütt, K.~T.; Sauceda, H.~E.; Müller, K.-R. SpookyNet: Learning
  force fields with electronic degrees of freedom and nonlocal effects. \textit{Nature Communications}, 12:
  7273, 2021.

\bibitem{kabylda2025so3lr}
  Kabylda, A.; Frank, J.~T.; Suárez-Dou, S.; Khabibrakhmanov, A.; Medrano~Sandonas, L.; Unke, O.~T.; Chmiela,
  S.; Müller, K.-R.; Tkatchenko, A. Molecular simulations with a pretrained neural network and universal
  pairwise force fields. \textit{Journal of the American Chemical Society}, 147 (37): 33723--33734, 2025.

\bibitem{weber2025mpnice}
  Weber, J.~L.; Guha, R. D.; Agarwal, G.; Wei, Y.; Fike, A. A.; Xie, X.; Stevenson, J.; Santra, B.; Friesner,
  R. A.; Leswing, K.; Halls, M. D.; Abel, R.; Jacobson, L. D. Efficient long-range machine learning force
  fields for liquid and materials properties, 2025. arXiv:2505.06462.

\bibitem{batatia2026macepolar}
  Batatia, I.; Baldwin, W.~J.; Kuryla, D.; Hart, J.; Kasoar, E.; Elena, A.~M.; Moore, H.; Gawkowski, M.~J.;
  Shi, B.~X.; Kapil, V.; Kourtis, P.; Magdău, I.-B.; Csányi, G. \mbox{MACE-POLAR-1}: A polarisable electrostatic
  foundation model for molecular chemistry, 2026. arXiv:2602.19411.

\bibitem{thurlemann2023ana2b}
  Thürlemann, M.; Riniker, S. Hybrid classical/machine-learning force fields for the accurate description of
  molecular condensed-phase systems. \textit{Chemical Science}, 14: 12661--12675, 2023.

\bibitem{babin2014mbpol}
  Babin, V.; Medders, G.~R.; Paesani, F. Development of a ``first principles'' water potential with flexible
  monomers. II: Trimer potential energy surface, third virial coefficient, and small clusters. \textit{Journal
  of Chemical Theory and Computation}, 10: 1599--1607, 2014.

\bibitem{medders2014mbpol}
  Medders, G.~R.; Babin, V.; Paesani, F. Development of a ``first-principles'' water potential with flexible
  monomers. III. Liquid phase properties. \textit{Journal of Chemical Theory and Computation}, 10: 2906--2910,
  2014.

\bibitem{riera2020mbnrg}
  Riera, M.; Yeh, E.~P.; Paesani, F. Data-driven many-body models for molecular fluids:
  CO\textsubscript{2}/H\textsubscript{2}O mixtures as a case study. \textit{Journal of Chemical Theory and
  Computation}, 16: 2246--2257, 2020.

\bibitem{ple2023fennix}
  Plé, T.; Lagardère, L.; Piquemal, J.-P. Force-field-enhanced neural network interactions: from local
  equivariant embedding to atom-in-molecule properties and long-range effects. \textit{Chemical Science}, 14:
  12554--12569, 2023.

\bibitem{donchev2021des370k}
  Donchev, A.~G.; Taube, A.~G.; Decolvenaere, E.; Hargus, C.; McGibbon, R.~T.; Law, K.-H.; Gregersen, B.~A.;
  Li, J.-L.; Palmo, K.; Siva, K.; Bergdorf, M.; Klepeis, J.~L.; Shaw, D.~E. Quantum chemical benchmark
  databases of gold-standard dimer interaction energies. \textit{Scientific Data}, 8: 55, 2021.

\bibitem{mcgibbon2017snsmp2}
  McGibbon, R.~T.; Taube, A.~G.; Donchev, A.~G.; Siva, K.; Hernández, F.; Hargus, C.; Law, K.-H.; Klepeis,
  J.~L.; Shaw, D.~E. Improving the accuracy of Møller--Plesset perturbation theory with neural networks.
  \textit{Journal of Chemical Physics}, 147: 161725, 2017.

\bibitem{puleva2025quid}
  Puleva, M.; Medrano Sandonas, L.; Lőrincz, B. D.; Charry, J.; Rogers, D. M.; Nagy, P. R.; Tkatchenko, A.
  Extending quantum-mechanical benchmark accuracy to biological ligand-pocket interactions. \textit{Nature
  Communications}, 16: 8583, 2025.

\bibitem{moller1934mp2}
  Møller, C.; Plesset, M.~S. Note on an approximation treatment for many-electron systems. \textit{Physical
  Review}, 46: 618--622, 1934.

\bibitem{donchev2026desxff}
  Donchev, A. G.; Decolvenaere, E.; Bergdorf, M.; Guo, X.; Kormos, R. C.; Law, K.-H.; Nadgir, A.; Osipov, A.;
  Taube, A. G.; Klepeis, J. L.; Eastwood, M. P.; Shaw, D. E. Highly accurate first-principles models of
  molecular interactions, 2026. arXiv:2611.41399.

\bibitem{honda2008cln025}
  Honda, S.; Akiba, T.; Kato, Y. S.; Sawada, Y.; Sekijima, M.; Ishimura, M.; Ooishi, A.; Watanabe, H.;
  Odahara, T.; Harata, K. Crystal structure of a ten-amino acid protein. \textit{Journal of the American
  Chemical Society}, 130: 15327--15331, 2008.

\bibitem{satorras2021egnn}
  Satorras, V. G.; Hoogeboom, E.; Welling, M. E(n) equivariant graph neural networks. In \textit{Proceedings
  of the 38th International Conference on Machine Learning (ICML 2021)}, PMLR 139: 9323--9332, 2021.
  arXiv:2102.09844.

\bibitem{grimme2004dispersion}
  Grimme, S. Accurate description of van der Waals complexes by density functional theory including empirical
  corrections. \textit{Journal of Computational Chemistry}, 25 (12): 1463--1473, 2004.

\bibitem{tkatchenko2012mbd}
  Tkatchenko, A.; DiStasio, Jr., R.~A.; Car, R.; Scheffler, M. Accurate and efficient method for many-body van
  der Waals interactions. \textit{Physical Review Letters}, 108: 236402, 2012.

\bibitem{donchev2006mbd}
  Donchev, A.~G. Many-body effects of dispersion interaction. \textit{Journal of Chemical Physics}, 125:
  074713, 2006.

\bibitem{lamoureux2003drude}
  Lamoureux, G.; Roux, B. Modeling induced polarization with classical Drude oscillators: Theory and molecular
  dynamics simulation algorithm. \textit{Journal of Chemical Physics}, 119: 3025--3039, 2003.

\bibitem{anderson1965acceleration}
  Anderson, D.~G. Iterative procedures for nonlinear integral equations. \textit{Journal of the ACM}, 12:
  547--560, 1965.

\bibitem{donchev2005qmpff}
  Donchev, A.~G.; Ozrin, V.~D.; Subbotin, M.~V.; Tarasov, O.~V.; Tarasov, V.~I. A quantum mechanical
  polarizable force field for biomolecular interactions. \textit{Proceedings of the National Academy of
  Sciences}, 102: 7829--7834, 2005.

\bibitem{predescu2020useries}
  Predescu, C.; Lerer, A.~K.; Lippert, R.~A.; Towles, B.; Grossman, J.~P.; Dirks, R.~M.; Shaw, D.~E. The
  \textit{u}-series: A separable decomposition for electrostatics computation with improved accuracy.
  \textit{Journal of Chemical Physics}, 152: 084113, 2020.

\bibitem{hankins1970mbe}
  Hankins, D.; Moskowitz, J.~W.; Stillinger, F.~H. Water molecule interactions. \textit{Journal of Chemical
  Physics}, 53: 4544--4554, 1970.

\bibitem{mardirossian2017wb97mv}
  Mardirossian, N.; Head-Gordon, M. \mbox{$\omega$B97M-V}: A combinatorially optimized, range-separated hybrid,
  meta-GGA density functional with VV10 nonlocal correlation. \textit{Journal of Chemical Physics}, 144:
  214110, 2016.

\bibitem{weigend2005def2}
  Weigend, F.; Ahlrichs, R. Balanced basis sets of split valence, triple zeta valence and quadruple zeta
  valence quality for H to Rn: Design and assessment of accuracy. \textit{Physical Chemistry Chemical
  Physics}, 7: 3297--3305, 2005.

\bibitem{rappoport2010property}
  Rappoport, D.; Furche, F. Property-optimized Gaussian basis sets for molecular response calculations.
  \textit{Journal of Chemical Physics}, 133: 134105, 2010.

\bibitem{peterson2008f12}
  Peterson, K. A.; Adler, T. B.; Werner, H.-J. Systematically convergent basis sets for explicitly correlated
  wavefunctions: The atoms H, He, B-Ne, and Al-Ar. \textit{Journal of Chemical Physics}, 128: 084102, 2008.

\bibitem{sylvetsky2017augf12}
  Sylvetsky, N.; Kesharwani, M. K.; Martin, J. M. L. The \mbox{aug-cc-pVnZ-F12} basis set family: Correlation
  consistent basis sets for explicitly correlated benchmark calculations on anions and noncovalent complexes.
  \textit{Journal of Chemical Physics}, 147: 134106, 2017.

\bibitem{adler2007f12}
  Adler, T.~B.; Knizia, G.; Werner, H.-J. A simple and efficient \mbox{CCSD(T)-F12} approximation.
  \textit{Journal of Chemical Physics}, 127: 221106, 2007.

\bibitem{werner2020molpro}
  Werner, H.-J.; Knowles, P. J.; Manby, F. R.; Black, J. A.; Doll, K.; Heßelmann, A.; Kats, D.; Köhn, A.;
  Korona, T.; Kreplin, D. A.; Ma, Q.; Miller III, T. F.; Mitrushchenkov, A.; Peterson, K. A.; Polyak, I.;
  Rauhut, G.; Sibaev, M. The Molpro quantum chemistry package. \textit{Journal of Chemical Physics}, 152:
  144107, 2020.

\bibitem{dunning1989ccpvdz}
  Dunning, Jr., T.~H. Gaussian basis sets for use in correlated molecular calculations. I. The atoms boron
  through neon and hydrogen. \textit{Journal of Chemical Physics}, 90: 1007--1023, 1989.

\bibitem{kendall1992aug}
  Kendall, R.~A.; Dunning, Jr., T.~H.; Harrison, R.~J. Electron affinities of the first-row atoms revisited.
  Systematic basis sets and wave functions. \textit{Journal of Chemical Physics}, 96: 6796--6806, 1992.

\bibitem{gonthier2019threebody}
  Gonthier, J. F.; Head-Gordon, M. Assessing electronic structure methods for long-range three-body dispersion
  interactions: analysis and calculations on well-separated metal atom trimers. \textit{Journal of Chemical
  Theory and Computation}, 15: 4351--4361, 2019.

\bibitem{axilrod1943triple}
  Axilrod, B.~M.; Teller, E. Interaction of the van der Waals type between three atoms. \textit{Journal of
  Chemical Physics}, 11: 299--300, 1943.

\bibitem{muto1943}
  Muto, Y. Force between nonpolar molecules. \textit{Nippon Sugaku-Buturigakkwaishi}, 17: 629--631, 1943.

\bibitem{huang2015mp2atm}
  Huang, Y.; Beran, G.~J.~O. Reliable prediction of three-body intermolecular interactions using
  dispersion-corrected second-order Møller--Plesset perturbation theory. \textit{Journal of Chemical Physics},
  143: 044113, 2015.

\bibitem{rezac2015threebody}
  Řezáč, J.; Huang, Y.; Hobza, P.; Beran, G.~J.~O. Benchmark calculations of three-body intermolecular
  interactions and the performance of low-cost electronic structure methods. \textit{Journal of Chemical
  Theory and Computation}, 11: 3065--3079, 2015.

\bibitem{boys1970counterpoise}
  Boys, S.~F.; Bernardi, F. The calculation of small molecular interactions by the differences of separate
  total energies. Some procedures with reduced errors. \textit{Molecular Physics}, 19: 553--566, 1970.

\bibitem{gray2022cp}
  Gray, M.; Bowling, P.~E.; Herbert, J.~M. Systematic evaluation of counterpoise correction in density
  functional theory. \textit{Journal of Chemical Theory and Computation}, 18: 6742--6756, 2022.

\bibitem{marianski2016glcmal}
  Marianski, M.; Supady, A.; Ingram, T.; Schneider, M.; Baldauf, C. Assessing the accuracy of across-the-scale
  methods for predicting carbohydrate conformational energies for the examples of glucose and
  $\alpha$-maltose. \textit{Journal of Chemical Theory and Computation}, 12: 6157--6168, 2016.

\bibitem{rai2022torsionnet}
  Rai, B. K.; Sresht, V.; Yang, Q.; Unwalla, R.; Tu, M.; Mathiowetz, A. M.; Bakken, G. A. TorsionNet: A deep
  neural network to rapidly predict small-molecule torsional energy profiles with the accuracy of quantum
  mechanics. \textit{Journal of Chemical Information and Modeling}, 62: 785--800, 2022.

\bibitem{so3lr2026tauri}
  Kabylda, A.; Brünig, F.~N.; Gallegos, M.; Frank, J.~T.; Moerman, E.; Unke, O.~T.; Chmiela, S.; Müller,
  K.-R.; Tkatchenko, A. SO3LR Tauri: Generally applicable force fields for reactive (bio)molecular simulations
  covering the periodic table, 2026, arXiv:2611.06237.

\bibitem{kasoar2026mlpeg}
  Kasoar, E.; Hart, J.; Batatia, I.; Csányi, G.; Elena, A.~M. \mbox{ML-PEG}: ML Performance and Extrapolation Guide,
  non-covalent interactions, 2026. URL
  \url{https://ml-peg.stfc.ac.uk/category/non-covalent-interactions}. Accessed December 1, 2026.

\bibitem{yue2021shortrange}
  Yue, S.; Muniz, M.~C.; Calegari~Andrade, M.~F.; Zhang, L.; Car, R.; Panagiotopoulos, A.~Z. When do
  short-range atomistic machine-learning models fall short? \textit{Journal of Chemical Physics}, 154: 034111,
  2021.

\bibitem{wang2015fep}
  Wang, L.; Wu, Y.; Deng, Y.; Kim, B.; Pierce, L.; Krilov, G.; Lupyan, D.; Robinson, S.; Dahlgren, M. K.;
  Greenwood, J.; Romero, D. L.; Masse, C.; Knight, J. L.; Steinbrecher, T.; Beuming, T.; Damm, W.; Harder, E.;
  Sherman, W.; Brewer, M.; Wester, R.; Murcko, M.; Frye, L.; Farid, R.; Lin, T.; Mobley, D. L.; Jorgensen, W.
  L.; Berne, B. J.; Friesner, R. A.; Abel, R. Accurate and reliable prediction of relative ligand binding
  potency in prospective drug discovery by way of a modern free-energy calculation protocol and force field.
  \textit{Journal of the American Chemical Society}, 137: 2695--2703, 2015.

\bibitem{schindler2020merck}
  Schindler, C. E.~M.; Baumann, H.; Blum, A.; Böse, D.; Buchstaller, H.-P.; Burgdorf, L.; Cappel, D.; Chekler,
  E.; Czodrowski, P.; Dorsch, D.; Eguida, M. K. I.; Follows, B.; Fuchß, T.; Grädler, U.; Gunera, J.; Johnson,
  T.; Jorand Lebrun, C.; Karra, S.; Klein, M.; Knehans, T.; Koetzner, L.; Krier, M.; Leiendecker, M.;
  Leuthner, B.; Li, L.; Mochalkin, I.; Musil, D.; Neagu, C.; Rippmann, F.; Schiemann, K.; Schulz, R.;
  Steinbrecher, T.; Tanzer, E.-M.; Unzue Lopez, A.; Viacava Follis, A.; Wegener, A.; Kuhn, D. Large-scale
  assessment of binding free energy calculations in active drug discovery projects. \textit{Journal of
  Chemical Information and Modeling}, 60: 5457--5474, 2020.

\bibitem{riplinger2013dlpno}
  Riplinger, C.; Neese, F. An efficient and near linear scaling pair natural orbital based local coupled
  cluster method. \textit{Journal of Chemical Physics}, 138: 034106, 2013.

\bibitem{riplinger2013triples}
  Riplinger, C.; Sandhoefer, B.; Hansen, A.; Neese, F. Natural triple excitations in local coupled cluster
  calculations with pair natural orbitals. \textit{Journal of Chemical Physics}, 139: 134101, 2013.

\bibitem{kriz2020plf547pla15}
  Kříž, K.; Řezáč, J. Benchmarking of semiempirical quantum-mechanical methods on systems relevant to
  computer-aided drug design. \textit{Journal of Chemical Information and Modeling}, 60: 1453--1460, 2020.

\bibitem{abascal2005tip4p2005}
  Abascal, J. L.~F.; Vega, C. A general purpose model for the condensed phases of water: TIP4P/2005.
  \textit{Journal of Chemical Physics}, 123: 234505, 2005.

\bibitem{wagner2002iapws}
  Wagner, W.; Pruß, A. The IAPWS formulation 1995 for the thermodynamic properties of ordinary water substance
  for general and scientific use. \textit{Journal of Physical and Chemical Reference Data}, 31: 387--535,
  2002.

\bibitem{speedy1987supercooled}
  Speedy, R.~J. Thermodynamic properties of supercooled water at 1 atm. \textit{Journal of Physical Chemistry},
  91: 3354--3358, 1987.

\bibitem{ceriotti2016nqe}
  Ceriotti, M.; Fang, W.; Kusalik, P.~G.; McKenzie, R.~H.; Michaelides, A.; Morales, M.~A.; Markland, T.~E.
  Nuclear quantum effects in water and aqueous systems: Experiment, theory, and current challenges.
  \textit{Chemical Reviews}, 116: 7529--7550, 2016.

\bibitem{markland2018nqe}
  Markland, T.~E.; Ceriotti, M. Nuclear quantum effects enter the mainstream. \textit{Nature Reviews
  Chemistry}, 2: 0109, 2018.

\bibitem{cheng2019water}
  Cheng, B.; Engel, E.~A.; Behler, J.; Dellago, C.; Ceriotti, M. Ab initio thermodynamics of liquid and solid
  water. \textit{Proceedings of the National Academy of Sciences}, 116: 1110--1115, 2019.

\bibitem{soper2013rdf}
  Soper, A.~K. The radial distribution functions of water as derived from radiation total scattering
  experiments: Is there anything we can say for sure? \textit{ISRN Physical Chemistry}, 2013: 279463, 2013.

\bibitem{mobley2014freesolv}
  Mobley, D.~L.; Guthrie, J.~P. FreeSolv: a database of experimental and calculated hydration free energies,
  with input files. \textit{Journal of Computer-Aided Molecular Design}, 28 (7): 711--720, 2014.

\bibitem{ple2026timings}
  Plé, T.; Adjoua, O.; El~Khoury, L.; Alferkh, L.; Jing, Z.; Villot, C.; Benali, A.; Posenitskiy, E.;
  Lagardère, L.; Piquemal, J.-P. A foundation model for accurate atomistic simulations in drug design.
  ChemRxiv, 2026. Version 6, November 24, 2026.

\bibitem{moore2026lambdamace}
  Moore, J.~H.; Mortenson, P.; Branduardi, D.; Buslaev, P.; Antoran, J.; Midgley, L.; Browning, N.~J.; Csányi,
  G. Computing hydration free energies and crystalline solubility of drug-like molecules with MACE, 2026.
  arXiv:2611.33408.

\bibitem{wang2004gaff}
  Wang, J.; Wolf, R.~M.; Caldwell, J.~W.; Kollman, P.~A.; Case, D.~A. Development and testing of a general
  Amber force field. \textit{Journal of Computational Chemistry}, 25: 1157--1174, 2004.

\bibitem{duarte2017freesolv}
  Duarte Ramos Matos, G.; Kyu, D.~Y.; Loeffler, H.~H.; Chodera, J.~D.; Shirts, M.~R.; Mobley, D.~L. Approaches
  for calculating solvation free energies and enthalpies demonstrated with an update of the FreeSolv database.
  \textit{Journal of Chemical \& Engineering Data}, 62 (5): 1559--1569, 2017.

\bibitem{nevolianis2023dissolve}
  Nevolianis, T.; Baumann, M.; Viswanathan, N.; Kopp, W.~A.; Leonhard, K. DISSOLVE: Database of ionic solutes'
  solvation free energies. \textit{Fluid Phase Equilibria}, 571: 113801, 2023.

\bibitem{manallack2007pka}
  Manallack, D.~T. The pKa distribution of drugs: Application to drug discovery. \textit{Perspectives in
  Medicinal Chemistry}, 1: 25--38, 2007.

\bibitem{shi2020hydration}
  Shi, Y.; Beck, T.~L. Absolute ion hydration free energy scale and the surface potential of water via quantum
  simulation. \textit{Proceedings of the National Academy of Sciences}, 117 (48): 30151--30158, 2020.

\bibitem{davis2012cln025}
  Davis, C. M.; Xiao, S.; Raleigh, D. P.; Dyer, R. B. Raising the speed limit for $\beta$-hairpin formation.
  \textit{Journal of the American Chemical Society}, 134: 14476--14482, 2012.

\bibitem{satoh2006chignolin}
  Satoh, D.; Shimizu, K.; Nakamura, S.; Terada, T. Folding free-energy landscape of a 10-residue mini-protein,
  chignolin. \textit{FEBS Letters}, 580: 3422--3426, 2006.

\bibitem{kuhrova2012chignolin}
  Kührová, P.; De Simone, A.; Otyepka, M.; Best, R. B. Force-field dependence of chignolin folding and
  misfolding: Comparison with experiment and redesign. \textit{Biophysical Journal}, 102: 1897--1906, 2012.

\bibitem{predescu2020midtown}
  Predescu, C.; Bergdorf, M.; Shaw, D. E. Midtown splines: an optimal charge assignment for electrostatics
  calculations. \textit{Journal of Chemical Physics}, 153: 224117, 2020.

\bibitem{eastman2026timings}
  Eastman, P.; Pretti, E.; Markland, T.~E. Accuracy and efficiency benchmarks of pretrained machine learning
  potentials for molecular simulations. \textit{Journal of Chemical Theory and Computation}, 22: 6108--6117,
  2026; Table 4.

\bibitem{fairchem2026nitro}
  FAIR Chemistry developers. Add UMA Nitro: Fast single-GPU inference for \mbox{UMA-S} 1.2.1. fairchem pull request
  2245, 2026. URL \url{https://github.com/facebookresearch/fairchem/pull/2245}. Merged October 22, 2026;
  benchmark table accessed November 9, 2026.

\bibitem{fairchem2026omol}
  FAIR Chemistry developers. OMol benchmark: Force accuracy and ASE NVE runtime. facebookresearch/fairchem,
  benchmarks/omol, 2026. URL \url{https://github.com/facebookresearch/fairchem/tree/36b17c6/benchmarks/omol}.
  Commit 36b17c6, November 8, 2026; timings digitized from the released figure.

\bibitem{fastmace2026timings}
  Zwingel, F. FastMACE: Optimized \mbox{MACE-OFF} and \mbox{MACE-POLAR-1} timings. FastMACE v1.0.0 repository,
  2026. URL \url{https://github.com/FZWINGEL-UBT/FastMACE/tree/43a9899}. Commit 43a9899; A100 result sets
  dated November 8--9, 2026.

\bibitem{symmetrix2026timings}
  Fu, L.; Feng, Z.; Li, Y.; Du, H.; He, X.; Wu, J.; Bao, K.; Zhang, Y.; Deng, Z.; Lu, Z.; Zhu, B. Train for
  accuracy, execute at scale: Architecture-preserving inference for equivariant atomistic foundation models,
  2026. arXiv:2610.01036v1.

\bibitem{symmetrix2026prerelease}
  \mbox{Symmetrix-XL} developers. \mbox{Symmetrix-XL}: Molecular water timing. \mbox{Symmetrix-XL} repository,
  v0.2.0-prepare branch, 2026. URL \url{https://github.com/bonan-group/symmetrix-xl/tree/8fea813}. Commit
  8fea813, November 8, 2026; pre-release RTX 5090 model-call timings.

\bibitem{shaw2021anton3}
  Shaw, D.~E.; Adams, P. J.; Azaria, A.; Bank, J. A.; Batson, B.; Bell, A.; Bergdorf, M.; Bhatt, J.; Butts, J.
  A.; Correia, T.; Dirks, R. M.; Dror, R. O.; Eastwood, M. P.; Edwards, B.; Even, A.; Feldmann, P.; Fenn, M.;
  Fenton, C. H.; Forte, A.; Gagliardo, J.; Gill, G.; Gorlatova, M.; Greskamp, B.; Grossman, J. P.;
  Gullingsrud, J.; Harper, A.; Hasenplaugh, W.; Heily, M.; Heshmat, B. C.; Hunt, J.; Ierardi, D. J.;
  Iserovich, L.; Jackson, B. L.; Johnson, N. P.; Kirk, M. M.; Klepeis, J. L.; Kuskin, J. S.; Mackenzie, K. M.;
  Mader, R. J.; McGowen, R.; McLaughlin, A.; Moraes, M. A.; Nasr, M. H.; Nociolo, L. J.; O'Donnell, L.;
  Parker, A.; Peticolas, J. L.; Pocina, G.; Predescu, C.; Quan, T.; Salmon, J. K.; Schwink, C.; Shim, K. S.;
  Siddique, N.; Spengler, J.; Szalay, T.; Tabladillo, R.; Tartler, R.; Taube, A. G.; Theobald, M.; Towles, B.;
  Vick, W.; Wang, S. C.; Wazlowski, M.; Weingarten, M. J.; Williams, J. M.; Yuh, K. A. Anton 3: Twenty
  microseconds of molecular dynamics simulation before lunch. In \textit{Proceedings of the International
  Conference for High Performance Computing, Networking, Storage and Analysis (SC'21)}, pages 1--11. ACM,
  2021.

\bibitem{leontyev2011ecc}
  Leontyev, I.; Stuchebrukhov, A. Accounting for electronic polarization in non-polarizable force fields.
  \textit{Physical Chemistry Chemical Physics}, 13: 2613--2626, 2011.

\bibitem{schutz2001dielectric}
  Schutz, C.~N.; Warshel, A. What are the dielectric ``constants'' of proteins and how to validate
  electrostatic models? \textit{Proteins: Structure, Function, and Bioinformatics}, 44: 400--417, 2001.

\bibitem{alhamdani2021puzzle}
  Al-Hamdani, Y.~S.; Nagy, P.~R.; Zen, A.; Barton, D.; Kállay, M.; Brandenburg, J.~G.; Tkatchenko, A.
  Interactions between large molecules pose a puzzle for reference quantum mechanical methods. \textit{Nature
  Communications}, 12: 3927, 2021.

\bibitem{wang2024ai2bmd}
  Wang, T.; He, X.; Li, M.; Li, Y.; Bi, R.; Wang, Y.; Cheng, C.; Shen, X.; Meng, J.; Zhang, H.; Liu, H.; Wang,
  Z.; Li, S.; Shao, B.; Liu, T.-Y. Ab initio characterization of protein molecular dynamics with AI2BMD.
  \textit{Nature}, 635: 1019--1027, 2024.

\bibitem{ponder2010amoeba}
  Ponder, J.~W.; Wu, C.; Ren, P.; Pande, V.~S.; Chodera, J.~D.; Schnieders, M.~J.; Haque, I.; Mobley, D.~L.;
  Lambrecht, D.~S.; DiStasio~Jr., R.~A.; Head-Gordon, M.; Clark, G.~N.~I.; Johnson, M.~E.; Head-Gordon, T.
  Current status of the AMOEBA polarizable force field. \textit{Journal of Physical Chemistry B}, 114:
  2549--2564, 2010.

\bibitem{honda2004chignolin}
  Honda, S.; Yamasaki, K.; Sawada, Y.; Morii, H. 10 residue folded peptide designed by segment statistics.
  \textit{Structure}, 12: 1507--1518, 2004.

\bibitem{loshchilov2019adamw}
  Loshchilov, I.; Hutter, F. Decoupled weight decay regularization. In \textit{International Conference on
  Learning Representations}, 2019.

\bibitem{defazio2024schedulefree}
  Defazio, A.; Yang, X.~A.; Mehta, H.; Mishchenko, K.; Khaled, A.; Cutkosky, A. The road less scheduled. In
  \textit{Advances in Neural Information Processing Systems}, 37: 9974--10007, 2024.

\bibitem{nayal2026benchmark}
  Nayal, K.~S.; Cho, I.; Isayev, O. Critical benchmarking of machine-learned interatomic potentials for
  intermolecular and noncovalent interactions. \textit{Machine Learning: Science and Technology}, 7:
  055033, 2026.

\bibitem{rhodes2025orbv3}
  Rhodes, B.; Vandenhaute, S.; Šimkus, V.; Gin, J.; Godwin, J.; Duignan, T.; Neumann, M. \mbox{Orb-v3}: atomistic
  simulation at scale, 2025. arXiv:2504.06231.

\bibitem{farr2026aceff}
  Farr, S.~E.; Doerr, S.; Mirarchi, A.; Moradzadeh, A.; Sabanes Zariquiey, F.; Paliwal, S.; De Fabritiis, G.
  AceFF: A state-of-the-art machine learning potential for small molecules, 2026. arXiv:2601.00581.

\bibitem{chow1995mcbarostat}
  Chow, K.-H.; Ferguson, D. M. Isothermal-isobaric molecular dynamics simulations with Monte Carlo volume
  sampling. \textit{Computer Physics Communications}, 91: 283--289, 1995.

\bibitem{bussi2007langevin}
  Bussi, G.; Parrinello, M. Accurate sampling using Langevin dynamics. \textit{Physical Review E}, 75: 056707,
  2007.

\bibitem{lippert2007integrators}
  Lippert, R. A.; Bowers, K. J.; Dror, R. O.; Eastwood, M. P.; Gregersen, B. A.; Klepeis, J. L.; Kolossváry,
  I.; Shaw, D. E. A common, avoidable source of error in molecular dynamics integrators. \textit{Journal of
  Chemical Physics}, 126: 046101, 2007.

\bibitem{krautler2001mshake}
  Kräutler, V.; van Gunsteren, W. F.; Hünenberger, P. H. A fast SHAKE algorithm to solve distance constraint
  equations for small molecules in molecular dynamics simulations. \textit{Journal of Computational
  Chemistry}, 22: 501--508, 2001.

\end{thebibliography}

\clearpage

\begin{thebibliography}{86}

\bibitem{si:msys}
  D. E. Shaw Research. msys: Molecular system construction, manipulation, and analysis library, 2026. URL
  \url{https://github.com/DEShawResearch/msys}.

\bibitem{si:hendrycks2016gelu}
  Hendrycks, D.; Gimpel, K. Gaussian error linear units (GELUs), 2016. arXiv:1606.08415.

\bibitem{si:lamoureux2003drude}
  Lamoureux, G.; Roux, B. Modeling induced polarization with classical Drude oscillators: Theory and molecular
  dynamics simulation algorithm. \textit{Journal of Chemical Physics}, 119: 3025--3039, 2003.

\bibitem{si:predescu2020useries}
  Predescu, C.; Lerer, A.~K.; Lippert, R.~A.; Towles, B.; Grossman, J.~P.; Dirks, R.~M.; Shaw, D.~E. The
  \textit{u}-series: A separable decomposition for electrostatics computation with improved accuracy.
  \textit{Journal of Chemical Physics}, 152: 084113, 2020.

\bibitem{si:anderson1965acceleration}
  Anderson, D.~G. Iterative procedures for nonlinear integral equations. \textit{Journal of the ACM}, 12:
  547--560, 1965.

\bibitem{si:donchev2005qmpff}
  Donchev, A.~G.; Ozrin, V.~D.; Subbotin, M.~V.; Tarasov, O.~V.; Tarasov, V.~I. A quantum mechanical
  polarizable force field for biomolecular interactions. \textit{Proceedings of the National Academy of
  Sciences}, 102: 7829--7834, 2005.

\bibitem{si:boys1970counterpoise}
  Boys, S.~F.; Bernardi, F. The calculation of small molecular interactions by the differences of separate
  total energies. Some procedures with reduced errors. \textit{Molecular Physics}, 19: 553--566, 1970.

\bibitem{si:wb97mv}
  Mardirossian, N.; Head-Gordon, M. \mbox{$\omega$B97M-V}: A combinatorially optimized, range-separated hybrid,
  meta-GGA density functional with VV10 nonlocal correlation. \textit{Journal of Chemical Physics}, 144:
  214110, 2016.

\bibitem{si:weigend2005}
  Weigend, F.; Ahlrichs, R. Balanced basis sets of split valence, triple zeta valence and quadruple zeta
  valence quality for H to Rn: Design and assessment of accuracy. \textit{Physical Chemistry Chemical
  Physics}, 7: 3297--3305, 2005.

\bibitem{si:rappoport2010}
  Rappoport, D.; Furche, F. Property-optimized Gaussian basis sets for molecular response calculations.
  \textit{Journal of Chemical Physics}, 133: 134105, 2010.

\bibitem{si:orca5}
  Neese, F. Software update: The ORCA program system-Version 5.0. \textit{WIREs Computational Molecular
  Science}, 12: e1606, 2022.

\bibitem{si:vv10}
  Vydrov, O. A.; Van Voorhis, T. Nonlocal van der Waals density functional: The simpler the better.
  \textit{Journal of Chemical Physics}, 133: 244103, 2010.

\bibitem{si:weigend2006}
  Weigend, F. Accurate Coulomb-fitting basis sets for H to Rn. \textit{Physical Chemistry Chemical Physics},
  8: 1057--1065, 2006.

\bibitem{si:rijcosx}
  Neese, F.; Wennmohs, F.; Hansen, A.; Becker, U. Efficient, approximate and parallel Hartree-Fock and hybrid
  DFT calculations. A `chain-of-spheres' algorithm for the Hartree-Fock exchange. \textit{Chemical Physics},
  356: 98--109, 2009.

\bibitem{si:mp2}
  Møller, C.; Plesset, M. S. Note on an approximation treatment for many-electron systems. \textit{Physical
  Review}, 46: 618--622, 1934.

\bibitem{si:werner2003}
  Werner, H.-J.; Manby, F. R.; Knowles, P. J. Fast linear scaling second-order Møller-Plesset perturbation
  theory (MP2) using local and density fitting approximations. \textit{Journal of Chemical Physics}, 118:
  8149--8160, 2003.

\bibitem{si:molpro2020}
  Werner, H.-J.; Knowles, P. J.; Manby, F. R.; Black, J. A.; Doll, K.; Heßelmann, A.; Kats, D.; Köhn, A.;
  Korona, T.; Kreplin, D. A.; Ma, Q.; Miller III, T. F.; Mitrushchenkov, A.; Peterson, K. A.; Polyak, I.;
  Rauhut, G.; Sibaev, M. The Molpro quantum chemistry package. \textit{Journal of Chemical Physics}, 152:
  144107, 2020.

\bibitem{si:dunning1989}
  Dunning, Jr., T. H. Gaussian basis sets for use in correlated molecular calculations. I. The atoms boron
  through neon and hydrogen. \textit{Journal of Chemical Physics}, 90: 1007--1023, 1989.

\bibitem{si:kendall1992}
  Kendall, R. A.; Dunning, Jr., T. H.; Harrison, R. J. Electron affinities of the first-row atoms revisited.
  Systematic basis sets and wave functions. \textit{Journal of Chemical Physics}, 96: 6796--6806, 1992.

\bibitem{si:polly2004}
  Polly, R.; Werner, H.-J.; Manby, F. R.; Knowles, P. J. Fast Hartree-Fock theory using local density fitting
  approximations. \textit{Molecular Physics}, 102: 2311--2321, 2004.

\bibitem{si:prascher2011}
  Prascher, B. P.; Woon, D. E.; Peterson, K. A.; Dunning, Jr., T. H.; Wilson, A. K. Gaussian basis sets for
  use in correlated molecular calculations. VII. Valence, core-valence, and scalar relativistic basis sets for
  Li, Be, Na, and Mg. \textit{Theoretical Chemistry Accounts}, 128: 69--82, 2011.

\bibitem{si:hill2017}
  Hill, J. G.; Peterson, K. A. Gaussian basis sets for use in correlated molecular calculations. XI.
  Pseudopotential-based and all-electron relativistic basis sets for alkali metal (K-Fr) and alkaline earth
  (Ca-Ra) elements. \textit{Journal of Chemical Physics}, 147: 244106, 2017.

\bibitem{si:dunning2001}
  Dunning, Jr., T. H.; Peterson, K. A.; Wilson, A. K. Gaussian basis sets for use in correlated molecular
  calculations. X. The atoms aluminum through argon revisited. \textit{Journal of Chemical Physics}, 114:
  9244--9253, 2001.

\bibitem{si:peterson2010}
  Peterson, K. A.; Yousaf, K. E. Molecular core-valence correlation effects involving the post-d elements
  Ga-Rn: Benchmarks and new pseudopotential-based correlation consistent basis sets. \textit{Journal of
  Chemical Physics}, 133: 174116, 2010.

\bibitem{si:peterson2003}
  Peterson, K. A.; Figgen, D.; Goll, E.; Stoll, H.; Dolg, M. Systematically convergent basis sets with
  relativistic pseudopotentials. II. Small-core pseudopotentials and correlation consistent basis sets for the
  post-d group 16--18 elements. \textit{Journal of Chemical Physics}, 119: 11113--11123, 2003.

\bibitem{si:schwilk2017pnolccsd}
  Schwilk, M.; Ma, Q.; Köppl, C.; Werner, H.-J. Scalable electron correlation methods. 3. Efficient and
  accurate parallel local coupled cluster with pair natural orbitals (\mbox{PNO-LCCSD}). \textit{Journal of
  Chemical Theory and Computation}, 13: 3650--3675, 2017.

\bibitem{si:ma2017pnof12}
  Ma, Q.; Schwilk, M.; Köppl, C.; Werner, H.-J. Scalable electron correlation methods. 4. Parallel explicitly
  correlated local coupled cluster with pair natural orbitals (\mbox{PNO-LCCSD-F12}). \textit{Journal of Chemical
  Theory and Computation}, 13: 4871--4896, 2017.

\bibitem{si:werner2018pno}
  Ma, Q.; Werner, H.-J. Scalable electron correlation methods. 5. Parallel perturbative triples correction for
  explicitly correlated local coupled cluster with pair natural orbitals. \textit{Journal of Chemical Theory
  and Computation}, 14: 198--215, 2018.

\bibitem{si:adler2007f12}
  Adler, T.~B.; Knizia, G.; Werner, H.-J. A simple and efficient \mbox{CCSD(T)-F12} approximation.
  \textit{Journal of Chemical Physics}, 127: 221106, 2007.

\bibitem{si:peterson2008}
  Peterson, K. A.; Adler, T. B.; Werner, H.-J. Systematically convergent basis sets for explicitly correlated
  wavefunctions: The atoms H, He, B-Ne, and Al-Ar. \textit{Journal of Chemical Physics}, 128: 084102, 2008.

\bibitem{si:sylvetsky2017}
  Sylvetsky, N.; Kesharwani, M. K.; Martin, J. M. L. The \mbox{aug-cc-pVnZ-F12} basis set family: Correlation
  consistent basis sets for explicitly correlated benchmark calculations on anions and noncovalent complexes.
  \textit{Journal of Chemical Physics}, 147: 134106, 2017.

\bibitem{si:marchetti2009}
  Marchetti, O.; Werner, H.-J. Accurate calculations of intermolecular interaction energies using explicitly
  correlated coupled cluster wave functions and a dispersion-weighted MP2 method. \textit{Journal of Physical
  Chemistry A}, 113: 11580--11585, 2009.

\bibitem{si:hill2014}
  Hill, J. G.; Peterson, K. A. Correlation consistent basis sets for explicitly correlated wavefunctions:
  Pseudopotential-based basis sets for the post-d main group elements Ga-Rn. \textit{Journal of Chemical
  Physics}, 141: 094106, 2014.

\bibitem{si:hillpeterson2010}
  Hill, J. G.; Peterson, K. A. Correlation consistent basis sets for explicitly correlated wavefunctions:
  Valence and core-valence basis sets for Li, Be, Na, and Mg. \textit{Physical Chemistry Chemical Physics},
  12: 10460--10468, 2010.

\bibitem{si:tenno2004}
  Ten-no, S. Initiation of explicitly correlated Slater-type geminal theory. \textit{Chemical Physics
  Letters}, 398: 56--61, 2004.

\bibitem{si:wang2015}
  Wang, L.; Wu, Y.; Deng, Y.; Kim, B.; Pierce, L.; Krilov, G.; Lupyan, D.; Robinson, S.; Dahlgren, M. K.;
  Greenwood, J.; Romero, D. L.; Masse, C.; Knight, J. L.; Steinbrecher, T.; Beuming, T.; Damm, W.; Harder, E.;
  Sherman, W.; Brewer, M.; Wester, R.; Murcko, M.; Frye, L.; Farid, R.; Lin, T.; Mobley, D. L.; Jorgensen, W.
  L.; Berne, B. J.; Friesner, R. A.; Abel, R. Accurate and reliable prediction of relative ligand binding
  potency in prospective drug discovery by way of a modern free-energy calculation protocol and force field.
  \textit{Journal of the American Chemical Society}, 137: 2695--2703, 2015.

\bibitem{si:schindler2020}
  Schindler, C. E. M.; Baumann, H.; Blum, A.; Böse, D.; Buchstaller, H.-P.; Burgdorf, L.; Cappel, D.; Chekler,
  E.; Czodrowski, P.; Dorsch, D.; Eguida, M. K. I.; Follows, B.; Fuchß, T.; Grädler, U.; Gunera, J.; Johnson,
  T.; Jorand Lebrun, C.; Karra, S.; Klein, M.; Knehans, T.; Koetzner, L.; Krier, M.; Leiendecker, M.;
  Leuthner, B.; Li, L.; Mochalkin, I.; Musil, D.; Neagu, C.; Rippmann, F.; Schiemann, K.; Schulz, R.;
  Steinbrecher, T.; Tanzer, E.-M.; Unzue Lopez, A.; Viacava Follis, A.; Wegener, A.; Kuhn, D. Large-scale
  assessment of binding free energy calculations in active drug discovery projects. \textit{Journal of
  Chemical Information and Modeling}, 60: 5457--5474, 2020.

\bibitem{si:lindorff2010}
  Lindorff-Larsen, K.; Piana, S.; Palmo, K.; Maragakis, P.; Klepeis, J. L.; Dror, R. O.; Shaw, D. E. Improved
  side-chain torsion potentials for the Amber ff99SB protein force field. \textit{Proteins: Structure,
  Function, and Bioinformatics}, 78: 1950--1958, 2010.

\bibitem{si:best2009}
  Best, R. B.; Hummer, G. Optimized molecular dynamics force fields applied to the helix-coil transition of
  polypeptides. \textit{Journal of Physical Chemistry B}, 113: 9004--9015, 2009.

\bibitem{si:jorgensen1983}
  Jorgensen, W. L.; Chandrasekhar, J.; Madura, J. D.; Impey, R. W.; Klein, M. L. Comparison of simple
  potential functions for simulating liquid water. \textit{Journal of Chemical Physics}, 79: 926--935, 1983.

\bibitem{si:joung2008}
  Joung, I. S.; Cheatham III, T. E. Determination of alkali and halide monovalent ion parameters for use in
  explicitly solvated biomolecular simulations. \textit{Journal of Physical Chemistry B}, 112: 9020--9041,
  2008.

\bibitem{si:wang2004}
  Wang, J.; Wolf, R. M.; Caldwell, J. W.; Kollman, P. A.; Case, D. A. Development and testing of a general
  amber force field. \textit{Journal of Computational Chemistry}, 25: 1157--1174, 2004.

\bibitem{si:case2023ambertools}
  Case, D. A.; Aktulga, H. M.; Belfon, K.; Cerutti, D. S.; Cisneros, G. A.; Cruzeiro, V. W. D.; Forouzesh, N.;
  Giese, T. J.; Götz, A. W.; Gohlke, H.; Izadi, S.; Kasavajhala, K.; Kaymak, M. C.; King, E.; Kurtzman, T.;
  Lee, T.-S.; Li, P.; Liu, J.; Luchko, T.; Luo, R.; Manathunga, M.; Machado, M. R.; Nguyen, H. M.; O'Hearn, K.
  A.; Onufriev, A. V.; Pan, F.; Pantano, S.; Qi, R.; Rahnamoun, A.; Risheh, A.; Schott-Verdugo, S.; Shajan,
  A.; Swails, J.; Wang, J.; Wei, H.; Wu, X.; Wu, Y.; Zhang, S.; Zhao, S.; Zhu, Q.; Cheatham III, T. E.; Roe,
  D. R.; Roitberg, A.; Simmerling, C.; York, D. M.; Nagan, M. C.; Merz, Jr., K. M. AmberTools. \textit{Journal
  of Chemical Information and Modeling}, 63: 6183--6191, 2023.

\bibitem{si:kriz2020}
  Kříž, K.; Řezáč, J. Benchmarking of semiempirical quantum-mechanical methods on systems relevant to
  computer-aided drug design. \textit{Journal of Chemical Information and Modeling}, 60: 1453--1460, 2020.

\bibitem{si:riplinger2013a}
  Riplinger, C.; Neese, F. An efficient and near linear scaling pair natural orbital based local coupled
  cluster method. \textit{Journal of Chemical Physics}, 138: 034106, 2013.

\bibitem{si:riplinger2013b}
  Riplinger, C.; Sandhoefer, B.; Hansen, A.; Neese, F. Natural triple excitations in local coupled cluster
  calculations with pair natural orbitals. \textit{Journal of Chemical Physics}, 139: 134101, 2013.

\bibitem{si:knizia2009}
  Knizia, G.; Adler, T. B.; Werner, H.-J. Simplified \mbox{CCSD(T)-F12} methods: Theory and benchmarks.
  \textit{Journal of Chemical Physics}, 130: 054104, 2009.

\bibitem{si:nagy2019}
  Nagy, P. R.; Kállay, M. Approaching the basis set limit of CCSD(T) energies for large molecules with local
  natural orbital coupled-cluster methods. \textit{Journal of Chemical Theory and Computation}, 15:
  5275--5298, 2019.

\bibitem{si:puleva2025}
  Puleva, M.; Medrano Sandonas, L.; Lőrincz, B. D.; Charry, J.; Rogers, D. M.; Nagy, P. R.; Tkatchenko, A.
  Extending quantum-mechanical benchmark accuracy to biological ligand-pocket interactions. \textit{Nature
  Communications}, 16: 8583, 2025.

\bibitem{si:becke1993}
  Becke, A. D. Density-functional thermochemistry. III. The role of exact exchange. \textit{Journal of
  Chemical Physics}, 98: 5648--5652, 1993.

\bibitem{si:stephens1994}
  Stephens, P. J.; Devlin, F. J.; Chabalowski, C. F.; Frisch, M. J. Ab initio calculation of vibrational
  absorption and circular dichroism spectra using density functional force fields. \textit{Journal of Physical
  Chemistry}, 98: 11623--11627, 1994.

\bibitem{si:grimme2010}
  Grimme, S.; Antony, J.; Ehrlich, S.; Krieg, H. A consistent and accurate ab initio parametrization of
  density functional dispersion correction (DFT-D) for the 94 elements H-Pu. \textit{Journal of Chemical
  Physics}, 132: 154104, 2010.

\bibitem{si:godbout1992}
  Godbout, N.; Salahub, D. R.; Andzelm, J.; Wimmer, E. Optimization of Gaussian-type basis sets for local spin
  density functional calculations. Part I. Boron through neon, optimization technique and validation.
  \textit{Canadian Journal of Chemistry}, 70: 560--571, 1992.

\bibitem{si:donchev2006mbd}
  Donchev, A.~G. Many-body effects of dispersion interaction. \textit{Journal of Chemical Physics}, 125:
  074713, 2006.

\bibitem{si:tkatchenko2012mbd}
  Tkatchenko, A.; DiStasio, Jr., R.~A.; Car, R.; Scheffler, M. Accurate and efficient method for many-body van
  der Waals interactions. \textit{Physical Review Letters}, 108: 236402, 2012.

\bibitem{si:tkatchenko2013acfdt}
  Tkatchenko, A.; Ambrosetti, A.; DiStasio, Jr., R.~A. Interatomic methods for the dispersion energy derived
  from the adiabatic connection fluctuation-dissipation theorem. \textit{Journal of Chemical Physics}, 138:
  074106, 2013.

\bibitem{si:axilrod1943triple}
  Axilrod, B.~M.; Teller, E. Interaction of the van der Waals type between three atoms. \textit{Journal of
  Chemical Physics}, 11: 299--300, 1943.

\bibitem{si:muto1943}
  Muto, Y. Force between nonpolar molecules. \textit{Nippon Sugaku-Buturigakkwaishi}, 17: 629--631, 1943.

\bibitem{si:hornak2006ff99sb}
  Hornak, V.; Abel, R.; Okur, A.; Strockbine, B.; Roitberg, A.; Simmerling, C. Comparison of multiple Amber
  force fields and development of improved protein backbone parameters. \textit{Proteins: Structure, Function,
  and Bioinformatics}, 65: 712--725, 2006.

\bibitem{si:wang2000amber99}
  Wang, J.; Cieplak, P.; Kollman, P. A. How well does a restrained electrostatic potential (RESP) model
  perform in calculating conformational energies of organic and biological molecules? \textit{Journal of
  Computational Chemistry}, 21: 1049--1074, 2000.

\bibitem{si:swope1982velocityverlet}
  Swope, W. C.; Andersen, H. C.; Berens, P. H.; Wilson, K. R. A computer simulation method for the calculation
  of equilibrium constants for the formation of physical clusters of molecules: Application to small water
  clusters. \textit{Journal of Chemical Physics}, 76: 637--649, 1982.

\bibitem{si:chow1995}
  Chow, K.-H.; Ferguson, D. M. Isothermal-isobaric molecular dynamics simulations with Monte Carlo volume
  sampling. \textit{Computer Physics Communications}, 91: 283--289, 1995.

\bibitem{si:bussi2007langevin}
  Bussi, G.; Parrinello, M. Accurate sampling using Langevin dynamics. \textit{Physical Review E}, 75: 056707,
  2007.

\bibitem{si:predescu2020midtown}
  Predescu, C.; Bergdorf, M.; Shaw, D. E. Midtown splines: an optimal charge assignment for electrostatics
  calculations. \textit{Journal of Chemical Physics}, 153: 224117, 2020.

\bibitem{si:mobley2014}
  Mobley, D. L.; Guthrie, J. P. FreeSolv: a database of experimental and calculated hydration free energies,
  with input files. \textit{Journal of Computer-Aided Molecular Design}, 28: 711--720, 2014.

\bibitem{si:lippert2007integrators}
  Lippert, R. A.; Bowers, K. J.; Dror, R. O.; Eastwood, M. P.; Gregersen, B. A.; Klepeis, J. L.; Kolossváry,
  I.; Shaw, D. E. A common, avoidable source of error in molecular dynamics integrators. \textit{Journal of
  Chemical Physics}, 126: 046101, 2007.

\bibitem{si:krautler2001mshake}
  Kräutler, V.; van Gunsteren, W. F.; Hünenberger, P. H. A fast SHAKE algorithm to solve distance constraint
  equations for small molecules in molecular dynamics simulations. \textit{Journal of Computational
  Chemistry}, 22: 501--508, 2001.

\bibitem{si:nevolianis2023dissolve}
  Nevolianis, T.; Baumann, M.; Viswanathan, N.; Kopp, W.~A.; Leonhard, K. DISSOLVE: Database of ionic solutes'
  solvation free energies. \textit{Fluid Phase Equilibria}, 571: 113801, 2023.

\bibitem{si:weber2025}
  Weber, J. L.; Guha, R. D.; Agarwal, G.; Wei, Y.; Fike, A. A.; Xie, X.; Stevenson, J.; Santra, B.; Friesner,
  R. A.; Leswing, K.; Halls, M. D.; Abel, R.; Jacobson, L. D. Efficient long-range machine learning force
  fields for liquid and materials properties, 2025. arXiv:2505.06462.

\bibitem{si:honda2008}
  Honda, S.; Akiba, T.; Kato, Y. S.; Sawada, Y.; Sekijima, M.; Ishimura, M.; Ooishi, A.; Watanabe, H.;
  Odahara, T.; Harata, K. Crystal structure of a ten-amino acid protein. \textit{Journal of the American
  Chemical Society}, 130: 15327--15331, 2008.

\bibitem{si:eastman2026timings}
  Eastman, P.; Pretti, E.; Markland, T.~E. Accuracy and efficiency benchmarks of pretrained machine learning
  potentials for molecular simulations. \textit{Journal of Chemical Theory and Computation}, 22: 6108--6117,
  2026; Table 4.

\bibitem{si:ple2026timings}
  Plé, T.; Adjoua, O.; El~Khoury, L.; Alferkh, L.; Jing, Z.; Villot, C.; Benali, A.; Posenitskiy, E.;
  Lagardère, L.; Piquemal, J.-P. A foundation model for accurate atomistic simulations in drug design.
  ChemRxiv, 2026. Version 6, November 24, 2026.

\bibitem{si:fairchem2026nitro}
  FAIR Chemistry developers. Add UMA Nitro: Fast single-GPU inference for \mbox{UMA-S} 1.2.1. fairchem pull request
  2245, 2026. URL \url{https://github.com/facebookresearch/fairchem/pull/2245}. Merged October 22, 2026;
  benchmark table accessed November 9, 2026.

\bibitem{si:fairchem2026omol}
  FAIR Chemistry developers. OMol benchmark: Force accuracy and ASE NVE runtime. facebookresearch/fairchem,
  benchmarks/omol, 2026. URL \url{https://github.com/facebookresearch/fairchem/tree/36b17c6/benchmarks/omol}.
  Commit 36b17c6, November 8, 2026; timings digitized from the released figure.

\bibitem{si:gouraud2026timings}
  Gouraud, N.; Cattin, C.; Plé, T.; Adjoua, O.; Lagardère, L.; Piquemal, J.-P. Faster molecular dynamics with
  neural network potentials via distilled multiple time-stepping and non-conservative forces, 2026.
  arXiv:2602.14975v3; Tables 1, 2, 4, and 6.

\bibitem{si:cattin2026timings}
  Cattin, C.; Plé, T.; Adjoua, O.; Gouraud, N.; Lagardère, L.; Piquemal, J.-P. Accelerating molecular dynamics
  simulations with foundation neural network models using multiple time steps and distillation.
  \textit{Journal of Physical Chemistry Letters}, 17 (5): 1288--1295, 2026.

\bibitem{si:kovacs2025maceoff}
  Kovács, D.~P.; Moore, J.~H.; Browning, N.~J.; Batatia, I.; Horton, J.~T.; Pu, Y.; Kapil, V.; Witt, W.~C.;
  Magdău, I.-B.; Cole, D.~J.; Csányi, G. \mbox{MACE-OFF}: Short-range transferable machine learning force
  fields for organic molecules. \textit{Journal of the American Chemical Society}, 147 (21): 17598--17611,
  2025.

\bibitem{si:fastmace2026timings}
  Zwingel, F. FastMACE: Optimized \mbox{MACE-OFF} and \mbox{MACE-POLAR-1} timings. FastMACE v1.0.0 repository,
  2026. URL \url{https://github.com/FZWINGEL-UBT/FastMACE/tree/43a9899}. Commit 43a9899; A100 result sets
  dated November 8--9, 2026.

\bibitem{si:symmetrix2026timings}
  Fu, L.; Feng, Z.; Li, Y.; Du, H.; He, X.; Wu, J.; Bao, K.; Zhang, Y.; Deng, Z.; Lu, Z.; Zhu, B. Train for
  accuracy, execute at scale: Architecture-preserving inference for equivariant atomistic foundation models,
  2026. arXiv:2610.01036v1; Figure 2b. Timing values digitized in Yong-Q/symmetrix-polar, commit 4be2f22.

\bibitem{si:symmetrix2026prerelease}
  \mbox{Symmetrix-XL} developers. \mbox{Symmetrix-XL}: Molecular water timing. \mbox{Symmetrix-XL} repository,
  v0.2.0-prepare branch, 2026. URL \url{https://github.com/bonan-group/symmetrix-xl/tree/8fea813}. Commit
  8fea813, November 8, 2026; pre-release RTX 5090 model-call timings.

\bibitem{si:so3lr2026tauri}
  Kabylda, A.; Brünig, F.~N.; Gallegos, M.; Frank, J.~T.; Moerman, E.; Unke, O.~T.; Chmiela, S.; Müller,
  K.-R.; Tkatchenko, A. SO3LR Tauri: Generally applicable force fields for reactive (bio)molecular simulations
  covering the periodic table, 2026. arXiv:2611.06237; Section V.5 and Supporting Information Section S8,
  Table S25.

\bibitem{si:manallack2007pka}
  Manallack, D.~T. The pKa distribution of drugs: Application to drug discovery. \textit{Perspectives in
  Medicinal Chemistry}, 1: 25--38, 2007.

\bibitem{si:shi2020hydration}
  Shi, Y.; Beck, T.~L. Absolute ion hydration free energy scale and the surface potential of water via quantum
  simulation. \textit{Proceedings of the National Academy of Sciences}, 117 (48): 30151--30158, 2020.

\bibitem{si:piana2020}
  Piana, S.; Robustelli, P.; Tan, D.; Chen, S.; Shaw, D. E. Development of a force field for the simulation of
  single-chain proteins and protein-protein complexes. \textit{Journal of Chemical Theory and Computation},
  16: 2494--2507, 2020.

\bibitem{si:piana2015}
  Piana, S.; Donchev, A. G.; Robustelli, P.; Shaw, D. E. Water dispersion interactions strongly influence
  simulated structural properties of disordered protein states. \textit{Journal of Physical Chemistry B}, 119:
  5113--5123, 2015.

\bibitem{si:soper2013rdf}
  Soper, A.~K. The radial distribution functions of water as derived from radiation total scattering
  experiments: Is there anything we can say for sure? \textit{ISRN Physical Chemistry}, 2013: 279463, 2013.

\end{thebibliography}
\end{document}